\RequirePackage{etex}
\documentclass[11pt]{article}
\usepackage[margin=.95in]{geometry}
\usepackage[T1]{fontenc}
\usepackage[utf8]{inputenc}
\usepackage[english]{babel}
\usepackage{lmodern,microtype,nicefrac}
\usepackage{authblk}
\usepackage{amsmath,amssymb,amsthm,mathtools,bm}
\usepackage{graphicx,booktabs,array,tabularx,multirow}
\usepackage{enumitem,needspace,xspace}
\usepackage[table]{xcolor}
\usepackage[authoryear,round]{natbib}
\usepackage{algorithm}
\usepackage[noend]{algorithmic}
\usepackage[most]{tcolorbox}
\usepackage{url}
\usepackage{hyperref}
\usepackage[capitalize,noabbrev]{cleveref}
\definecolor{CardinalRed}{HTML}{C41E3A}
\definecolor{Dartmouth}{HTML}{00693E}
\definecolor{TheoremBlueFrame}{RGB}{25,92,170}
\definecolor{TheoremBlueBack}{RGB}{245,249,255}
\hypersetup{pdftitle={Cubic regularization for constrained second-order stationarity},
 pdfauthor={Andreas Kontogiannis},pdfpagemode=UseNone,pdfborder={0 0 0},
 colorlinks=true,linkcolor=CardinalRed,citecolor=Dartmouth,urlcolor=blue}
\newcommand{\R}{\mathbb R}
\newcommand{\Q}{\mathbb Q}
\newcommand{\eps}{\epsilon}
\newcommand{\norm}[1]{\lVert#1\rVert}

\newcommand{\bits}{\operatorname{bits}}

\newcommand{\dist}{\operatorname{dist}}

\newcommand{\cone}{\operatorname{cone}}
\newcommand{\Lip}{\operatorname{Lip}}

\newcommand{\CLS}{\textsf{CLS}\xspace}
\newcommand{\PLS}{\textsf{PLS}\xspace}
\newcommand{\FP}{\textsf{FP}\xspace}
\newcommand{\NP}{\textsf{NP}\xspace}

\DeclareMathOperator*{\argmin}{arg\,min}

\newtheorem{theorem}{Theorem}[section]
\newtheorem{lemma}[theorem]{Lemma}
\newtheorem{proposition}[theorem]{Proposition}
\newtheorem{corollary}[theorem]{Corollary}

\newtheorem*{theorem*}{Theorem}
\newtheorem*{lemma*}{Lemma}
\theoremstyle{definition}
\newtheorem{definition}[theorem]{Definition}
\newtheorem{assumption}[theorem]{Assumption}

\newenvironment{theorembox}{\begin{tcolorbox}[enhanced,breakable,
 colframe=TheoremBlueBack,colback=TheoremBlueBack,
 top=2pt,bottom=2pt,left=4pt,right=4pt]}{\end{tcolorbox}}
\newenvironment{lemmabox}{\begin{tcolorbox}[enhanced,breakable,
 colframe=green!5,colback=green!5,top=2pt,bottom=2pt,left=4pt,right=4pt]}{\end{tcolorbox}}
\newenvironment{definitionbox}{\begin{tcolorbox}[enhanced,breakable,
 colframe=red!5,colback=red!5,top=2pt,bottom=2pt,left=4pt,right=4pt]}{\end{tcolorbox}}

\newenvironment{propositionbox}{\begin{tcolorbox}[enhanced,breakable,
colframe=purple!8,colback=purple!7,top=2pt,bottom=2pt,left=4pt,right=4pt]}{\end{tcolorbox}}

\newenvironment{algorithmbox}[1]{\refstepcounter{algorithm}\begin{tcolorbox}[breakable,
 enhanced,colframe=black!65,colback=white,
 title={Algorithm \thealgorithm: #1},fonttitle=\bfseries,coltitle=black,
 colbacktitle=black!5,left=6pt,right=6pt,top=4pt,bottom=4pt]\small}{\end{tcolorbox}}

\setlist{itemsep=3pt,topsep=4pt}
\allowdisplaybreaks

\title{\fontsize{18}{22}\selectfont The Computational Landscape of Constrained Cubic Regularization and Quadratic Programming}

\author[1,2]{Andreas Kontogiannis}
\author[1,2]{Aris Pagourtzis}
\author[3]{Ioannis Panageas}
\affil[1]{National Technical University of Athens}
\affil[2]{Archimedes, Athena Research Center, Greece}
\affil[3]{University of California, Irvine}

\begin{document}
\maketitle
\begin{abstract}
The classical cubic regularization method finds approximate second-order stationary points (SOSPs) of smooth unconstrained functions in $\mathcal O(\epsilon^{-3/2})$ iterations with efficiently computable updates \citep{nesterov2006}. 
However, under linear constraints, the situation becomes much more complicated, and the same approach requires solving a nonconvex constrained cubic problem at every iteration. 
In this paper, we study the computational landscape of cubic regularization in linearly constrained optimization, using the well-established SOSP definition that tests curvature on the null space of the
active constraints \citep{bertsekas1999, lu2020, kontogiannis2026}.

We give a deterministic algorithm that computes a decreasing, approximately second-order stationary cubic step whenever the model Hessian has at most one negative eigenvalue on the feasible affine hull, with running time polynomial in the input length and the logarithm of the inverse accuracy. 
In particular, for smooth objectives whose Hessian has at most one negative eigenvalue on the feasible affine hull at every queried point, we obtain the $\mathcal O(\epsilon^{-3/2})$ iteration bound, with polynomial-time per iteration. 
In contrast, we prove that allowing exactly two negative eigenvalues makes finding even an approximate first-order stationary point of the constrained cubic model \CLS-hard. 
This one-versus-two spectral distinction gives a sharp computational boundary for the standard cubic model and an efficiently implementable cubic method on the tractable side, addressing an open question raised by \cite{cartis2012}.

The same algorithmic approach yields a computational separation between local and global quadratic minimization, as sought by \citet{ahmadi2023}.
When the Hessian has at most one negative eigenvalue on the feasible affine hull, we can find an exact local minimizer in polynomial time, although finding a global minimizer is already \NP-hard in this class
\citep{pardalos1991}.
With exactly two negative eigenvalues, finding even an approximate KKT point is \CLS-complete on the unit box.




\end{abstract}
\newpage
\tableofcontents
\newpage
\section{Introduction}\label{sec:introduction}\label{page:intro-start}
Finding efficient algorithms for nonconvex optimization under linear constraints is a fundamental problem in mathematical optimization, data science, and machine learning.
We consider problems of the form
\[
\min_{x\in\mathcal X}f(x),\qquad
\mathcal X=\{x\in\R^d:Ax\le b\},
\]
where $f$ is twice continuously differentiable and has Lipschitz gradient and
Hessian. 
While global minimization is \NP-hard even for quadratic objectives with a single negative eigenvalue \citep{pardalos1991}, finding a local minimum is itself \NP-hard for general quadratic programs over polytopes \citep{ahmadi2023}. 
A traditional alternative is therefore to seek first-order stationary points, also known as KKT points, at which the gradient mapping vanishes.
Standard first-order methods, such as Projected Gradient Descent, are highly effective at finding these points efficiently. 
Nonetheless, KKTs include not only local minima but also strict saddle points, which can significantly degrade the performance of machine learning models, and crucially the number of saddle points can dominate the number of local minima \citep{dauphin2014identifying, choromanska2015loss}.


Recent attention has therefore focused on finding \textit{second-order stationary points} (SOSPs), which rule out strict saddles accounting for the local curvature of the objective. 
In unconstrained optimization, this has led to a substantial theory
of algorithms for escaping saddle points. A central result of
\citet{nesterov2006} is that \textit{cubic regularization} computes an
$(\epsilon,\sqrt{\rho\epsilon})$-SOSP using
$O(1+\Delta\sqrt\rho\,\epsilon^{-3/2})$ iterations, where $\rho$ is a
Hessian-Lipschitz constant and $\Delta$ bounds the initial objective gap.
Each iteration uses a quadratic Taylor model stabilized by a cubic term.
Remarkably, the unconstrained cubic model has enough structure to permit a \textit{polynomial-time} global minimizer solution, even when its Hessian is indefinite. 
Adaptive cubic regularization extends this approach to unknown regularization scales and inexact steps \citep{cartis2011a,cartis2011b}. The exponent $3/2$ is also the appropriate
worst-case benchmark for second-order information: in the general smooth
unconstrained class, even finding a point with small gradient requires
$\Omega(\epsilon^{-3/2})$ oracle queries \citep{carmon2020}.


However, the situation is notoriously more complex in the constrained setting, because the feasible set restricts the directions along which negative curvature can be exploited.
In this paper, we study the classical necessary second-order condition that the Hessian be approximately positive semidefinite on the null space of the active constraints
\citep[Proposition~3.3.1]{bertsekas1999}, a SOSP notion which was also studied in \citep{lu2020, kontogiannis2026}. Notably, checking whether a candidate point is a SOSP solution can be done in polynomial time using standard projection and eigenvalue computation.\footnote{This contrasts with another well-studied SOSP definition \citep{nouiehed2018, nouiehed2020}, called SOSP2 in \citep{lu2020, kontogiannis2026}, where checking can be co\NP-hard.} 
For this constrained SOSP notion, the SNAP algorithm proposed by \cite{lu2020} combines efficiently computable projected-gradient and negative-curvature steps and has a reported iteration bound of $\widetilde{\mathcal{O}}(\epsilon^{-2})$. 

The above iteration bound naturally raises the question of whether the $\mathcal{O}(\epsilon^{-3/2})$ rate of unconstrained cubic regularization can also be attained in the constrained setting. 
\cite{cartis2012} obtained an $\mathcal{O}(\epsilon^{-3/2})$ iteration bound for first-order stationarity under convex constraints, and explicitly left as open questions whether computing an effective cubic step can be done efficiently, as well as the rate of convergence to SOSPs. 
We bring these two questions together for linearly constrained problems:

\begin{quote}
\textbf{Question 1: }\emph{Can cubic regularization under linear constraints find an $(\epsilon,\sqrt{\rho\epsilon})$-SOSP in $\mathcal{O}(\epsilon^{-3/2})$ iterations, with each constrained cubic step computable in polynomial time?}
\end{quote}

In this paper, we address the above question by establishing a sharp computational boundary for constrained cubic regularization in terms of the number of negative Hessian eigenvalues. Our techniques also lead to a stronger and independently interesting result for quadratic programming. Although global minimization is \NP-hard with a single negative eigenvalue, we show that an exact local minimizer can be computed in polynomial time under the same spectral restriction. Allowing a second negative eigenvalue makes even approximate first-order stationarity \CLS-hard.



\subsection{Our results}

\paragraph{Constrained cubic regularization.}

At a current point $x$, the cubic model of the method has the form
\[
m_x(s)=\nabla f(x)^\top s+\frac12s^\top\nabla^2f(x)s
       +\frac\rho3\norm s^3,
\qquad x+s\in\mathcal X.
\]
First, we prove that a global minimizer of this model is sufficient, but unnecessary for global convergence to approximate SOSP: model decrease and approximate SOSP conditions at each step already imply the classical iteration bound of $\mathcal{O}(\epsilon^{-3/2})$ (see Proposition \ref{prop:exact-outer}).

However, efficiently computing the above step would require an algorithm that can find an approximate SOSP of the cubic model $m_x$ in time polynomial in the input and accuracy lengths.
In this paper, we prove the following one-versus-two spectral distinction on computing a cubic model step.


\begin{theorembox}
\begin{theorem*}[Informal; Theorem~\ref{thm:inner} and Theorem \ref{thm:hardness} (ii)]
Given a fixed $x \in \mathcal{X}$, the following hold:
\begin{itemize}
    \item  If the Hessian at $x$ has at most one negative eigenvalue on the feasible affine hull, a deterministic algorithm (Algorithm \ref{alg:inner}) computes a step with nonpositive model value and prescribed approximate first and second-order stationarity.
    Its running time is polynomial in the input length and the accuracy lengths.
    \item With exactly two negative Hessian eigenvalues, finding even an approximate first-order stationary point (equivalently KKT) of the cubic model $m_x$ over $[0,1]^d$ is \CLS-hard.
\end{itemize}
\end{theorem*}
\end{theorembox}

Notably, the positive result continues to hold even when the polyhedron may be unbounded, may contain equalities, and may have an arbitrary number of inequalities. 
It does not rely on strict complementarity or on knowing the active set in advance. 
On the other hand, the hardness continues to hold even when the cubic coefficient and absolute accuracy are fixed constants.
Our result shows that unless $\CLS = \FP$ (which is widely believed to not hold), with exactly two negative Hessian eigenvalues, finding even an approximate first-order stationary point of a cubic model over $[0,1]^d$ cannot be done in polynomial time, and thus the cubic regularization method does not admit an efficient implementation.

Using the polynomial-time inner-loop algorithm of the above positive result, we recover the unconstrained rate of \(O(1+\Delta\sqrt{\rho}\,\epsilon^{-3/2})\) iterations for finding an \((\epsilon,\sqrt{\rho\epsilon})\)-SOSP, with polynomial bit complexity per iteration, whenever the restricted Hessian has at most one eigenvalue below \(-\sqrt{\rho\epsilon}/32\) at each queried point.
We prove the following main result.

\begin{theorembox}
\begin{theorem*}[Informal; Theorem~\ref{thm:outer}]
Suppose that at every queried point, the second-smallest eigenvalue lying on the feasible affine hull is at least $-\sqrt{\rho\epsilon}/32$. 
Then cubic regularization (Algorithm \ref{alg:outer}) returns an $(\epsilon,\sqrt{\rho\epsilon})$-SOSP after $\mathcal O(1+\Delta\sqrt\rho\,\epsilon^{-3/2})$ model calls, with polynomial bit complexity per call. 
If the spectral assumption is not supplied, the algorithm either returns such a point or certifies a violation of its spectral condition.
\end{theorem*}
\end{theorembox}

Importantly, we establish this iteration bound in the
\emph{binary bit model}, allowing only finite-precision access
to the gradient and Hessian. Specifically, we assume that
at any rational feasible point $x$, both derivatives can be
approximated to accuracy $2^{-p}$ in time polynomial in $p$
and the encoding length of $x$ and the problem data.
Our algorithm controls the encoding length of successive
iterates, ensuring polynomial bit complexity per iteration,
including derivative evaluations, cubic model computations,
and rounding operations.


\begin{table*}[t]
\centering
\small
\renewcommand{\arraystretch}{1.1}
\setlength{\tabcolsep}{5pt}

\definecolor{FPblue}{HTML}{DDECF8}
\definecolor{CLSpink}{HTML}{FCE0F0}
\definecolor{NPred}{HTML}{FACAC9}

\newcommand{\resultcell}[3]{%
    \cellcolor{#1}%
    \rule{0pt}{2.65ex}#2\par
    {\footnotesize\strut #3%
    \rule[-1.45ex]{0pt}{1.45ex}\par}}

\renewcommand{\tabularxcolumn}[1]{m{#1}}

\begin{tabularx}{\textwidth}{
    >{\raggedright\arraybackslash}m{0.31\textwidth}
    *{2}{>{\centering\arraybackslash}X}
}
\toprule
\textbf{Computational problem}
& \textbf{One negative eigenvalue}
& \textbf{Two or more negative eigenvalues} \\
\midrule

\multicolumn{3}{l}{\textit{\textbf{Constrained cubic model}}} \\
\addlinespace[3pt]

Approximate KKT/FOSP
& \resultcell{FPblue}{$\mathsf{FP}$}
    {Thm.~\ref{thm:inner}}
& \resultcell{CLSpink}{$\mathsf{CLS}$-hard}
    {Thm.~\ref{thm:hardness}(ii)} \\

\addlinespace[3pt]

Approximate SOSP
& \resultcell{FPblue}{$\mathsf{FP}$}
    {Thm.~\ref{thm:inner}}
& \resultcell{CLSpink}{$\mathsf{CLS}$-hard}
    {Thm.~\ref{thm:hardness}(ii)} \\

\midrule

\multicolumn{3}{l}{\textit{\textbf{Quadratic programming}}} \\
\addlinespace[3pt]

Approximate KKT/FOSP
& \resultcell{FPblue}{$\mathsf{FP}$}
    {Thm.~\ref{thm:exact-qp-local}}
& \resultcell{CLSpink}{$\mathsf{CLS}$-complete}
    {Thm.~\ref{thm:hardness}(i) \& \cite{fearnley2025}} \\

\addlinespace[3pt]

Exact local minimizer
& \resultcell{FPblue}{$\mathsf{FP}$}
    {Thm.~\ref{thm:exact-qp-local}}
& \resultcell{NPred}{$\mathsf{NP}$-hard}
    {Cor.\ref{cor:np-hardness} \& \cite{ahmadi2023}} \\

\addlinespace[3pt]

Exact global minimizer
& \resultcell{NPred}{$\mathsf{NP}$-hard}
    {\citep{pardalos1991}}
& \resultcell{NPred}{$\mathsf{NP}$-hard}
    {\citep{pardalos1991}} \\

\bottomrule
\end{tabularx}

\caption{\textbf{Complexity of cubic regularization and quadratic programming under linear constraints.}
Eigenvalues are counted on the feasible affine hull.
Quadratic objectives are bounded below.
All $\mathsf{CLS}$-hardness results hold on the unit box
with exactly two negative eigenvalues.
}
\label{tab: results}
\end{table*}

\paragraph{Quadratic programs.}

The computational complexity of quadratic programming has been extensively studied, with the number of negative Hessian eigenvalues being a classical measure of nonconvexity.
While convex quadratic programming is polynomial-time solvable \citep{kozlov1980}, global minimization becomes \NP-hard already with a single negative eigenvalue \citep{pardalos1991}.
One year later, \cite{pardalos1992open} explicitly posed the question of whether a local minimizer of a quadratic program over a polytope can be computed in polynomial time.
Three decades later, \cite{ahmadi2023} resolved this question negatively for general quadratic programs, unless $\mathsf{P}=\NP$.
In their concluding remarks, they explicitly call for identifying classes of quadratic programs for which local minimization is computationally easier than global minimization.
Motivated by this question, we revisit the classical spectral restriction of \citet{pardalos1991}.

\begin{quote}
\textbf{Question 2.}
\emph{Does a single negative eigenvalue, which already makes global quadratic minimization \NP-hard, also make finding a local minimizer computationally intractable?}
\end{quote}

We answer this question in the negative. 
By adapting the techniques developed for our constrained cubic solver and exploiting the additional structure of quadratic objectives, we obtain a deterministic polynomial-time algorithm for computing an exact local minimizer.




\begin{theorembox}
\begin{theorem*}[Informal; Theorem \ref{thm:exact-qp-local} and Theorem~\ref{thm:hardness} (i)]
Consider a quadratic objective under linear constraints.
\begin{itemize}
    \item If the Hessian has at most one negative eigenvalue on the feasible affine hull, an exact local minimizer can be computed in deterministic polynomial time.
    \item With exactly two negative eigenvalues, computing even an approximate KKT point of a quadratic program on a box is \CLS-complete.
\end{itemize}
\end{theorem*}
\end{theorembox}



Our result therefore directly addresses an explicit research direction proposed by \cite{ahmadi2023} and establishes a computational separation between local and global quadratic minimization under the classical spectral restriction of \cite{pardalos1991}.
Indeed, with a single negative eigenvalue, global minimization
is \NP-hard, yet an \textit{exact local minimizer} can be computed in
deterministic polynomial time.
This guarantee is strictly stronger than exact second-order
stationarity, since an exact SOSP under the stationarity notion considered in this paper need not be a local minimizer under linear constraints.

Moreover, the distinction between one and two negative eigenvalues yields a sharp computational boundary for quadratic objectives as well.
With exactly two negative eigenvalues, the known \CLS-hardness \citep{fearnley2025, anagnostides2026complexity, deligkas2026complexity} for computing an approximate KKT point persists, while with one negative eigenvalue, the \CLS barrier breaks, and exact local minimization is in \FP. 
Furthermore, with exactly two negative eigenvalues, computing an exact local minimizer becomes \NP-hard even on the unit box (Corollary~\ref{cor:np-hardness}), as follows directly from the reduction of \citet{quadratic_concurrent}.

All aforementioned computational classifications are also illustrated in Table \ref{tab: results}.

\paragraph{Implications for existing algorithms.} 
Our hardness results apply to the model steps required by established cubic regularization variants (see also Appendix \ref{app:other-algorithms}): COCARC-S
under its relative stopping rule~\citep{cartis2012},
AR$p$CC with $p=2$~\citep[Algorithm~2.1]{cartis2019scaled}, and universal AR$p$ with $(p,r)=(2,3)$~\citep[Algorithm~2.1]{cartis2019universal}.
Each method requires the constrained cubic step to satisfy a first-order criticality test whose tolerance depends on the step length. By rescaling the feasible box, we can recover an approximate KKT point of a hard quadratic instance from any step that passes the corresponding test.
Thus, even when the quadratic part of the model has exactly two negative eigenvalues, computing such a step is \CLS-hard in the binary model.
Our quadratic hardness result also applies to the trust-region subproblem of LC-TRACE~\citep{nouiehed2020}, since the trust-region constraint is redundant when the ball contains the feasible box.

\subsection{Technical overview}

\paragraph{Constrained cubic regularization.}

The starting point of our analysis is the observation that the classical
$\mathcal{O}(\eps^{-3/2})$ iteration bound leaves considerable freedom
in the computation of the cubic step. Indeed, it suffices to compute an
approximate SOSP of the cubic model $m_x$ satisfying $m_x(s)\leq 0$
(Proposition~\ref{prop:exact-outer}). 
Whenever the resulting step is sufficiently short, Taylor's theorem guarantees that $x+s$ is an approximate SOSP of the original objective. 
Otherwise, the objective decreases by at least $\Omega(\eps^{3/2}/\sqrt{\rho})$ (Lemma~\ref{lem:transfer} and Proposition~\ref{prop:exact-outer}). 
The main technical challenge is therefore
to compute such a step in time polynomial in the input length and the
logarithm of the inverse accuracy (Theorem~\ref{thm:inner}).

\emph{From high-dimensional nonconvex optimization to a scalar search.}
For unconstrained cubic regularization, \citet{nesterov2006} reduce global minimization of the cubic model to a one-dimensional convex optimization problem by exploiting the norm of the optimal step. 
Under linear constraints, however, the positive semidefiniteness condition underlying this reformulation may fail even at a global minimizer. 
Our starting point is to exploit the spectral structure of the quadratic term instead.

After restricting the Hessian to the feasible affine hull
(Lemma~\ref{lem:reduction}), we exploit the spectral assumption to
efficiently compute a rational decomposition $H=Q-\kappa vv^\top$,
where $Q\succeq 0$ and $\kappa>0$ (Lemma~\ref{lem:inertia}).
Introducing a small regularization
$m_\alpha(s)=m(s)+\alpha\|s\|^2/2$, we consider the scalar value
function
\[
    \Phi(t)=\min_{s\in\mathcal C}
    \left\{m_\alpha(s)+\frac{\kappa}{2}(t-v^\top s)^2\right\},
    \qquad t\in\mathbb R.
\]
The key observation is that the additional square cancels the
negative quadratic term $-\frac{\kappa}{2}(v^\top s)^2$ exactly. 
Geometrically, the concave function
$z\mapsto-\frac{\kappa}{2}z^2$ is the pointwise minimum
of its tangent lines. The scalar parameter $t$ indexes these
tangents. For each fixed $t$, replacing the concave quadratic
term by its tangent at $t$ yields a strongly convex optimization
problem, whose optimal value is $\Phi(t)$.
Therefore, we have the following reformulation:
\[
\begin{aligned}
\min_{s\in\mathcal C}m_\alpha(s)
&=\min_{s\in\mathcal C}\min_{t\in\mathbb R}
\{C_\alpha(s)-\kappa t\,v^\top s+\frac{\kappa}{2}t^2\}\\
&=\min_{t\in\mathbb R}\min_{s\in\mathcal C}
\{C_\alpha(s)-\kappa t\,v^\top s+\frac{\kappa}{2}t^2\}\\
&={\min_{t\in\mathbb R}\Phi(t)}.
\end{aligned}
\]
The inner problem is strongly convex, and its unique minimizer
$s(t)$ varies Lipschitz-continuously with $t$
(Lemma~\ref{lem:lifting}).
To evaluate $\Phi(t)$, we perform a second scalar search, this
time exploiting the norm-based characterization underlying
the classical approach of \citet{nesterov2006}.
Since the inner problem is now strongly convex, we can approximate
both $s(t)$ and $\Phi(t)$ to arbitrary prescribed accuracy
using polynomially many rational convex quadratic programs
(Lemma~\ref{lem:convex-cubic}).
Crucially, every local minimum $t^*$ of $\Phi$ lifts to a local
minimum $s(t^*)$ of $m_\alpha$
(Lemma~\ref{lem:lifting}).

\emph{Locating a local minimum with approximate evaluations.}
Unfortunately, $\Phi$ need not be convex or even unimodal
(see Figure~\ref{fig:scalar}). Moreover, two function values may be
arbitrarily close, making their exact comparison problematic in the
bit model. We overcome this difficulty through a perturbation argument.
Starting from an efficiently computable initial interval
(Lemma~\ref{lem:bracket}), our three-point interval-halving procedure
(Algorithm~\ref{alg:scalar}) locates an interval $[c-\ell,c+\ell]$
satisfying
\[
    \Phi(c)\leq\Phi(0)+E,\qquad
    \Phi(c\pm\ell)\geq\Phi(c)-E,
\]
using only logarithmically many approximate value evaluations
(Lemma~\ref{lem:localization} and
Proposition~\ref{prop:scalar-search}).
Although this interval need not contain a local minimum of $\Phi$,
the perturbed function $\Phi(t)+2E(t-c)^2/\ell^2$ necessarily
attains a minimum in its interior. Crucially, we show that this
perturbation in the scalar space corresponds to adding a convex
quadratic with a rank-one Hessian to the original regularized model
(Lemma~\ref{lem:perturbed-lifting}). By appropriately choosing $E$
and $\ell$, we simultaneously control the gradient and Hessian
contributions of this perturbation and obtain an accurate approximation
of an exact local minimum of the perturbed model.


\emph{Recovering second-order stationarity.}
A final obstacle is that even an arbitrarily accurate approximation
of a local minimum may violate the second-order condition by a
constant. Indeed, moving slightly away from a face of the polyhedron
may introduce entirely new directions of negative curvature.
We exploit the rational geometry of the feasible polyhedron to show
that all sufficiently nearly tight constraints can be made
simultaneously tight through a small, efficiently computable
projection (Lemma~\ref{lem:activation}).
The key observation is that, by expressing the approximate point as a convex combination of at most $d+1$ nearby vertices, a uniform lower bound on positive vertex slacks forces every nearly tight constraint to be tight at the vertex of largest weight.
We then show that the resulting point from this projection preserves every constraint active at the
\emph{unknown} local minimum. Consequently, its normal cone
can only expand, while its active-constraint null space can only
shrink. The former allows us to reuse the KKT multipliers of the
local minimum, while the latter ensures that no new directions
need to be tested for negative curvature. Since both the
perturbation and the displacement from the local minimum have
a sufficiently small effect on the gradient and Hessian,
we obtain approximate first and second-order stationarity
for the original cubic model.
Finally, a quantitative decrease margin (Lemma~\ref{lem:margin})
ensures that the projection preserves model decrease as well,
completing our polynomial-time cubic solver
(Algorithm~\ref{alg:inner}).

Combining this solver with a suitable Hessian shift
(Lemma~\ref{lem:shifted-model-reduction}) and a face-preserving
rounding procedure (Lemmas~\ref{lem:rounding}
and~\ref{lem:outer-values}) yields the claimed iteration bound
with polynomial bit complexity per iteration
(Algorithm~\ref{alg:outer} and Theorem~\ref{thm:outer}).

\paragraph{Exact local minimizers in quadratic programs.}
For a quadratic objective $q$, we use the same scalar reformulation
with $q$ in place of $m_\alpha$. At every rational parameter $t$, the
inner problem is now a convex quadratic program, so we can compute
both its value $\Phi(t)$ and a minimizer exactly. Moreover, every
local minimizer of $\Phi$ lifts to a local minimizer of $q$
(Lemma~\ref{lem:qp-lift}). The remaining question is how to recover
a scalar local minimizer exactly from finitely many value comparisons.

The key is the geometry of the KKT points. Fix a set $J$ of tight
constraints whose normals certify stationarity. The corresponding
KKT conditions are linear in the point and its multipliers, so the
scalar parameters $t=v^\top s$ of these points form a close interval $S_J$
whenever the set is nonempty. The objective takes the same value
throughout this interval. Indeed, along the segment joining any two
such KKT points, $q$ is a univariate quadratic whose derivative
vanishes at both ends, so it is constant along the segment.
Lemma~\ref{lem:qp-parameters} shows that every scalar local minimizer
belongs to some $S_J$ and gives a uniform bound $D$ of polynomial bit
length on the numerators and denominators of all finite endpoints.

We use this bound to initialize the three-point search of
Algorithm~\ref{alg:scalar}, even when the feasible polyhedron is
unbounded. Exact comparisons then yield a bracket of width less than
$1/D^2$ with a minimizer in its interior. If the interval $S_J$
containing that minimizer has an endpoint in the open bracket, the
endpoint is the unique rational there with denominator at most $D$
and can be recovered by the Schrijver's algorithm \citep{schrijver1986}. Otherwise, $S_J$ contains
the entire open bracket, so its midpoint already attains the minimum.
Thus we can recover an exact parameter without identifying $J$.
One final convex quadratic solve gives a rational local minimizer,
and the distance from the recovered parameter to the bracket boundary
gives a positive rational radius of local optimality
(Theorem~\ref{thm:exact-qp-local}).
\paragraph{CLS-hardness.}

Our starting point is the reduction of \citet{fearnley2025}, which
encodes a \CLS-hard problem involving a circuit with two inputs as
the computation of a KKT point of a high-dimensional quadratic
program. Our key observation is that the exponentially decreasing
weights assigned to successive gates make the resulting quadratic
strictly convex whenever the two input variables are fixed.
Consequently, regardless of the size of the circuit, its Hessian
has at most two negative eigenvalues. By introducing two unused
copy gates, we ensure that both negative eigenvalues are present
without affecting the circuit's output (Lemma~\ref{lem:hard-inertia}).
Combined with the recovery argument of \citet{fearnley2025}
(Lemma~\ref{lem:kkt-recovery}), this establishes
Theorem~\ref{thm:hardness}(i).
To extend hardness to cubic models, we consider
\[
    m(s)=a\bigl(p(s)-p(0)\bigr)+\frac13\|s\|^3,
    \qquad s\in[0,1]^d.
\]
where $p$ is the quadratic objective on $[0,1]^d$ constructed in part~(i)
of Theorem~\ref{thm:hardness} (i). 
We choose a scaling factor $a$ of polynomial encoding length such
that the cubic regularizer preserves both negative eigenvalues
\emph{at every feasible point}, while its gradient contribution
becomes sufficiently small relative to the quadratic.
A carefully chosen rounding of coordinates near the boundary
(Lemma~\ref{lem:box-snap}) then allows us to recover an approximate
KKT point of $p$ from any approximate first-order stationary point
of $m$, even at fixed absolute accuracy
(Theorem~\ref{thm:hardness}(ii)).

\section{Preliminaries}\label{sec:setup}
\paragraph{Second-order stationarity \& local minimizers.}
We minimize $f$ over a nonempty rational polyhedron
\[
\mathcal X=\{x\in\R^d:Ax\le b\},\qquad A\in\Q^{m\times d},\quad b\in\Q^m.
\]
Equalities may be represented by opposite inequalities. Vector norms are Euclidean and matrix norms are spectral unless otherwise specified. Define
\[
\mathcal A(x)=\{i:A_ix=b_i\},\quad A'(x)=A_{\mathcal A(x)},\quad
P(x)=I-A'(x)^\top\bigl(A'(x)A'(x)^\top\bigr)^\dagger A'(x).
\]
Thus $P(x)$ is the orthogonal projector onto $\ker A'(x)$, with $P(x)=I$ if no row is active. At a fixed rational projection scale $L>0$, we define
\begin{equation}\label{eq:gradient-map}
g_\pi^f(x)=L\left(\pi_{\mathcal X}\left(x-\frac{\nabla f(x)}L\right)-x\right),
\end{equation}
where $\pi_{\mathcal X}$ is Euclidean projection and $g^f_\pi(x)$ is the gradient mapping (also abbreviated by $g_\pi(x)$). For the smooth objective in the outer loop, we take $L=L_1$. We also use the fixed subspace and projector
\[
V=\operatorname{span}(\mathcal X-\mathcal X),\qquad \Pi=\pi_V.
\]
The projector $\Pi$ depends only on the feasible affine hull. For symmetric $H$, the notation $H|_V$ denotes its restriction in an orthonormal basis, used only to define eigenvalues. Eigenvalues are ordered increasingly, and we set $\lambda_2(H|_V)=+\infty$ when $\dim V\le1$. 
Unless otherwise specified, $\|\cdot\|$ denotes the Euclidean norm for vectors and the spectral norm for matrices.

\begin{definitionbox}
\begin{definition}[$(\eps_G,\eps_H)$-SOSP]\label{def:sosp}
For $\eps_G,\eps_H>0$, a feasible point $x$ is an $(\eps_G,\eps_H)$-second-order stationary point if
\begin{align}
\norm{g_\pi(x)}&\le\eps_G,\label{eq:sosp-first} \tag{First-order}\\
s^\top\nabla^2f(x)s&\ge-\eps_H\norm s^2\qquad\text{for every }s\in\ker A'(x). \tag{Second-order} \label{eq:sosp-second}
\end{align}
The second condition is equivalent to $\lambda_{\min}\!\left(P(x)\nabla^2 f(x)P(x)\right)\ge-\eps_H$.
\end{definition}
\end{definitionbox}

This is the SOSP1 notion of \citet{lu2020}, also used in
\citet[Definition~4.4]{kontogiannis2026}; its exact version is
a classical SOSP notion introduced in \citep[Proposition~3.3.1]{bertsekas1999}. 
We use~\eqref{eq:sosp-first} as the projected-gradient formulation of
approximate first-order stationarity. On a box, Lemma~\ref{lem:box-snap}
relates it to the coordinatewise KKT inequalities~\eqref{eq:coordinate-kkt}
by rounding coordinates that lie close to the boundary.
Notably, when $x$, the projection scale, the tolerances, and the derivatives $\nabla f(x)$ and $\nabla^2 f(x)$ are given as rational data, checking whether $x$ is an approximate SOSP can be done in polynomial bit time.


\begin{definitionbox}
\begin{definition}[Local minimizer]
A point $x^\star\in\mathcal X$ is a local minimizer of $f$
over $\mathcal X$ if there exists $r>0$ such that
\[
    f(x^\star)\leq f(x)
    \qquad
    \text{for every }x\in\mathcal X
    \text{ with }\|x-x^\star\|\leq r.
\]
We call any such $r$ a radius of local optimality.
\end{definition}
\end{definitionbox}

Every local minimizer is an exact SOSP, whereas the converse
need not hold. 
For a polyhedron ${\mathcal C}=\{s:As\le b\}$, let
\[
N_{\mathcal C}(s)=\{z:z^\top(u-s)\le0\text{ for all }u\in {\mathcal C}\}
\]
be the outward normal cone. 
For a nonempty set $S\subseteq\mathbb R^d$, write
$\operatorname{dist}(z,S)=\inf_{y\in S}\|z-y\|$ for the Euclidean
distance from $z$ to $S$.

\paragraph{Smoothness, binary data and derivative access.}
We consider the following assumptions.
\begin{assumption}[Smoothness and lower bound]\label{ass:smooth}
The function $f$ is $C^2$ on a neighborhood of $\mathcal X$, is bounded below on $\mathcal X$ by $f_{\inf}$, and satisfies, for $x,y\in\mathcal X$,
\[
\norm{\nabla f(x)-\nabla f(y)}\le L_1\norm{x-y},\qquad
\norm{\nabla^2f(x)-\nabla^2f(y)}\le\rho\norm{x-y},
\]
where $L_1\ge1$ and $\rho>0$ are rational. A rational $x_0\in\mathcal X$ is given, and $\Delta=f(x_0)-f_{\inf}$.
\end{assumption}

\begin{assumption}[Finite-precision derivative access]\label{ass:oracle}
At rational $x\in\mathcal X$ and integer precision $p\ge0$, an oracle returns a binary rational vector $\widehat g$ and a symmetric binary rational matrix $\widehat H$ with
\[
\norm{\widehat g-\nabla f(x)}\le2^{-p},\qquad
\norm{\widehat H-\nabla^2f(x)}\le2^{-p}.
\]
Its bit cost is polynomial in $p$, $\bits(x)$, and its description length; its output length is charged to this cost. Rational upper bounds on $\norm{\nabla f(x_0)}$ and $\norm{\nabla^2f(x_0)}$ are supplied.
\end{assumption}
Let $B$ denote the total fixed input length, including these bounds, $A,b,x_0,L_1,\rho$, and the oracle description. Rational convex QPs and projections are charged their polynomial cost \cite{kozlov1980}, including the cost of reading their inputs. An arbitrary rational accuracy contributes its full encoding length; for a power of two in $(0,1]$, this is logarithmic in its reciprocal.

\paragraph{The spectral class.} Next, we formally define the spectral promise which characterizes the computational landscape of constrained cubic regularization.

\begin{definitionbox}
\begin{definition}[Spectral promise $\mathcal S(c)$]\label{def:spectral}
For $c\ge0$, a twice continuously differentiable function belongs to
$\mathcal S(c)$ on $\mathcal X$ if
\[
\lambda_2(\nabla^2 f(x)|_V)\ge-c\qquad\text{for every }x\in\mathcal X.
\]
Membership in $\mathcal S(0)$ says that at most one negative Hessian direction
remains on the feasible affine hull. For $\dim V\le1$ the condition is automatic.
\end{definition}
\end{definitionbox}

The outer algorithm only needs the inequality at its query points. A global
$\mathcal S(c)$ certificate is sufficient, but is not an input that the algorithm must verify over the entire domain. 

\paragraph{The cubic model step.}

The cubic model of interest is the following.

\begin{definitionbox}
\begin{definition}[The cubic model]
Consider the rational model
\begin{equation}\label{eq:cubic}
m(s)=g^\top s+\tfrac12s^\top Hs+\tfrac\rho3\norm s^3,
\qquad s \in  \mathcal C=\{s:As\le b\},\qquad 0\in \mathcal C,
\tag{Cubic model}
\end{equation}
where $H$ is symmetric and $\rho>0$. Given rational $L,\eta,\tau>0$, we seek
\begin{equation}\label{eq:model-requirements}
\begin{gathered}
s\in \mathcal C,\qquad m(s)\le0,\qquad\norm{g_\pi^m(s)}\le\eta,\tag{Cubic goal} \\
y^\top\nabla^2m(s)y\ge-\tau\norm y^2\quad\text{for every }y\in\ker A'_{\mathcal C}(s).
\end{gathered}
\end{equation}   
\end{definition}
\end{definitionbox}

These are local second-order conditions; a global model minimizer is unnecessary.
We use $\mathcal C$ only for a feasible step set.


\section{Computing a constrained cubic step} \label{sec:cubic}\label{sec:inner}
In this section, we prove the following main result which shows that we can compute a cubic model step in time polynomial in the input length and the logarithm of the inverse accuracy.


\begin{theorembox}
\begin{theorem}[Polynomial-time computation of a cubic model step]\label{thm:inner}
If $H|_{V}$ has at most one strictly negative eigenvalue, a deterministic algorithm (Algorithm \ref{alg:inner}) computes a rational point satisfying~\eqref{eq:model-requirements}. Its bit cost and output length are polynomial in the total encoding length of $A,b,g,H,\rho,L,\eta,\tau$. For power-of-two tolerances in $(0,1]$, the accuracy dependence is polynomial in $\log(1/\eta)+\log(1/\tau)$. The polyhedron ${\mathcal{C}}$ may be unbounded.
\end{theorem}
\end{theorembox}

To prove the theorem, we will locate a local minimum of a slightly regularized model, approximate it, and recover a face on which the second-order condition survives.
The remainder of this section provides the proof of Theorem \ref{thm:inner}. 
The scalar reformulation and localization procedure developed in this section will also serve as the starting point for our exact local minimization algorithm for quadratic programs in Section \ref{sec:quadratic}.

\subsection{Reduction to the affine hull}

Because $0\in {\mathcal C}$, the next lemma shows that replacing $(g,H)$ by
$(\Pi g,\Pi H\Pi)$ preserves every condition in
\eqref{eq:model-requirements}. We therefore work in ambient rational coordinates without introducing irrational orthonormal bases into the algorithm.

\begin{lemmabox}
\begin{lemma}[Affine-hull reduction]\label{lem:reduction}
Let $\mathcal X=\{x\in\mathbb R^d:Ax\le b\}$ be a nonempty rational
polyhedron. Let $V=\operatorname{span}(\mathcal X-\mathcal X)$ and let
$\Pi$ denote the orthogonal projector onto $V$. The matrix $\Pi$ is
rational and can be computed in time polynomial in the encoding length
of $(A,b)$ in the bit model. Its encoding length is also polynomial
in that of $(A,b)$. Fix $x\in\mathcal X$ and let $\mathcal C=\mathcal X-x$ be the feasible
step set. Then $\ker A'(x)\subseteq V$ and $\mathcal C\subseteq V$.
Hence, Euclidean projection onto $\mathcal C$ satisfies
\begin{equation}\label{eq:projection-compression}
    \pi_{\mathcal C}(z)=\pi_{\mathcal C}(\Pi z)
    \qquad\text{for every }z\in\mathbb R^d.
\end{equation}

A feasible step $s\in\mathcal C$ satisfies~\eqref{eq:model-requirements}
for the cubic model with coefficients $(g,H)$ if and only if it satisfies
the same requirements with coefficients $(\Pi g,\Pi H\Pi)$.
The eigenvalues of $\Pi H\Pi$ are those of $H|_V$ together with
$d-\dim V$ additional zeros.
\end{lemma}
\end{lemmabox}

\begin{proof}
Fix $x\in\mathcal X$ and $u\in\ker A'(x)$. For every row $i$ active
at $x$, we have $A_i u=0$, so $A_i(x\pm tu)=b_i$ for every $t$.
Each inactive row has strictly positive slack at $x$. Since there are
finitely many rows, there exists $t>0$ small enough that both
$x+tu$ and $x-tu$ belong to $\mathcal X$. Hence
\[
    u=\frac{(x+tu)-(x-tu)}{2t}\in V.
\]
This proves $\ker A'(x)\subseteq V$ for every $x\in\mathcal X$.

We next compute $\Pi$. Call row $i$ universally tight if
$A_i w=b_i$ for every $w\in\mathcal X$. To identify these rows, solve
for each $i$ the rational linear program
\[
    \max_{w,q}\bigl\{q:
    Aw\le b,\quad 0\le q\le 1,\quad q\le b_i-A_iw\bigr\}.
\]
The program is feasible because $\mathcal X$ is nonempty, and its
objective is bounded by $1$. Its optimum is positive exactly when
some $w\in\mathcal X$ satisfies $A_iw<b_i$.

Let $F$ be the affine space defined by the universally tight rows.
We show that $F=\operatorname{aff}(\mathcal X)$. By construction,
$\mathcal X\subseteq F$. For each remaining row $i$, choose a feasible
point at which row $i$ has positive slack. Average these points together
with any one point of $\mathcal X$, and denote the average by $\bar w$.
All slacks are nonnegative at every point in this average, and each
remaining row has positive slack at one of them. Thus every remaining
row is strictly satisfied at $\bar w$. By continuity and finiteness
of the row set, a relative neighborhood of $\bar w$ in $F$ is contained
in $\mathcal X$. This neighborhood affinely spans $F$, proving
$F=\operatorname{aff}(\mathcal X)$.

Choose a maximal linearly independent subset of the universally tight
rows and form the matrix $E$ from their normals. Since $F$ is nonempty,
the corresponding equalities still define $F$. Its direction space is
therefore $V=\ker E$. If $E$ has at least one row, it has full row rank,
and the orthogonal projector onto its kernel is
\begin{equation}\label{eq:rational-projector}
    \Pi=I-E^\top(EE^\top)^{-1}E.
\end{equation}
If $E$ has no rows, then $V=\mathbb R^d$ and $\Pi=I$.
The construction uses one rational linear program per input row,
followed by exact rational linear algebra. These operations take
polynomially many bit operations. After clearing denominators,
determinant bounds give polynomial encoding length for the entries
of $(EE^\top)^{-1}$ and hence of $\Pi$.

Now fix $x\in\mathcal X$ and put $\mathcal C=\mathcal X-x$.
Every $u\in\mathcal C$ is a difference of two points of $\mathcal X$,
so $u\in V$. For every $z\in\mathbb R^d$ and $u\in\mathcal C$,
orthogonality gives
\[
    \|z-u\|^2=\|\Pi z-u\|^2+\|(I-\Pi)z\|^2.
\]
The second term is independent of $u$. Minimizing over
$u\in\mathcal C$ proves~\eqref{eq:projection-compression}.

Let $\widetilde m$ be the cubic model obtained from $m$ by replacing
$(g,H)$ with $(\Pi g,\Pi H\Pi)$. For every $v\in V$, the identities
$\Pi v=v$ and $\Pi^\top=\Pi$ give
\[
    (\Pi g)^\top v=g^\top v,
    \qquad
    v^\top\Pi H\Pi v=v^\top Hv.
\]
The cubic term is unchanged, so $\widetilde m=m$ on all of $V$.
In particular, the model-decrease condition agrees at every feasible
step $s$. Moreover, since $s\in V$, direct differentiation gives
\[
    \nabla\widetilde m(s)
    =\Pi g+\Pi H\Pi s+\rho\|s\|s
    =\Pi\nabla m(s).
\]
Thus, for every scale $L>0$, equation~\eqref{eq:projection-compression}
and $\Pi s=s$ imply
\[
    \pi_{\mathcal C}\!\left(s-L^{-1}\nabla m(s)\right)
    =\pi_{\mathcal C}\!\left(\Pi(s-L^{-1}\nabla m(s))\right)
    =\pi_{\mathcal C}\!\left(s-L^{-1}\nabla\widetilde m(s)\right).
\]
The two projected-gradient mappings therefore agree exactly.

For the second-order condition, the rows active at $s$ in $\mathcal C$
are precisely those active at $x+s$ in $\mathcal X$. By the first
paragraph, every $y\in\ker A'_{\mathcal C}(s)$ belongs to $V$.
Hence $s+ty\in V$ for every $t\in\mathbb R$, and the identity
$\widetilde m(s+ty)=m(s+ty)$ can be differentiated twice at $t=0$
to obtain
\[
    y^\top\nabla^2\widetilde m(s)y
    =y^\top\nabla^2m(s)y.
\]
This proves equivalence of all conditions in~\eqref{eq:model-requirements}.

Finally, in an orthonormal basis adapted to $V\oplus V^\perp$,
$\Pi H\Pi$ is block diagonal with blocks $H|_V$ and $0$. This gives
the claimed spectrum. More generally, if $K$ is symmetric and
$Kv=0$ for every $v\in V$, then adding $\tfrac12s^\top Ks$ leaves
the model value and gradient unchanged on $V$ and contributes zero curvature along every $y\in V$. 
\end{proof}


\subsection{Rank-one decomposition}
After compression, $H$ has at most one negative eigenvalue in the ambient
space. The positive semidefinite case is a convex cubic problem. In the
remaining case we use the following rational factorization.

\begin{lemmabox}
\begin{lemma}[Rank-one decomposition]\label{lem:inertia}
If rational symmetric $H$ has exactly one negative eigenvalue, one can compute $H=Q-\kappa vv^\top$, with rational $Q,v$, $Q\succeq0$, and rational $\kappa>0$, using polynomially many bit operations. If $B_H$ is the encoding length of $H$, these data admit a common denominator and numerators with $\mathcal O(d(B_H+\log(d+1)))$ bits.
\end{lemma}
\end{lemmabox}

\begin{proof}
Clear a common denominator of $H$, giving integer entries of $\mathcal O(B_H)$ bits. Eliminate positive diagonal pivots until the remaining Schur complement has a negative diagonal entry or has zero diagonal and a nonzero off-diagonal entry. A negative diagonal gives a negative coordinate direction. In the second case, an off-diagonal entry $a\ne0$ gives a negative vector with entries $1,-\operatorname{sign}(a)$. Inertia rules out a zero remaining block before finding a negative direction.

Let $I$ index the eliminated positive-definite principal block and let $z$ be the selected remaining vector. Lift it by
$w_I=-H_{II}^{-1}H_{I,I^c}z$ and $w_{I^c}=z$.
Then $w^\top Hw<0$. Cramer's rule expresses $w$ with a common denominator and numerators given by determinants of order at most $d$, each of bit length $\mathcal O(d(B_H+\log(d+1)))$.

Set $\gamma=-w^\top Hw>0$, $v=Hw$, $\kappa=1/\gamma$, and $Q=H+\kappa vv^\top$. The restriction of $H$ to $\{y:w^\top Hy=0\}$ is positive semidefinite; a negative vector there, together with $w$, would give two negative directions. For any $x$, the vector $y=x+(w^\top Hx)w/\gamma$ belongs to that subspace and satisfies $x^\top Qx=y^\top Hy\ge0$.

For the common-denominator claim, write $H=H_0/D_H$ and $w=w_0/D_w$ with integer data. Set $a=-w_0^\top H_0w_0>0$ and $u=H_0w_0$. Then
\[
v=\frac{u}{D_HD_w},\qquad
\kappa=\frac{D_HD_w^2}{a},\qquad Q=\frac{aH_0+uu^\top}{D_Ha}.
\]
The product of the displayed denominators and the corresponding numerators have the claimed length. Rational elimination and arithmetic use polynomially many bit operations.
\end{proof}

\subsection{The scalar value function and lifting}
When $H$ has one negative eigenvalue, Lemma \ref{lem:inertia} gives $H=Q-\kappa vv^\top$ with $Q\succeq0$ and $\kappa>0$. For a small rational $\alpha>0$, define

\begin{definitionbox}
\begin{equation}\label{eq:scalar-reduction}
\begin{aligned}
C_\alpha(s)&=g^\top s+\tfrac12s^\top Qs+\tfrac\rho3\norm s^3+\tfrac\alpha2\norm s^2,\\
s(t)&=\argmin_{s\in {\mathcal{C}}}\{C_\alpha(s)-\kappa t v^\top s\},\\
\Phi(t)&=C_\alpha(s(t))-\kappa t v^\top s(t)+\tfrac\kappa2t^2.
\end{aligned}
\tag{Lifting}
\end{equation}
\end{definitionbox}
Writing $m_\alpha(s)=m(s)+\alpha\norm{s}^2/2$, we obtain 
\[
m_\alpha(s)
=C_\alpha(s)-\frac{\kappa}{2}(v^\top s)^2
= C_\alpha(s) + \min_{t\in\mathbb R}
\left\{-\kappa t\,v^\top s+\frac{\kappa}{2}t^2\right\}
\]
Therefore, we have the following reformulation:
\[
\begin{aligned}
\min_{s\in\mathcal C}m_\alpha(s)
&=\min_{s\in\mathcal C}\min_{t\in\mathbb R}
\{C_\alpha(s)-\kappa t\,v^\top s+\frac{\kappa}{2}t^2\}\\
&=\min_{t\in\mathbb R}\min_{s\in\mathcal C}
\{C_\alpha(s)-\kappa t\,v^\top s+\frac{\kappa}{2}t^2\}\\
&={\min_{t\in\mathbb R}\Phi(t)}.
\end{aligned}
\]
Here \(C_\alpha\) is strongly convex; all the nonconvexity in $m_a$ comes from the single negative square. 
The following lemma is the bridge from the original high-dimensional nonconvex cubic problem to a one-dimensional search whose evaluations require only convex optimization.

\begin{lemmabox}
\begin{lemma}[Lifting]\label{lem:lifting}
For $t,u\in\R$,
\[
\norm{s(t)-s(u)}\le\frac{\kappa\norm v}{\alpha}|t-u|,\qquad
\Phi'(t)=\kappa(t-v^\top s(t)),\qquad
\Lip(\Phi')\le\kappa+\frac{\kappa^2\norm v^2}{\alpha}.
\]
Moreover,
\[
m_\alpha(s)\ge\Phi(v^\top s),\qquad
m_\alpha(s(t))=\Phi(t)-\tfrac\kappa2(t-v^\top s(t))^2.
\]
Every local minimum $t^*$ of $\Phi$ lifts to a local minimum $s(t^*)$ of $m_\alpha$; i.e., $m_\alpha(s(t^*))=\Phi(t^*)$. 
If $\Phi(t^*)\le\Phi(0)$, then $m_\alpha(s(t^*))\le0$.
\end{lemma}
\end{lemmabox}

\begin{proof}
Recall that
\[
m_\alpha(s)
=
C_\alpha(s)-\frac{\kappa}{2}(v^\top s)^2.
\]
Since $Q\succeq 0$ and $\alpha>0$, the function $C_\alpha$
is differentiable and $\alpha$-strongly convex. For every
$t\in\mathbb R$, the function
\[
F_t(s):=C_\alpha(s)-\kappa t v^\top s
\]
is also $\alpha$-strongly convex. Moreover,
\[
F_t(s)
\ge
\frac{\alpha}{2}\|s\|^2
-
\|g-\kappa t v\|\,\|s\|,
\]
so $F_t$ is coercive. Because $\mathcal C$ is nonempty,
closed, and convex, $F_t$ attains its minimum over
$\mathcal C$ at a unique point $s(t)$.

We first establish the Lipschitz continuity of $s(\cdot)$.
Fix $t,u\in\mathbb R$ and write
$s_t=s(t)$, $s_u=s(u)$, and $d=s_t-s_u$.
The variational inequalities characterizing the two minimizers
give
\[
\langle \nabla C_\alpha(s_t)-\kappa t v,\,
        s_u-s_t\rangle\ge 0,
\qquad
\langle \nabla C_\alpha(s_u)-\kappa u v,\,
        s_t-s_u\rangle\ge 0.
\]
Adding these inequalities and using strong convexity yields
\[
\alpha\|d\|^2
\le
\langle \nabla C_\alpha(s_t)-\nabla C_\alpha(s_u),d\rangle
\le
\kappa(t-u)v^\top d.
\]
By Cauchy--Schwarz,
\[
\alpha\|d\|^2
\le
\kappa |t-u|\,\|v\|\,\|d\|.
\]
If $d\ne 0$, division by $\alpha\|d\|$ gives
\[
\|s(t)-s(u)\|
\le
\frac{\kappa\|v\|}{\alpha}|t-u|.
\]
The same inequality holds trivially if $d=0$.

Next, define
\[
\psi(t)
:=
\Phi(t)-\frac{\kappa}{2}t^2
=
\min_{s\in\mathcal C}
\{C_\alpha(s)-\kappa t v^\top s\}.
\]
For any $t,h\in\mathbb R$, evaluating the problem defining
$\psi(t+h)$ at $s(t)$ gives
\[
\psi(t+h)\le \psi(t)-\kappa h v^\top s(t).
\]
Conversely, evaluating the problem defining $\psi(t)$
at $s(t+h)$ gives
\[
\psi(t)\le \psi(t+h)+\kappa h v^\top s(t+h).
\]
Therefore,
\[
-\kappa h v^\top\bigl(s(t+h)-s(t)\bigr)
\le
\psi(t+h)-\psi(t)+\kappa h v^\top s(t)
\le 0.
\]
Using the Lipschitz estimate already established, we obtain
\[
\left|
\psi(t+h)-\psi(t)+\kappa h v^\top s(t)
\right|
\le
\kappa |h|\,\|v\|\,\|s(t+h)-s(t)\|
\le
\frac{\kappa^2\|v\|^2}{\alpha}h^2.
\]
Dividing by $|h|$ and letting $h\to 0$ proves that
$\psi$ is differentiable and
\[
\psi'(t)=-\kappa v^\top s(t).
\]
Consequently,
\[
\Phi'(t)=\kappa\bigl(t-v^\top s(t)\bigr).
\]
For any $t,u\in\mathbb R$, this formula gives
\begin{align*}
|\Phi'(t)-\Phi'(u)|
&\le
\kappa|t-u|
+
\kappa\|v\|\,\|s(t)-s(u)\|\\
&\le
\left(
\kappa+\frac{\kappa^2\|v\|^2}{\alpha}
\right)|t-u|,
\end{align*}
which proves the asserted Lipschitz bound.

We now establish the value relations.
For any $s\in\mathcal C$, evaluating the minimization
defining $\Phi(t)$ at $s$, with $t=v^\top s$, yields
\begin{align*}
\Phi(v^\top s)
&\le
C_\alpha(s)-\kappa(v^\top s)^2
+\frac{\kappa}{2}(v^\top s)^2\\
&=
C_\alpha(s)-\frac{\kappa}{2}(v^\top s)^2
=
m_\alpha(s).
\end{align*}
Furthermore, for every $t\in\mathbb R$,
\begin{align*}
\Phi(t)
&=
C_\alpha(s(t))-\kappa t v^\top s(t)
+\frac{\kappa}{2}t^2\\
&=
m_\alpha(s(t))
+\frac{\kappa}{2}\bigl(t-v^\top s(t)\bigr)^2.
\end{align*}
Rearranging proves the stated identity.

Let $t^*$ be a local minimum of $\Phi$, and set
$s^*=s(t^*)$. Since $\Phi$ is differentiable on
$\mathbb R$, we get that $\Phi'(t^*)=0$.
Because $\kappa>0$, the derivative formula implies
\[
t^*=v^\top s^*.
\]
The preceding identity therefore gives
\[
m_\alpha(s^*)=\Phi(t^*).
\]
Choose $r>0$ such that
\[
\Phi(t)\ge\Phi(t^*)
\qquad\text{whenever }|t-t^*|<r,
\]
and let $\delta=r/(1+\|v\|)$.
For every $s\in\mathcal C$ with $\|s-s^*\|<\delta$,
\[
|v^\top s-t^*|
=
|v^\top(s-s^*)|
\le
\|v\|\,\|s-s^*\|
<r.
\]
It follows that
\[
m_\alpha(s)
\ge
\Phi(v^\top s)
\ge
\Phi(t^*)
=
m_\alpha(s^*).
\]
Thus $s^*$ is a local minimum of $m_\alpha$ over
$\mathcal C$.

Finally, since $0\in\mathcal C$ and $C_\alpha(0)=0$,
\[
\Phi(0)=\min_{s\in\mathcal C}C_\alpha(s)\le 0.
\]
Hence, if $\Phi(t^*)\le\Phi(0)$, then
\[
m_\alpha(s(t^*))=\Phi(t^*)\le\Phi(0)\le 0,
\]
as claimed.
\end{proof}


\paragraph{Localization without unimodality.}

\begin{figure}[htbp]
\centering\includegraphics[width=.72\linewidth]{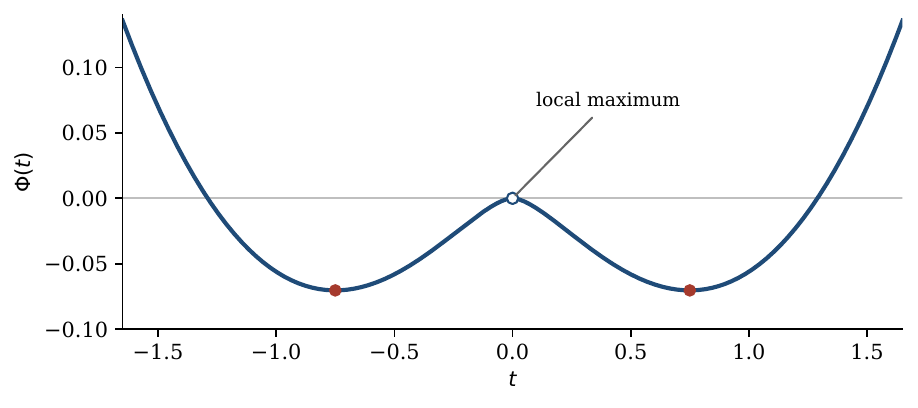}
\caption{A scalar value function with two local minima. This is the exact
one-dimensional construction with ${\mathcal{C}}=\R$, $g=0$, $H=-1$, $\rho=1$,
$Q=0$, $\kappa=v=1$, and $\alpha=1/4$.
Here $s(t)=\operatorname{sign}(t)(\sqrt{1/16+4|t|}-1/4)/2$.
The minima are at $t=\pm3/4$; the point $t=0$ is stationary but is a
local maximum. Therefore $\Phi$ may not be unimodal.}
\label{fig:scalar}
\end{figure}

However, reducing the problem to one scalar variable does not make it convex or give it a unique minimum (see Figure \ref{fig:scalar}).

The cubic growth makes an initial bracket available from the input data. The endpoints derived in the following lemma enclose a region containing a local minimum, where neither endpoint can be a minimizer.

\begin{lemmabox}
\begin{lemma}[Initial bracket]\label{lem:bracket}
For rational $g_0\ge\norm g$ and $v_0\ge\max\{1,\norm v\}$, set
$T=1+\frac{g_0}\kappa+\frac{32\kappa v_0^3}\rho$.
Then $$\Phi(-T),\Phi(T)\ge\kappa T^2/6>0\ge\Phi(0).$$
\end{lemma}
\end{lemmabox}

\begin{proof}
Since $Q\succeq0$, $\alpha>0$, $\|g\|\le g_0$, and
$\|v\|\le v_0$, for every $s\in\mathcal C$ and
$t\in\mathbb R$ we have
\[
C_\alpha(s)-\kappa t v^\top s
\ge
\frac{\rho}{3}\|s\|^3
-
(g_0+\kappa v_0|t|)\|s\|.
\]
Taking the minimum over $s\in\mathcal C$, and then relaxing
the possible radii to all $r\ge0$, gives
\[
\Phi(t)
\ge
\frac{\kappa}{2}t^2
+
\min_{r\ge0}
\left\{
\frac{\rho}{3}r^3-(g_0+\kappa v_0|t|)r
\right\}.
\]
For any $a\ge0$, the function $\rho r^3/3-ar$ on
$[0,\infty)$ is minimized at $r=\sqrt{a/\rho}$,
with minimum value $-2a^{3/2}/(3\sqrt{\rho})$.
Hence,
\[
\Phi(t)
\ge
\frac{\kappa}{2}t^2
-
\frac{2}{3\sqrt{\rho}}
(g_0+\kappa v_0|t|)^{3/2}.
\]

By the definition of $T$, we have
$T\ge g_0/\kappa$ and
$T\ge32\kappa v_0^3/\rho$.
Since $v_0\ge1$, the first inequality implies
\[
g_0+\kappa v_0T
\le
\kappa T+\kappa v_0T
\le
2\kappa v_0T.
\]
Using the second inequality, we obtain
\[
\frac{2}{3\sqrt{\rho}}
(g_0+\kappa v_0T)^{3/2}
\le
\frac{2}{3\sqrt{\rho}}(2\kappa v_0T)^{3/2}
=
\frac{\kappa T^2}{3}
\sqrt{\frac{32\kappa v_0^3}{\rho T}}
\le
\frac{\kappa T^2}{3}.
\]
Therefore,
\[
\Phi(\pm T)
\ge
\frac{\kappa T^2}{2}-\frac{\kappa T^2}{3}
=
\frac{\kappa T^2}{6}>0.
\]
Finally, $0\in\mathcal C$ and $C_\alpha(0)=0$ imply
\[
\Phi(0)=\min_{s\in\mathcal C}C_\alpha(s)\le0,
\]
which proves the claimed bracket.
\end{proof}


The three-point search below permits a prescribed error in each value evaluation.
It halves the interval without assuming a unique minimum or deciding the exact
order of nearly equal values. 
\begin{algorithmbox}{Scalar localization with approximate values}\label{alg:scalar}
\small
\textbf{Input:} the bracket in Lemma~\ref{lem:bracket}, rational final interval half-width $h>0$, and rational accumulated error in the final bracket $E > 0$.
\\ \\
Set $K=\max\{0,\lceil\log_2(T/h)\rceil\}$ and precision $\omega=E/[2(K+1)]$.
Initialize $(a,c,b)=(-T,0,T)$ and evaluate $\widehat\Phi(0)$.
Every stored value satisfies $|\widehat\Phi(t)-\Phi(t)|\le\omega$.
\par\smallskip\noindent\textbf{For $k=0,\ldots,K-1$:}
\begin{enumerate}[leftmargin=*,itemsep=3pt,topsep=3pt]
\item Set $t_-=(a+c)/2$ and $t_+=(c+b)/2$; evaluate and cache their approximate values if needed.
\item Choose a minimizer of $\widehat\Phi$ among $t_-,c,t_+$, breaking ties arbitrarily.
\item If $t_-$ was chosen, replace $(a,c,b)$ by $(a,t_-,c)$.
If $t_+$ was chosen, replace it by $(c,t_+,b)$.
If $c$ was chosen, replace it by $(t_-,c,t_+)$.
\end{enumerate}
\noindent Return the final center $c$.
\end{algorithmbox}

\begin{lemmabox}
\begin{lemma}[An approximate bracket]\label{lem:localization}
Let $K$ and $\omega$ be as in Algorithm~\ref{alg:scalar}, and set
$\ell =T/2^K\le h$. The final interval is
$[c-\ell ,c+\ell ]$, and
\begin{equation}\label{eq:approximate-bracket}
\Phi(c)\le\Phi(0)+E\le E,\qquad
\Phi(c\pm\ell )\ge\Phi(c)-E.
\end{equation}
The algorithm uses at most $2K+1$ value evaluations. All query points are
rational, with encoding lengths $\mathcal O(\bits(T)+K)$.
\end{lemma}
\end{lemmabox}

\begin{proof}
Let $(a_k,c_k,b_k)$ denote the triple after $k$ iterations,
so that $(a_0,c_0,b_0)=(-T,0,T)$.
We prove by induction that, for every $k=0,\ldots,K$,
\begin{align}
c_k&=\frac{a_k+b_k}{2},
&
\frac{b_k-a_k}{2}&=\frac{T}{2^k},
\label{eq:bracket-geometry-proof}\\
\Phi(c_k)&\le\Phi(0)+2k\omega,
&
\min\{\Phi(a_k),\Phi(b_k)\}
&\ge\Phi(c_k)-2k\omega.
\label{eq:bracket-values-proof}
\end{align}
For $k=0$, the geometric identities follow from the
initialization, while the value inequalities follow from
Lemma~\ref{lem:bracket}.

Suppose that the assertions hold after $k<K$ iterations.
Define
\[
t_{k,-}=\frac{a_k+c_k}{2},
\qquad
t_{k,+}=\frac{c_k+b_k}{2},
\qquad
S_k=\{t_{k,-},c_k,t_{k,+}\}.
\]
Let $p_k\in S_k$ be the point selected by the algorithm.
Thus
\[
\widehat\Phi(p_k)\le\widehat\Phi(u)
\qquad\text{for every }u\in S_k,
\]
regardless of how ties are resolved. Since every stored
value has absolute error at most $\omega$, we obtain
\begin{equation}
\Phi(p_k)
\le\widehat\Phi(p_k)+\omega
\le\widehat\Phi(u)+\omega
\le\Phi(u)+2\omega
\qquad(u\in S_k).
\label{eq:*}
\end{equation}
The new center is $c_{k+1}=p_k$. Taking $u=c_k$ in
\eqref{eq:*} and applying the induction hypothesis gives
\[
\Phi(c_{k+1})
\le\Phi(c_k)+2\omega
\le\Phi(0)+2(k+1)\omega.
\]

We next verify the endpoint bounds. Under each of the
three update rules, every new endpoint belongs either
to $S_k$ or to the set of old endpoints $\{a_k,b_k\}$.
Let $w$ be either $a_{k+1}$ or $b_{k+1}$.

If $w\in S_k$, \eqref{eq:*} gives
\[
\Phi(w)
\ge\Phi(c_{k+1})-2\omega
\ge\Phi(c_{k+1})-2(k+1)\omega.
\]
If instead $w\in\{a_k,b_k\}$, the induction hypothesis
and \eqref{eq:*} with $u=c_k$ give
\[
\Phi(w)
\ge\Phi(c_k)-2k\omega
\ge\Phi(c_{k+1})-2(k+1)\omega.
\]
Thus the endpoint inequality in
\eqref{eq:bracket-values-proof} holds at iteration $k+1$.

Write
$\ell_k=(b_k-a_k)/2=T/2^k$. Then
\[
a_k=c_k-\ell_k,\qquad b_k=c_k+\ell_k,
\qquad
t_{k,-}=c_k-\frac{\ell_k}{2},
\qquad
t_{k,+}=c_k+\frac{\ell_k}{2}.
\]
The three possible updated triples are
\[
(a_{k+1},c_{k+1},b_{k+1})
=
\begin{cases}
(c_k-\ell_k,\ c_k-\ell_k/2,\ c_k),
    & p_k=t_{k,-},\\
(c_k-\ell_k/2,\ c_k,\ c_k+\ell_k/2),
    & p_k=c_k,\\
(c_k,\ c_k+\ell_k/2,\ c_k+\ell_k),
    & p_k=t_{k,+}.
\end{cases}
\]
In every case, the new center is the midpoint of the
new interval, and its half-width is
$\ell_k/2=T/2^{k+1}$. This completes the induction.

At termination, let $c=c_K$ and
$\ell =T/2^K$. By the definition of $K$,
$\ell \le h$, and the final interval is
$[c-\ell ,c+\ell ]$.
Moreover, since $\omega=E/[2(K+1)]$,
\[
2K\omega=\frac{K}{K+1}E\le E.
\]
Applying \eqref{eq:bracket-values-proof} at $k=K$
therefore yields
\[
\Phi(c)\le\Phi(0)+E\le E,
\qquad
\Phi(c-\ell ),\Phi(c+\ell )
\ge\Phi(c)-E,
\]
which proves \eqref{eq:approximate-bracket}.

There is one initial value evaluation at zero.
Each iteration introduces at most two further
evaluations, at $t_{k,-}$ and $t_{k,+}$; the value
at the current center is already stored.
Hence the total number of evaluations is at most
$2K+1$.

Finally, all three points in the initial triple are
integer multiples of $T$. Inductively, if the triple
after $k$ iterations consists of integer multiples
of $T/2^k$, its two quarter-points are integer
multiples of $T/2^{k+1}$, and the updated triple
has the same property. Consequently, every queried
point has the form
\[
t=\frac{jT}{2^q},
\qquad
0\le q\le K,
\qquad
|j|\le2^q,
\]
where the bound on $j$ follows because all queries
remain in $[-T,T]$.
Writing $T=N/D$ with positive integers $N,D$,
such a point admits the rational representation
$t=\frac{jN}{2^qD}$.
Its numerator and denominator have total encoding
length $\mathcal O(\operatorname{bits}(T)+K)$.

When $K=0$, no updates are performed, and all
conclusions follow directly from the initialization
and the same bounds above.
\end{proof}



An approximate bracket need not contain a local minimum of $\Phi$ itself.
The algorithm returns a bracket center \(c\), and it turns out that one can compute a feasible point close to \(s(c)\) by solving a strongly convex problem. 
The next lemma proves that \(s(c)\) is close to an exact local minimum of a slightly perturbed cubic model. 
This perturbation is used only in the proof; the algorithm continues to evaluate the original $\Phi$ and $s(t)$.

\begin{lemmabox}
\begin{lemma}[Lifting an approximate bracket]\label{lem:perturbed-lifting}
For the output in Lemma~\ref{lem:localization}, define
\begin{equation}\label{eq:scalar-perturbation}
\begin{gathered}
\beta =\frac{4E}{\ell ^2},\qquad
{\kappa_\beta} =\frac{\kappa\beta }{\kappa+\beta },\\
g_c(s)=\tfrac{{\kappa_\beta}}2(v^\top s-c)^2,\qquad
m_{\alpha,c}=m_\alpha+g_c.
\end{gathered}
\end{equation}
There exists $t^*\in(c-\ell ,c+\ell )$ such that
$s^*=s(t^*)$ is a local minimum of $m_{\alpha,c}$ over $\mathcal C$ and
\begin{equation}\label{eq:perturbed-lift-bounds}
\begin{gathered}
m_{\alpha,c}(s^*)\le\Phi(0)+E\le E,\qquad
\norm{s(c)-s^*}\le\frac{\kappa\norm v}{\alpha}\ell ,\\
\nabla g_c(s^*)=\beta (t^*-c)v,\qquad
\norm{\nabla g_c(s^*)}\le\beta \ell \norm v,\\
0\preceq\nabla^2 g_c={\kappa_\beta} vv^\top
\preceq\beta \norm v^2 I.
\end{gathered}
\end{equation}
\end{lemma}
\end{lemmabox}

\begin{proof}
Let $$\Phi_{\rm pert}(t)=\Phi(t)+\tfrac{\beta }2(t-c)^2.$$
At either endpoint of the final interval,~\eqref{eq:approximate-bracket} gives
\[
\Phi_{\rm pert}(c\pm\ell )
\ge\Phi(c)-E+\frac{\beta }2\ell ^2
=\Phi(c)+E>\Phi_{\rm pert}(c).
\]
Continuity therefore gives a minimizer $t^*$ strictly inside that interval.
It is a local minimum on $\R$, satisfies
$\Phi_{\rm pert}(t^*)\le\Phi(c)\le\Phi(0)+E$, and, by
Lemma~\ref{lem:lifting}, obeys
\begin{equation}\label{eq:perturbed-scalar-critical}
0=\kappa(t^*-v^\top s(t^*))+\beta (t^*-c).
\end{equation}
To prove the lifting claim, consider the joint function
\begin{align*}
\mathcal F_c(s,t)&=m_\alpha(s)+\tfrac\kappa2(t-v^\top s)^2
                         +\tfrac{\beta }2(t-c)^2 \\ 
& =
\underbrace{C_\alpha(s)-\kappa t\,v^\top s}_{\text{depends on }s}
+
\underbrace{\frac{\kappa}{2}t^2+\frac{\beta}{2}(t-c)^2}_{\text{constant when }t\text{ is fixed}}
\end{align*}
For fixed $t$, the unique minimizer
over $\mathcal C$ is $s(t)$, by the definition of $s(t)$ and strong
convexity of the inner objective. Moreover,
\[
\min_{s\in\mathcal C}\mathcal F_c(s,t)
=
\Phi(t)+\frac{\beta}{2}(t-c)^2
=
\Phi_{\rm pert}(t).
\]
In particular,
\[
\mathcal F_c(s,t)\ge \Phi_{\rm pert}(t)
\qquad
\text{for every }s\in\mathcal C,\ t\in\mathbb R.
\] 
For fixed $s$, define
\[
t_c(s):=\frac{\kappa v^\top s+\beta c}{\kappa+\beta}.
\]
Completing the square yields
\[
\begin{aligned}
\mathcal F_c(s,t)
&=
m_\alpha(s)
+\frac{{\kappa_\beta}}{2}(v^\top s-c)^2
+\frac{\kappa+\beta}{2}\bigl(t-t_c(s)\bigr)^2\\
&=
m_{\alpha,c}(s)
+\frac{\kappa+\beta}{2}\bigl(t-t_c(s)\bigr)^2.
\end{aligned}
\]
Since $\kappa+\beta>0$, the unique minimizer over $t\in\mathbb R$
is $t_c(s)$, and
\[
\min_{t\in\mathbb R}\mathcal F_c(s,t)
=
\mathcal F_c(s,t_c(s))
=
m_{\alpha,c}(s).
\]
Set $s^*:=s(t^*)$. Equation~\eqref{eq:perturbed-scalar-critical}
can be written as
\[
(\kappa+\beta)t^*=\kappa v^\top s^*+\beta c,
\]
so $t_c(s^*)=t^*$. Hence,
\[
m_{\alpha,c}(s^*)
=
\mathcal F_c(s^*,t_c(s^*))
=
\mathcal F_c(s(t^*),t^*)
=
\Phi_{\rm pert}(t^*).
\]

We next prove local minimality of $s^*$. Since $t^*$ is a local
minimum of $\Phi_{\rm pert}$ on $\mathbb R$, there exists $r>0$
such that
\[
\Phi_{\rm pert}(t)\ge\Phi_{\rm pert}(t^*)
\qquad\text{whenever }|t-t^*|<r.
\]
Let
\[
L_c:=\frac{\kappa\|v\|}{\kappa+\beta},
\qquad
\delta:=\frac{r}{1+L_c}>0.
\]
For every $s\in\mathcal C$ with $\|s-s^*\|<\delta$, we have
\[
\begin{aligned}
|t_c(s)-t^*|
&=|t_c(s)-t_c(s^*)|\\
&=\frac{\kappa}{\kappa+\beta}
  |v^\top(s-s^*)|\\
&\le L_c\|s-s^*\|
\le L_c\delta<r.
\end{aligned}
\]
Therefore,
\[
\begin{aligned}
m_{\alpha,c}(s)
&=\mathcal F_c(s,t_c(s))\\
&\ge\min_{u\in\mathcal C}\mathcal F_c(u,t_c(s))\\
&=\Phi_{\rm pert}(t_c(s))\\
&\ge\Phi_{\rm pert}(t^*)\\
&=m_{\alpha,c}(s^*).
\end{aligned}
\]
Thus $s^*$ is a local minimum of $m_{\alpha,c}$ over $\mathcal C$.

Because $t^*$ minimizes $\Phi_{\rm pert}$ on $[c-\ell,c+\ell]$,
and $c$ belongs to this interval, the value bound follows:
\[
m_{\alpha,c}(s^*)
=
\Phi_{\rm pert}(t^*)
\le\Phi_{\rm pert}(c)
=
\Phi(c)
\le\Phi(0)+E
\le E.
\]
Here the final inequality uses $\Phi(0)\le0$.

Since $s^*=s(t^*)$ and $|t^*-c|<\ell$, the Lipschitz estimate
in Lemma~\ref{lem:lifting} gives
\[
\|s(c)-s^*\|
\le
\frac{\kappa\|v\|}{\alpha}|c-t^*|
\le
\frac{\kappa\|v\|}{\alpha}\ell.
\]
Finally, the identity
$(\kappa+\beta)t^*=\kappa v^\top s^*+\beta c$
implies
\[
t^*-c
=
\frac{\kappa}{\kappa+\beta}(v^\top s^*-c),
\]
and hence
\[
{\kappa_\beta}(v^\top s^*-c)=\beta(t^*-c).
\]
Differentiating $g_c(s)={\kappa_\beta}(v^\top s-c)^2/2$ therefore gives
\[
\nabla g_c(s^*)
=
{\kappa_\beta}(v^\top s^*-c)v
=
\beta(t^*-c)v,
\]
so
\[
\|\nabla g_c(s^*)\|
\le\beta\ell\|v\|.
\]
Also, $\nabla^2g_c(s)={\kappa_\beta} vv^\top$ for every $s$.
Since $0<{\kappa_\beta}\le\beta$, for every $y\in\mathbb R^d$,
\[
0
\le y^\top\nabla^2g_c(s)y
={\kappa_\beta}(v^\top y)^2
\le\beta\|v\|^2\|y\|^2.
\]
Equivalently, this gives
\[
0\preceq\nabla^2g_c
={\kappa_\beta} vv^\top
\preceq\beta\|v\|^2I.
\]

The argument requires only continuous differentiability of $\Phi$,
together with the Lipschitz estimate for $s(t)$ from
Lemma~\ref{lem:lifting}. It does not require a second derivative of
$\Phi$ or stability of the active sets of the inner minimizers.
\end{proof}

\paragraph{Convex program and approximate scalar values.}

Using \eqref{eq:scalar-reduction}, for a fixed query \(t\), $\Phi(t)$ can be written as
\[
\Phi(t)=
\min_{s\in \mathcal C}
\left\{\underbrace{
(g-\kappa tv)^\top s
+\frac12s^\top(Q+\alpha I)s
+\frac{\rho}{3}\|s\|^3}_{\text{Convex for fixed $t$}}
\right\}
+\frac{\kappa}{2}t^2.
\]
The following lemma gives a polynomial-bit implementation of the convex value and minimizer computations required by the scalar-search algorithm.

\begin{lemmabox}
\begin{lemma}[Convex cubic programs from rational QPs]\label{lem:convex-cubic}
Let $W\succeq\alpha I$ be rational, with rational $\alpha, \rho>0$, $p \in \mathbb Q^d$, and let
$q(s)=p^\top s+s^\top Ws/2+\rho\norm s^3/3$ on a rational polyhedron $\mathcal C$ containing zero. For positive rational $\xi,\omega$, one can compute a rational feasible point within $\xi$ of the unique minimizer and approximate the minimum value within additive error $\omega$ in bit operations polynomial in the data length and $\bits(\xi)+\bits(\omega)$.
\end{lemma}
\end{lemmabox}

\begin{proof}
    The proof can be found in Appendix \ref{app:convex-cubic}.
\end{proof}

\begin{propositionbox}
\begin{proposition}[Polynomial-time scalar search]\label{prop:scalar-search}
Algorithm~\ref{alg:scalar} has an implementation with running time polynomial
in the encoding lengths of the rational data in~\eqref{eq:scalar-reduction}
and of $T,h,E$.
\end{proposition}
\end{propositionbox}

\begin{proof}
The integer $K$ is computable by comparisons with powers of two and is
polynomially bounded in $\bits(T)+\bits(h)$. Thus
$\omega=E/[2(K+1)]$ has polynomial encoding length. By
Lemma~\ref{lem:localization}, the same holds for every query $t$.
The conditional objective in~\eqref{eq:scalar-reduction} has positive
quadratic part $Q+\alpha I\succeq\alpha I$. Apply
Lemma~\ref{lem:convex-cubic} to approximate its minimum value within
$\omega$, and add the rational term $\kappa t^2/2$ exactly. This gives
$\widehat\Phi(t)$ with the required error in polynomial time.
The algorithm compares these rational approximations, not the exact
values of $\Phi$. The invariant in Lemma~\ref{lem:localization} holds for
every permitted error and every tie-breaking choice, so no lower bound
on the difference between distinct values is needed. There are at most
$2K+1$ evaluations and polynomially many other rational operations.
\end{proof}

\subsection{Recovering active constraints}
Closeness to a local minimum does not suffice for SOSP. For example,
consider $h(x_1,x_2)=x_1-x_1^2+x_2^2$ on $x_1\ge0$.
The origin is a constrained local minimum and its active-null-space
curvature is positive. At $(t,0)$ with $t>0$, the active set is empty and
the Hessian has eigenvalue $-2$, however small $t$ is. The final projection
below forces all rows active at the nearby local minimum of the perturbed
model to remain active at the output.

The following lemma converts a sufficiently accurate feasible approximation of \(s^*\) (from Lemma \ref{lem:perturbed-lifting}) into a nearby feasible point whose active set contains that of \(s^*\), enabling the transfer of first and second-order optimality guarantees. Positive row scaling makes $A$ and $b$ integral. Notably, the constants used in the lemma can be large in value but have polynomial encoding length.

\begin{lemmabox}
\begin{lemma}[Active constraints recovery]\label{lem:activation}
Suppose integer entries of $A,b$ have magnitude at most $M\ge1$. Set
$K_0=(d+1)^{d+2}M^{d+1}$ and $K_1=d(dM)^d$.
For any $u\in \mathcal C$ and $0<\zeta<1/K_0$, define the nearly active constraints
\[
J=\{i:b_i-A_iu\le\zeta\},\qquad \mathcal C_J=\{s\in \mathcal C:A_Js=b_J\}.
\]
Then $\mathcal C_J$ is nonempty and $\norm{\pi_{\mathcal C_J}(u)-u}\le K_1\zeta$. If also $s^*\in \mathcal C$ (from Lemma \ref{lem:perturbed-lifting}) and $\norm{u-s^*}\le\zeta/(2dM)$, then $w=\pi_{{\mathcal C}_J}(u)$ satisfies
\begin{equation}\label{eq:activation-inclusions}
\begin{gathered}
\mathcal A_{\mathcal C}(s^*)\subseteq J\subseteq\mathcal A_{\mathcal C}(w),\qquad
N_{\mathcal C}(s^*)\subseteq N_{\mathcal C}(w),\\
\ker A'_{\mathcal C}(w)\subseteq\ker A'_{\mathcal C}(s^*),\qquad
\norm{w-s^*}\le(K_1+1)\zeta.
\end{gathered} \tag{Recovery}
\end{equation}
\end{lemma}
\end{lemmabox}




\begin{proof}
\emph{Write $u$ as a convex combination of nearby vertices.}
Intersect $\mathcal C$ with a unit box containing $u$:
\[
\mathcal P:=\mathcal C\cap
\prod_{k=1}^d[\lfloor u_k\rfloor,\lfloor u_k\rfloor+1].
\]
Since $\mathcal P$ is a polytope and $u\in P$, Carath\'eodory's theorem gives
vertices $p_1,\ldots,p_r$ of $\mathcal P$ and positive weights $\theta_j$ such that
\[
u=\sum_{j=1}^r\theta_jp_j,
\qquad
\sum_{j=1}^r\theta_j=1,
\qquad
r\le d+1.
\]
All these vertices lie in the same unit box, so
$\|p_j-p_k\|\le\sqrt d$ for every $j,k$.

\emph{Bound the positive slack of a constraint at a vertex.}
Set $D:=d!M^d$. 
At any vertex \(p\), choose \(d\) linearly independent tight constraints and write them as
\[
\bar{A}p=\bar{b}.
\]
The matrix \(\bar{A}\) and the vector \(\bar b\) have integer entries. This also holds for the added box constraints, whose endpoints are integers. Set \(q=|\det \bar{A}|\). Since \(\bar{A}\) is nonsingular, \(q\ge1\). The determinant expansion has \(d!\) terms, each a product of \(d\) entries of magnitude at most \(M\), so
\[
1\le q\le d!M^d=D.
\]
By Cramer's rule, every coordinate of \(p\) has the form of some integer divided by \(\det \bar{A}\). Thus we can write the entire vector as \(p=a/q\) for some \(a\in\mathbb Z^d\).
Substitute \(p=a/q\) into the slack of any original constraint:
\[
b_i-A_i p=\frac{q b_i-A_i a}{q}.
\]
The numerator is an integer, and feasibility of \(p\) makes it nonnegative. If it is zero, the constraint is tight. If it is positive, it must be at least \(1\), giving
\[
b_i-A_i p\ge\frac1q\ge\frac1D.
\]
Hence, for every original constraint $i$,
\[
b_i-A_ip=0
\qquad\text{or}\qquad
b_i-A_ip\ge\frac1D.
\]

\emph{The constraints in $J$ can be made tight
simultaneously.}
Suppose a vertex $p_j$ has positive slack in some constraint $i\in J$.
Since every vertex is feasible, all slacks are nonnegative. Thus
\[
\zeta
\ge b_i-A_i u
=\sum_{k=1}^r\theta_k(b_i-A_ip_k)
\ge\theta_j(b_i-A_ip_j)
\ge\frac{\theta_j}{D}.
\]
Therefore every vertex outside $\mathcal C_J$ has weight at most
$D\zeta$.

Choose a vertex $p_*$ of largest weight. Its weight is at least
$1/(d+1)$. 
Now suppose \(p_*\notin\mathcal C_J\). Since \(p_*\) is feasible, this means that some row \(i\in J\) has positive slack at \(p_*\). The above vertex bound gives \(b_i-A_i p_*\ge 1/D\). Therefore
\[
b_i-A_i u
=\sum_{j=1}^r\theta_j(b_i-A_i p_j)
\;\ge\;\theta_*(b_i-A_i p_*)
\;\ge\;\frac{1}{(d+1)D}
\;>\;\zeta.
\]
The last inequality is exactly where the choice of threshold enters: \(\zeta<1/K_0\le 1/((d+1)D)\).
But \(i\in J\) means \(b_i-A_i u\le\zeta\). That is a contradiction. The vertex \(p_*\) carries too much weight to have positive slack in any nearly tight row: its contribution alone would already exceed the entire slack allowed at \(u\). Hence every row in \(J\) is tight at this same vertex, so \(p_*\in\mathcal C_J\).
Therefore, $\mathcal C_J$ is nonempty.

\emph{Bound the distance from $u$ to $\mathcal C_J$.}
Let $B:=\{j:p_j\notin\mathcal C_J\}$. Move the weight of every
vertex indexed by $B$ to $p_*$, obtaining
\[
\widetilde u
:=\sum_{j\notin B}\theta_jp_j
  +\left(\sum_{j\in B}\theta_j\right)p_*.
\]
This is a convex combination of points in $\mathcal C_J$, so
$\widetilde u\in\mathcal C_J$. There are at most $d$ indices in $B$,
because $r\le d+1$ and $p_*\in\mathcal C_J$. By Steps 1 and 3,
\[
\|\widetilde u-u\|
=
\left\|\sum_{j\in B}\theta_j(p_*-p_j)\right\|
\le dD\zeta\sqrt d
\le d(dM)^d\zeta
=K_1\zeta,
\]
where the last inequality uses $\sqrt d\,d!\le d^d$.
Since $w=\pi_{\mathcal C_J}(u)$ is the closest point in
$\mathcal C_J$ to $u$, this proves $\|w-u\|\le K_1\zeta$.

\emph{Recover the constraints active at $s^*$.}
Suppose $\|u-s^*\|\le\zeta/(2dM)$. For any
$i\in\mathcal A_C(s^*)$, we have $A_i s^*=b_i$ and
$\|A_i\|\le\sqrt d\,M\le dM$. Hence
\[
0\le b_i-A_i u
=A_i(s^*-u)
\le dM\|s^*-u\|
\le\zeta/2.
\]
Thus $i\in J$. Since $w\in\mathcal C_J$, every row in $J$ is
active at $w$, giving
\[
\mathcal A_C(s^*)\subseteq J\subseteq\mathcal A_C(w).
\]
The normal cone is generated by the active row normals, while the
active null space consists of directions orthogonal to all of them.
Therefore
\[
N_C(s^*)\subseteq N_C(w),
\qquad
\ker A'_C(w)\subseteq\ker A'_C(s^*).
\]
Finally, the triangle inequality gives
\[
\|w-s^*\|
\le\|w-u\|+\|u-s^*\|
\le K_1\zeta+\frac{\zeta}{2dM}
\le(K_1+1)\zeta.
\]

For rational input, clear denominators separately in each constraint
row, including its right-hand side. The product of the denominators
in a row has bit length at most the sum of their bit lengths.
Thus the resulting integer coefficients have polynomial bit length.
The formulas for $K_0,K_1$, and $dM$ then give the claimed encoding
bounds.
\end{proof}

The kernel inclusion in~\eqref{eq:activation-inclusions} transfers curvature to the returned face. The argument requires no strict complementarity.

\subsection{Polynomial-time computation of the inner loop}

The complete algorithm for computing a cubic model step can be found in Algorithm \ref{alg:inner}.

\begin{algorithmbox}{Computing a constrained cubic step}\label{alg:inner}
\small
\textbf{Input.}
Rational model data as in~\eqref{eq:cubic} and rational $L,\eta,\tau>0$.
Assume that $H|_V$ has at most one strictly negative eigenvalue, where
$V=\operatorname{span}(\mathcal C-\mathcal C)$.

\begin{enumerate}[leftmargin=*,itemsep=3pt,topsep=3pt]
\item Apply Lemma~\ref{lem:reduction} to replace $(g,H)$ by
$(\Pi g,\Pi H\Pi)$, and continue to denote the resulting coefficients
by $(g,H)$. If $s=0$ satisfies~\eqref{eq:model-requirements},
return $0$.

\item Clear denominators in each constraint. Let $M\ge1$ bound the
absolute values of the resulting entries of $A,b$, and compute
$K_0,K_1$ as in Lemma~\ref{lem:activation}. Compute $g_0,h_0,R_0$
and the constants in~\eqref{eq:inner-constants}, followed by $r_0$
from Lemma~\ref{lem:margin}. Choose the largest $\zeta$ satisfying
\eqref{eq:inner-accuracy} and set $\xi=\zeta/(4dM)$.

\item If $H\succeq0$, apply Lemma~\ref{lem:convex-cubic} to compute
a rational feasible point $u$ within distance $\xi$ of the unique
minimizer of $m_\alpha$ over $\mathcal C$.

\item Otherwise, use Lemma~\ref{lem:inertia} to write
$H=Q-\kappa vv^\top$ with $Q\succeq0$. Choose rational
$v_0\ge\max\{1,\|v\|\}$ and compute the initial bracket radius $T$
from Lemma~\ref{lem:bracket}. Set
\[
h=\frac{\alpha\xi}{\kappa v_0},\qquad
K=\max\{0,\lceil\log_2(T/h)\rceil\},\qquad
\ell=T/2^K,
\]
and choose $E,\omega$ by~\eqref{eq:scalar-budget}.
Run Algorithm~\ref{alg:scalar} with $h,E$, evaluating $\Phi$ to
accuracy $\omega$ as in Proposition~\ref{prop:scalar-search}.
At the returned center $c$, apply Lemma~\ref{lem:convex-cubic}
to compute a rational feasible point $u$ within distance $\xi$ of $s(c)$.

\item Set $J=\{i:b_i-A_i u\le\zeta\}$ and return
$w=\pi_{\mathcal C_J}(u)$, where
$\mathcal C_J=\{s\in\mathcal C:A_Js=b_J\}$.
\end{enumerate}
\end{algorithmbox}

We continue to write $g,H$ for the compressed model coefficients and
use the integral representation of $\mathcal C$ from Lemma~\ref{lem:activation}, with
coefficients bounded in magnitude by $M$. Recall the rational bounds
$g_0\ge\|g\|$ and $h_0\ge\|H\|$ and the radius
$R_0=1+3(h_0+g_0)/\rho$ from Lemma \ref{lem:radius}. Set
\begin{equation}\label{eq:inner-constants}
\begin{aligned}
&\alpha=\min\{1,\tau/4,\eta/(4R_0)\},\\
L_m=h_0+2\rho(&R_0+1), \qquad
M_m=g_0+h_0(R_0+1)+\rho(R_0+1)^2.
\end{aligned}
\end{equation}
On the ball of radius $R_0+1$, we have
$\|\nabla^2m(s)\|\le L_m$ and $\|\nabla m(s)\|\le M_m$.

Under the spectral promise of the one negative eigenvalue case (Definition \ref{def:spectral} with $c=0$), Lemma~\ref{lem:perturbed-lifting} gives a local minimum $s^*$ of $m_{\alpha,c}=m_\alpha+g_c$ over $\mathcal C$ with $m_{\alpha,c}(s^*)\le E$. 
The next lemma gives a strict decrease margin for the original model at $s^*$, which we will use when applying Lemma~\ref{lem:activation}.

\begin{lemmabox}
\begin{lemma}[Decrease margin before face recovery]\label{lem:margin}
Suppose \(s=0\) violates at least one of the two stationarity conditions in~\eqref{eq:model-requirements}. Set
\[
r_0=\min\left\{
1,\frac{1}{2dM},\frac{\eta}{2(L_m+\alpha)},\frac{\tau}{8\rho}
\right\}.
\]
Let $g_c:\mathbb R^d\to\mathbb R$ be the nonnegative quadratic function of Lemma \ref{lem:perturbed-lifting}, and let $s^*\in\mathcal C$ be a local
minimizer of $m_{\alpha,c} = m_\alpha+g_c$ over $\mathcal C$. Suppose that
\begin{align}
m_{\alpha,c}(s^*)\le E,\qquad
0\le E\le\min\{\rho/6,\alpha r_0^2/4\}, \nonumber \\
\|\nabla g_c(s^*)\|\le\eta/8,\qquad
0\preceq\nabla^2g_c\preceq(\tau/4)I. \nonumber
\end{align}
Then
\[
r_0<\|s^*\|<R_0
\qquad\text{and}\qquad
m(s^*)\le-\frac{\alpha r_0^2}{4}.
\]
\end{lemma}
\end{lemmabox}

\begin{proof}
Since $g_c\ge0$, we have $m_\alpha(s^*)\le m_{\alpha,c}(s^*)\le E$.
Suppose, for contradiction, that $r=\|s^*\|\ge R_0$. Since
$g^\top s^*\ge -g_0r$, $(s^*)^\top Hs^*\ge -h_0r^2$, and $\alpha\ge0$,
\[
m_\alpha(s^*)
\ge -g_0r-\frac{h_0}{2}r^2+\frac{\rho}{3}r^3
\ge r^2\left(\frac{\rho}{3}r-g_0-\frac{h_0}{2}\right),
\]
where the second inequality uses $r\ge R_0\ge1$. By the definition of $R_0$,
\[
\frac{\rho}{3}r-g_0-\frac{h_0}{2}
\ge \frac{\rho}{3}R_0-g_0-\frac{h_0}{2}
= \frac{\rho}{3}+\frac{h_0}{2}
\ge \frac{\rho}{3}.
\]
Hence $m_\alpha(s^*)\ge \rho r^2/3\ge \rho/3>E$, since $E\le\rho/6$.
This contradicts $m_\alpha(s^*)\le(m_\alpha+g_c)(s^*)\le E$,
where the first inequality follows from $g_c\ge0$.
Therefore $\|s^*\|<R_0$.

Now suppose, for contradiction, that $\|s^*\|\le r_0$. We show that the
zero step then satisfies~\eqref{eq:model-requirements}.

First, consider a row $i$ that is inactive at zero. Since $A_i0=0<b_i$
and $b_i$ is an integer, we have $b_i\ge1$. Moreover,
$\|A_i\|\le\sqrt d\,M\le dM$ and $r_0\le 1/(2dM)$, so
\[
A_i s^*\le \|A_i\|\|s^*\|\le dMr_0\le\tfrac12<b_i.
\]
Thus every row inactive at zero is also inactive at $s^*$, or equivalently,
$\mathcal A_{\mathcal C}(s^*)\subseteq\mathcal A_{\mathcal C}(0)$.
Since the active rows generate the normal cone and their common null
space is the active-constraint kernel, we obtain
\[
N_{\mathcal C}(s^*)\subseteq N_{\mathcal C}(0),
\qquad
\ker A'_{\mathcal C}(0)\subseteq\ker A'_{\mathcal C}(s^*).
\]

For the first-order condition, local optimality of $s^*$ gives
$-\nabla m_{\alpha,c}(s^*)\in N_{\mathcal C}(s^*)\subseteq
N_{\mathcal C}(0)$. Using this particular normal in
Lemma~\ref{lem:projection}, we obtain
\[
\begin{aligned}
\|g_\pi^m(0)\|
&\le \operatorname{dist}\bigl(-\nabla m(0),N_{\mathcal C}(0)\bigr)\\
&\le \|\nabla m_{\alpha,c}(s^*)-\nabla m(0)\|\\
&\le \|\nabla m(s^*)-\nabla m(0)\|
     +\alpha\|s^*\|+\|\nabla g_c(s^*)\|\\
&\le (L_m+\alpha)r_0+\frac{\eta}{8}
\le \frac{\eta}{2}+\frac{\eta}{8}
=\frac{5\eta}{8}.
\end{aligned}
\]
Here we used the Hessian bound $L_m$ on the segment from $0$ to $s^*$
and the choice $r_0\le\eta/[2(L_m+\alpha)]$.

For the second-order condition, fix $y\in\ker A'_{\mathcal C}(0)$.
Then $y\in\ker A'_{\mathcal C}(s^*)$, so second-order necessity at
$s^*$ gives $y^\top\nabla^2m_{\alpha,c}(s^*)y\ge0$. By
Lemma~\ref{lem:cubic-calculus},
$\|\nabla^2m(s^*)-H\|\le 2\rho\|s^*\|$. Since
$\nabla^2m_{\alpha,c}(s^*)=\nabla^2m(s^*)+\alpha I+\nabla^2g_c$,
it follows that
\[
\begin{aligned}
y^\top H y
&\ge -\bigl(2\rho r_0+\alpha+\|\nabla^2g_c\|\bigr)\|y\|^2\\
&\ge -\frac{3\tau}{4}\|y\|^2,
\end{aligned}
\]
where $r_0\le\tau/(8\rho)$, $\alpha\le\tau/4$, and
$\|\nabla^2g_c\|\le\tau/4$.

Since $\nabla^2m(0)=H$, the zero step satisfies both stationarity
conditions. It is also feasible and has $m(0)=0$. Thus it
satisfies~\eqref{eq:model-requirements}, contradicting the hypothesis
of the lemma. Therefore $\|s^*\|>r_0$.

Finally, using $m_{\alpha,c}(s^*)\le E$, $g_c(s^*)\ge0$, and
$E\le\alpha r_0^2/4$,
by the definition of $m_{\alpha,c}$, we have
\[
\begin{aligned}
m(s^*)
&= m_{\alpha,c}(s^*)-\frac{\alpha}{2}\|s^*\|^2-g_c(s^*)\\
&\le E-\frac{\alpha}{2}\|s^*\|^2-g_c(s^*)
    &&\text{since } m_{\alpha,c}(s^*)\le E\\
&\le E-\frac{\alpha}{2}\|s^*\|^2
    &&\text{since } g_c(s^*)\ge0\\
&< E-\frac{\alpha}{2}r_0^2
    &&\text{since } \|s^*\|>r_0 \text{ and } \alpha>0\\
&\le \frac{\alpha}{4}r_0^2-\frac{\alpha}{2}r_0^2
    &&\text{since } E\le\frac{\alpha}{4}r_0^2\\
&= -\frac{\alpha}{4}r_0^2.
\end{aligned}
\]

\end{proof}

We choose the tolerances so that the face-recovery step preserves the
decrease and stationarity bounds. In both branches, take $\zeta$ to be
the largest value satisfying
\begin{equation}\label{eq:inner-accuracy}
\zeta\le\frac{1}{2K_0},
\qquad
(K_1+1)\zeta\le
\min\left\{\frac12,\frac{\eta}{8L_m},\frac{\tau}{32\rho},
                 \frac{\alpha r_0^2}{8M_m}\right\},
\end{equation}
and set $\xi=\zeta/(4dM)$. The first inequality ensures that
Lemma~\ref{lem:activation} applies. The second bounds the displacement
of its output $w$ from $s^*$ once $\|u-s^*\|\le\zeta/(2dM)$.

If $H\succeq0$, we compute a feasible $u$ within $\xi$ of the minimizer
$s^*$ of $m_\alpha$. In this case $g_c\equiv0$ and $E=0$.

If $H$ has one negative eigenvalue, use the initial bracket $[-T,T]$
and the bound $v_0\ge\max\{1,\|v\|\}$ from the scalar search. Set
\[
h=\frac{\alpha\xi}{\kappa v_0},\qquad
K=\max\{0,\lceil\log_2(T/h)\rceil\},\qquad
\ell=\frac{T}{2^K}.
\]
Here $h$ is the target half-width and $\ell\le h$ is the actual
half-width after $K$ halvings. Choose the bracket error $E$ and the
accuracy $\omega$ of each scalar value evaluation as
\begin{equation}\label{eq:scalar-budget}
E=\min\left\{\frac{\rho}{6},\frac{\alpha r_0^2}{4},
             \frac{\tau\ell^2}{16v_0^2},\frac{\eta\ell}{32v_0}\right\},
\qquad
\omega=\frac{E}{2(K+1)}.
\end{equation}

These choices give the two bounds needed below. First, if $c$ is the
final bracket center and $u$ is computed within $\xi$ of $s(c)$, then
Lemma~\ref{lem:perturbed-lifting} gives
\[
\|u-s^*\|
\le \|u-s(c)\|+\|s(c)-s^*\|
\le \xi+\frac{\kappa v_0}{\alpha}\ell
\le 2\xi=\frac{\zeta}{2dM}.
\]
Thus the proximity hypothesis of Lemma~\ref{lem:activation} holds
in both branches.

Second, the first two terms in the definition of $E$ give the value
bound required in Lemma~\ref{lem:margin}, since
$m_{\alpha,c}(s^*)\le E$. For the derivative bounds, recall that
$\beta=4E/\ell^2$. Lemma~\ref{lem:perturbed-lifting} and the last two
terms in~\eqref{eq:scalar-budget} give
\[
\|\nabla^2 g_c\|
\le \beta v_0^2
=\frac{4Ev_0^2}{\ell^2}
\le\frac{\tau}{4},
\qquad
\|\nabla g_c(s^*)\|
\le \beta\ell v_0
=\frac{4Ev_0}{\ell}
\le\frac{\eta}{8}.
\]

Finally, we prove Theorem \ref{thm:inner} which shows that we can efficiently compute a cubic model step under the spectral promise of at most one negative eigenvalue.

\begin{proof}[Proof of Theorem~\ref{thm:inner}]
By Lemma~\ref{lem:reduction}, compression preserves
\eqref{eq:model-requirements} and gives a rational matrix $H$ with
at most one strictly negative eigenvalue. The test at zero is exact.
The gradient mapping test requires one rational convex QP and a
comparison of squared norms. Since $\nabla^2m(0)=H$, the curvature
test checks positive semidefiniteness of $H+\tau I$ on a rational
basis of $\ker A'_{\mathcal C}(0)$. If zero passes both tests, it is
a valid output because $0\in\mathcal C$ and $m(0)=0$.

Suppose that zero fails at least one test. We first identify the
local minimizer to which Lemma~\ref{lem:margin} applies.
If $H\succeq0$, let $s^*$ minimize $m_\alpha$ over $\mathcal C$
and set $g_c\equiv0$ and $E=0$. Since $0\in\mathcal C$,
$m_\alpha(s^*)\le m_\alpha(0)=0$. If $H$ has one negative eigenvalue,
Lemmas~\ref{lem:localization} and~\ref{lem:perturbed-lifting} give
$t^*\in(c-\ell,c+\ell)$ such that $s^*=s(t^*)$ is a local minimizer
of $m_{\alpha,c}=m_\alpha+g_c$ over $\mathcal C$ and
$m_{\alpha,c}(s^*)\le E$. By~\eqref{eq:scalar-budget},
\[
E\le\min\{\rho/6,\alpha r_0^2/4\},\qquad
\|\nabla g_c(s^*)\|\le\beta\ell v_0\le\eta/8,\qquad
\|\nabla^2g_c\|\le\beta v_0^2\le\tau/4.
\]
Thus Lemma~\ref{lem:margin} applies in both branches and gives
\[
\|s^*\|<R_0,
\qquad
m(s^*)\le-\frac{\alpha r_0^2}{4}.
\]

We next verify the proximity condition for face recovery.
In the convex branch, $\|u-s^*\|\le\xi$ by construction.
In the one-negative-eigenvalue branch,
Lemma~\ref{lem:perturbed-lifting} and $\ell\le h$ give
\[
\|u-s^*\|
\le \|u-s(c)\|+\|s(c)-s^*\|
\le \xi+\frac{\kappa v_0}{\alpha}\ell
\le 2\xi=\frac{\zeta}{2dM}.
\]
Hence Lemma~\ref{lem:activation} applies in either branch.
It gives $\mathcal C_J\ne\varnothing$ and
\[
\|w-s^*\|\le(K_1+1)\zeta,\qquad
N_{\mathcal C}(s^*)\subseteq N_{\mathcal C}(w),\qquad
\ker A'_{\mathcal C}(w)\subseteq\ker A'_{\mathcal C}(s^*).
\]

It remains to verify the three model requirements at $w$.
First, \eqref{eq:inner-accuracy} gives $\|w-s^*\|\le1/2$.
Since $\|s^*\|<R_0$, the segment from $s^*$ to $w$ lies in the
ball of radius $R_0+1$, where $\|\nabla m\|\le M_m$. Hence,
\[
m(w)\le m(s^*)+M_m\|w-s^*\|
\le -\frac{\alpha r_0^2}{4}+\frac{\alpha r_0^2}{8}
=-\frac{\alpha r_0^2}{8}<0.
\]

Second, local optimality gives
$-\nabla m_{\alpha,c}(s^*)\in N_{\mathcal C}(s^*)\subseteq
N_{\mathcal C}(w)$. Using this in Lemma~\ref{lem:projection},
we obtain
\[
\begin{aligned}
\|g_\pi^m(w)\|
&\le \operatorname{dist}(-\nabla m(w),N_{\mathcal C}(w))\\
&\le \|\nabla m(w)-\nabla m_{\alpha,c}(s^*)\|\\
&\le L_m\|w-s^*\|+\alpha\|s^*\|+\|\nabla g_c(s^*)\|\\
&\le \frac{\eta}{8}+\frac{\eta}{4}+\frac{\eta}{8}
=\frac{\eta}{2}.
\end{aligned}
\]
The last line uses~\eqref{eq:inner-accuracy} and the fact that $\alpha R_0\le\eta/4$.

Finally, we verify the curvature condition at $w$. Fix
$s'\in\ker A'_{\mathcal C}(w)$. By the kernel inclusion proved above,
$s'\in\ker A'_{\mathcal C}(s^*)$. Thus $A_i s'=0$ for every row $i$
active at $s^*$. Along the line $s^*+ts'$, these rows remain tight,
and every inactive row remains feasible for all sufficiently small
$|t|$ because it has positive slack at $s^*$. Since there are only
finitely many rows, $s^*+ts'\in\mathcal C$ for all sufficiently
small $|t|$.

As $s^*$ is a local minimum of $m_{\alpha,c}$ over $\mathcal C$,
the function $t\mapsto m_{\alpha,c}(s^*+ts')$ has a local minimum
at $t=0$. Its second derivative at zero is therefore nonnegative:
\[
0\le
s'^\top\nabla^2m_{\alpha,c}(s^*)s'.
\]
Recall that
$m_{\alpha,c}(s)=m(s)+\frac{\alpha}{2}\|s\|^2+g_c(s)$.
Expanding the Hessian and rearranging gives
\[
\begin{aligned}
s'^\top\nabla^2m(s^*)s'
&\ge -\alpha\|s'\|^2-s'^\top\nabla^2g_c\,s'\\
&\ge -\bigl(\alpha+\|\nabla^2g_c\|\bigr)\|s'\|^2.
\end{aligned}
\]
It remains to transfer this bound from $s^*$ to $w$.
By Lemma~\ref{lem:cubic-calculus},
\[
\|\nabla^2m(w)-\nabla^2m(s^*)\|\le4\rho\|w-s^*\|.
\]
Using $|s'^\top B s'|\le\|B\|\,\|s'\|^2$ for the Hessian
difference, we obtain
\[
\begin{aligned}
s'^\top\nabla^2m(w)s'
&=s'^\top\nabla^2m(s^*)s'
  +s'^\top\bigl(\nabla^2m(w)-\nabla^2m(s^*)\bigr)s'\\
&\ge s'^\top\nabla^2m(s^*)s'
  -\|\nabla^2m(w)-\nabla^2m(s^*)\|\,\|s'\|^2\\
&\ge-\bigl(\alpha+\|\nabla^2g_c\|
                   +4\rho\|w-s^*\|\bigr)\|s'\|^2.
\end{aligned}
\]
By construction, $\alpha\le\tau/4$ and $\|\nabla^2g_c\|\le\tau/4$.
Moreover, the activation bound and~\eqref{eq:inner-accuracy} give
\[
\|w-s^*\|\le(K_1+1)\zeta\le\frac{\tau}{32\rho},
\qquad\text{so}\quad
4\rho\|w-s^*\|\le\frac{\tau}{8}.
\]
Hence,
\[
s'^\top\nabla^2m(w)s'
\ge-\left(\frac{\tau}{4}+\frac{\tau}{4}+\frac{\tau}{8}\right)
      \|s'\|^2
=-\frac{5\tau}{8}\|s'\|^2
\ge-\tau\|s'\|^2.
\]
Since $s'$ was arbitrary in $\ker A'_{\mathcal C}(w)$, this proves
the required curvature bound at $w$. Together with feasibility and
the model-value and gradient-mapping bounds established above, this
proves~\eqref{eq:model-requirements}.

All parameters have polynomial encoding length by the preceding bounds.
The affine-hull reduction, rank-one decomposition, convex cubic solves,
and scalar search have polynomial bit cost by their respective lemmas
and Proposition~\ref{prop:scalar-search}. The final projection onto
$\mathcal C_J$ is a rational convex QP, so its solution $w$ is rational
and computable in polynomial bit time. This also bounds the encoding
length of the output.
\end{proof}

\section{Global guarantee of constrained cubic regularization}\label{sec:outer}

In this section, we prove the following main result.

\begin{theorembox}
\begin{theorem}[Finite-precision global guarantee]\label{thm:outer}
Fix a rational $0<\eps\le1$ and choose a positive power-of-two $\theta$ with
$\frac12\sqrt{\rho\eps}\le\theta\le\sqrt{\rho\eps}$.
Suppose Assumptions~\ref{ass:smooth} and~\ref{ass:oracle} hold. If
\begin{equation}\label{eq:spectral}
\lambda_2(\nabla^2f(x_k)|_V)\ge-\theta/16
\end{equation}
holds at every point queried by Algorithm~\ref{alg:outer} (in particular, if $f\in\mathcal S(\theta/16)$), then the algorithm returns a rational $(\eps,\sqrt{\rho\eps})$-SOSP after at most
\begin{equation}
1+\frac{8192\Delta\rho^2}{\theta^3}
\le1+\frac{65536\Delta\sqrt\rho}{\eps^{3/2}} \nonumber
\end{equation}
model calls. Every call, including derivative evaluation and rounding, has bit cost polynomial in $B+\log(2+\Delta)+\bits(\eps)$. 
The condition $\lambda_2(\nabla^2f(x_k)|_V)\ge-\sqrt{\rho\eps}/32$ suffices for~\eqref{eq:spectral}. Without this promise, the same algorithm either returns such an $(\eps,\sqrt{\rho\eps})$-SOSP or
returns a queried point $x$ and a rational matrix $W\in\Q^{d\times2}$ whose
independent columns lie in $V$ and satisfy
\[
 W^\top(\widehat H+\theta I/8)W\prec0.
\]
Together with the certified error $\norm{\widehat H-\nabla^2f(x)}\le\theta/64$,
this proves $\lambda_2(\nabla^2f(x)|_V)<-7\theta/64<-\theta/16$.
\end{theorem}
\end{theorembox}

For a quadratic objective, the Hessian is constant. We can therefore choose
the positive bound $\rho$ to match the requested accuracy. The dependence on
$\rho$ in Theorem~\ref{thm:outer} then yields a polynomial running-time bound in the number of accuracy bits for constrained cubic regularization (see Corollary \ref{cor:quadratic-bit}). 
However, this guarantee is only for approximate SOSP. 
In the next section, we further improve this by proving polynomial-time computation of exact local minimizers of quadratic objectives. 

\subsection{Iteration upper bound of exact constrained cubic regularization}

We first compare the exact cubic model at $x$ with the objective at
$x+s$. The comparison holds for every feasible step, including steps
computed using approximate derivatives.

\begin{lemmabox}
\begin{lemma}[From a cubic model step to objective stationarity]
\label{lem:transfer}
Let $x\in\mathcal X$, and suppose that $f$ has a $\rho$-Lipschitz
Hessian on $\mathcal X$. Define $\mathcal C_x=\mathcal X-x$ and
\[
m_x(s)=\nabla f(x)^\top s+\frac12s^\top\nabla^2f(x)s
       +\frac{\rho}{3}\|s\|^3.
\]
For every $s\in\mathcal C_x$, writing $r=\|s\|$, we have
\begin{equation}\label{eq:transfer-any-step}
\begin{aligned}
f(x)-f(x+s)
&\ge \frac{\rho}{6}r^3-m_x(s),\\
\|\nabla f(x+s)-\nabla m_x(s)\|
&\le \frac{3\rho}{2}r^2,\\
\|\nabla^2 f(x+s)-\nabla^2m_x(s)\|
&\le 3\rho r.
\end{aligned}
\end{equation}

In particular, if $s$ satisfies~\eqref{eq:model-requirements} for
$m_x$ with tolerances $\eta,\tau$ and projection scale $L_1$, then,
using the same scale for $g_\pi^f$,
\begin{align}
f(x)-f(x+s)
&\ge \frac{\rho}{6}r^3, \label{eq:step-decrease}\\
\|g_\pi^f(x+s)\|
&\le \eta+\frac{3\rho}{2}r^2, \label{eq:step-gradient}\\
y^\top\nabla^2f(x+s)y
&\ge -(\tau+3\rho r)\|y\|^2
\qquad\text{for every }y\in\ker A'(x+s).
\label{eq:step-curvature}
\end{align}
\end{lemma}
\end{lemmabox}

\begin{proof}
Fix $s\in\mathcal C_x$. Since $\mathcal X$ is convex, the segment
$x+ts$, $0\le t\le1$, lies in $\mathcal X$. Along this segment,
\[
\|\nabla^2f(x+ts)-\nabla^2f(x)\|\le \rho tr.
\]
Taylor's formula with integral remainder therefore gives
\[
\begin{aligned}
f(x+s)-f(x)-\nabla f(x)^\top s-\tfrac12s^\top\nabla^2f(x)s
&=\int_0^1(1-t)s^\top
  \bigl(\nabla^2f(x+ts)-\nabla^2f(x)\bigr)s\,dt\\
&\le \rho r^3\int_0^1t(1-t)\,dt
=\frac{\rho}{6}r^3.
\end{aligned}
\]
Substituting the definition of $m_x(s)$ yields
$f(x)-f(x+s)\ge \rho r^3/6-m_x(s)$.

Similarly, integrating the Hessian along the segment gives
\[
\|\nabla f(x+s)-\nabla f(x)-\nabla^2f(x)s\|
\le \rho r^2\int_0^1t\,dt
=\frac{\rho}{2}r^2.
\]
Since $\nabla m_x(s)=\nabla f(x)+\nabla^2f(x)s+\rho r s$, the
triangle inequality gives the gradient estimate
in~\eqref{eq:transfer-any-step}. For the Hessian estimate,
Lemma~\ref{lem:cubic-calculus} gives
$\|\nabla^2m_x(s)-\nabla^2f(x)\|\le 2\rho r$. Hence
\[
\|\nabla^2f(x+s)-\nabla^2m_x(s)\|
\le \|\nabla^2f(x+s)-\nabla^2f(x)\|
   +\|\nabla^2f(x)-\nabla^2m_x(s)\|
\le 3\rho r.
\]

Now suppose that $s$ satisfies~\eqref{eq:model-requirements} for $m_x$.
The value condition $m_x(s)\le0$ immediately gives
\eqref{eq:step-decrease}. For the gradient mappings, the translation
identity $\pi_{\mathcal C_x}(z)=\pi_{\mathcal X}(x+z)-x$ and
nonexpansiveness of $\pi_{\mathcal X}$ give
\[
\|g_\pi^f(x+s)-g_\pi^{m_x}(s)\|
\le \|\nabla f(x+s)-\nabla m_x(s)\|.
\]
Combining this with $\|g_\pi^{m_x}(s)\|\le\eta$ proves
\eqref{eq:step-gradient}.

Finally, a row is active at $s$ in $\mathcal C_x$ precisely when it
is active at $x+s$ in $\mathcal X$, since $A_i s=b_i-A_i x$ is
equivalent to $A_i(x+s)=b_i$. Thus every $y\in\ker A'(x+s)$ is
among the directions tested by the model curvature condition.
Using~\eqref{eq:transfer-any-step}, we obtain
\[
y^\top\nabla^2f(x+s)y
\ge y^\top\nabla^2m_x(s)y-3\rho r\|y\|^2
\ge-(\tau+3\rho r)\|y\|^2.
\]
This proves~\eqref{eq:step-curvature}.
\end{proof}

\begin{propositionbox}    
\begin{proposition}[Exact outer iteration upper bound]\label{prop:exact-outer}
Suppose each exact model call returns~\eqref{eq:model-requirements} with $\eta\le\eps_G/2$ and $\tau\le\eps_H/2$. Accept the step, and terminate when
\[
\norm s\le r_* :=\min\{\sqrt{\eps_G/(3\rho)},\eps_H/(6\rho)\}.
\]
Otherwise continue from $x+s$. This returns an $(\eps_G,\eps_H)$-SOSP after at most
\[
1+\Delta\max\left\{\frac{6\cdot3^{3/2}\sqrt\rho}{\eps_G^{3/2}},
\frac{1296\rho^2}{\eps_H^3}\right\}
\]
model calls, where $\Delta=f(x_0)-f_{\inf}$. At $(\eps_G,\eps_H)=(\eps,\sqrt{\rho\eps})$, the bound is $1+1296\Delta\sqrt\rho\,\eps^{-3/2}$.
\end{proposition}
\end{propositionbox}

\begin{proof}
Consider a cubic model call at $x\in\mathcal X$, and let $s\in\mathcal C_x$
be the returned step. Since $s\in\mathcal X-x$, the next iterate
$x+s$ is feasible.

First suppose that the call is terminal, so $\|s\|\le r_*$. By the
definition of $r_*$,
\[
\frac{3\rho}{2}\|s\|^2\le\frac{\epsilon_G}{2},
\qquad
3\rho\|s\|\le\frac{\epsilon_H}{2}.
\]
Applying Lemma~\ref{lem:transfer} and using $\eta\le\epsilon_G/2$
and $\tau\le\epsilon_H/2$, we obtain
\[
\|g_\pi^f(x+s)\|
\le \eta+\frac{3\rho}{2}\|s\|^2
\le \epsilon_G
\]
and, for every $y\in\ker A'(x+s)$,
\[
y^\top\nabla^2 f(x+s)y
\ge -(\tau+3\rho\|s\|)\|y\|^2
\ge -\epsilon_H\|y\|^2.
\]
Thus the point returned at a terminal call is an
$(\epsilon_G,\epsilon_H)$-SOSP.

It remains to bound the number of calls before termination.
At every nonterminal call $k$, we have $\|s_k\|>r_*$ and
$x_{k+1}=x_k+s_k$. Hence Lemma~\ref{lem:transfer} gives
\[
f(x_k)-f(x_{k+1})
\ge \frac{\rho}{6}\|s_k\|^3
\ge \frac{\rho}{6}r_*^3.
\]
If the first $N$ calls are nonterminal, summing these inequalities
and using $f(x_N)\ge f_{\inf}$ yields
\[
N\frac{\rho r_*^3}{6}
\le \sum_{k=0}^{N-1}\bigl(f(x_k)-f(x_{k+1})\bigr)
= f(x_0)-f(x_N)
\le f(x_0)-f_{\inf}
= \Delta.
\]
Since $\rho r_*^3/6>0$, there can be at most
$\lfloor 6\Delta/(\rho r_*^3)\rfloor$ nonterminal calls.
The algorithm therefore terminates, and counting the terminal call
gives at most
\[
1+\frac{6\Delta}{\rho r_*^3}
=
1+\Delta\max\left\{
\frac{6\cdot 3^{3/2}\sqrt{\rho}}{\epsilon_G^{3/2}},
\frac{1296\rho^2}{\epsilon_H^3}
\right\}
\]
model calls, where we substituted
$r_*=\min\{\sqrt{\epsilon_G/(3\rho)},\,\epsilon_H/(6\rho)\}$.

Finally, for $\epsilon_G=\epsilon$ and
$\epsilon_H=\sqrt{\rho\epsilon}$, the second term in the maximum
is the larger one, giving the bound
$1+1296\Delta\sqrt{\rho}\,\epsilon^{-3/2}$.
\end{proof}

\subsection{Derivative errors, positive shift, and rounding}

We now allow the derivative evaluations and the outer iterates to have finite precision. 
The full finite-precision algorithm can be found in Algorithm \ref{alg:outer}.


\begin{algorithmbox}{Finite-precision constrained cubic regularization}
\label{alg:outer}
\small
\textbf{Input:} A rational point $x_0\in\mathcal X$, a rational accuracy
$0<\eps\le1$, and the data in
Assumptions~\ref{ass:smooth}--\ref{ass:oracle}.

- Compute $V=\operatorname{span}(\mathcal X-\mathcal X)$ and its
orthogonal projector $\Pi$ by Lemma~\ref{lem:reduction}.
If $V=\{0\}$, return $x_0$. Fix a rational matrix $U$ whose columns
form a basis of $V$. Choose $\theta$ as in~\eqref{eq:theta} and set
$r_*,e_g,e_H,\delta,\eta,\tau,\nu$ as in~\eqref{eq:outer-params}.

\par\smallskip\noindent\textbf{For $k=0,1,2,\ldots$:}
\begin{enumerate}[leftmargin=*,itemsep=3pt,topsep=3pt]
\item \textbf{Derivative access.} At $x_k$, obtain rational $\widehat g$ and symmetric rational
      $\widehat H$ satisfying
      \[
      \|\widehat g-\nabla f(x_k)\|\le e_g,\qquad
      \|\widehat H-\nabla^2f(x_k)\|\le e_H.
      \]

\item \textbf{Spectral test.} Set $\overline H=\widehat H+\delta I$ and compute the negative eigenvalues of $U^\top\overline H U$. If it has at least two negative eigenvalues, compute a rational matrix $W$ with two independent columns in $V$ satisfying $W^\top\overline H W\prec0$, and return $(x_k,W)$.

\item \textbf{Cubic model step.} Form the coefficients
      $\widetilde g=\Pi\widehat g$ and
      $\widetilde H=\Pi\widehat H\Pi+\delta I$
      from~\eqref{eq:outer-compression}. Apply Algorithm~\ref{alg:inner}
      on $\mathcal C_{x_k}=\mathcal X-x_k$ with these coefficients,
      cubic parameter $\rho$, projection scale $L_1$, and tolerances
      $\eta,\tau$. Denote the returned step by $s_k$ and set $y=x_k+s_k$.

\item \textbf{Rounding.}  Let
      $M_k=1+\|\widehat g\|_1+e_g+L_1(\|s_k\|_1+1)$.
      Using Lemma \ref{lem:rounding}, choose the smallest integer $p\ge0$ such that
      \[
      d\,2^{-p}\le
      \min\left\{1,r_*,\frac{\eps}{12L_1},\frac{\nu}{M_k}\right\}.
      \]
and compute $w=\mathcal R_p(y)$ using~\eqref{eq:rounding}.
      If $\|s_k\|\le r_*$, return $w$.
      Otherwise, set $x_{k+1}=w$.
\end{enumerate}
\end{algorithmbox}

Let $0<\eps\le1$ be rational, and choose $\theta$ to
be the largest power of two satisfying $\theta^2\le\rho\eps$. Then
\begin{equation}\label{eq:theta}
\tfrac12\sqrt{\rho\eps}\le\theta\le\sqrt{\rho\eps}.
\end{equation}
The choice of $\theta$ requires only comparisons of rational numbers.
For the finite-precision algorithm (Algorithm \ref{alg:outer}), we set
\begin{equation}\label{eq:outer-params}
\begin{gathered}
r_*=\frac{\theta}{8\rho},\qquad
e_g=\frac{\rho r_*^2}{24},\qquad
e_H=\frac{\theta}{64},\qquad
\delta=\frac{\theta}{8}, \qquad
\eta=\frac{\eps}{8},\qquad
\tau=\frac{\theta}{8},\qquad
\nu=\frac{\rho r_*^3}{16}.
\end{gathered}
\end{equation}
Here $r_*$ is the stopping radius, $e_g,e_H$ are the derivative
tolerances, and $\eta,\tau$ are the stationarity tolerances supplied
to the inner solver. The parameter $\nu$ bounds the objective error
allowed when rounding an outer iterate.

At a rational iterate $x\in\mathcal X$, obtain rational approximations
$\widehat g$ and $\widehat H=\widehat H^\top$ satisfying
\begin{align}
\|\widehat g-\nabla f(x)\|\le e_g,\qquad
\|\widehat H-\nabla^2f(x)\|\le e_H. \nonumber
\end{align}
On the feasible step set $\mathcal C_x=\mathcal X-x$, we define the
shifted model
\begin{align}
\overline H=\widehat H+\delta I \label{shifted_model}, \tag{Shifted model} \qquad
\overline m_x(s)=\widehat g^\top  s+\frac12s^\top\overline Hs
                 +\frac{\rho}{3}\|s\|^3. 
\end{align}
The shift ensures that the model satisfies the spectral hypothesis of Theorem~\ref{thm:inner}.
The following lemma shows that we can use the shifted cubic model as the input of the inner solver.

\begin{lemmabox}
\begin{lemma}[Reduction of the shifted cubic model]
\label{lem:shifted-model-reduction}
Let $x\in\mathcal X$, let $\mathcal C_x=\mathcal X-x$, and let $\Pi$
be the orthogonal projector onto $V=\operatorname{span}(\mathcal X-\mathcal X)$.
Consider the shifted cubic model defined in \eqref{shifted_model}.
Let
\begin{equation}\label{eq:outer-compression}
\widetilde g=\Pi\widehat g,\qquad
\widetilde H=\Pi\widehat H\Pi+\delta I
            =\Pi\overline H\Pi+\delta(I-\Pi).
\end{equation}
At any common projection scale $L_1>0$ and tolerances $\eta,\tau>0$,
a cubic model step satisfies~\eqref{eq:model-requirements} for the cubic model
with coefficients $(\widetilde g,\widetilde H)$ if and only if it
satisfies the same requirements for $\overline m_x$.

Moreover, if $\dim V\ge2$, assume
that $\lambda_2(\nabla^2 f(x)|_V)\ge-\theta/16$.
Then $\widetilde H$ has at most one strictly negative eigenvalue
in $\mathbb R^d$.
\end{lemma}
\end{lemmabox}

\begin{proof}
Since $\mathcal C_x=\mathcal X-x$, we have
$\mathcal C_x-\mathcal C_x=\mathcal X-\mathcal X$. Thus the direction
space of $\mathcal C_x$ is the same fixed space $V$ at every iterate,
and its orthogonal projector $\Pi$ can be computed once by
Lemma~\ref{lem:reduction}.

We first verify the spectral hypothesis of Theorem~\ref{thm:inner}.
If $\dim V\ge2$, the compression of the Hessian error to $V$ has
operator norm at most $\|\widehat H-\nabla^2f(x)\|\le e_H$.
Since $\overline H=\widehat H+\delta I$, Weyl's inequality gives
\[
\begin{aligned}
\lambda_2(\overline H|_V)
&=\lambda_2(\widehat H|_V)+\delta\\
&\ge \lambda_2(\nabla^2f(x)|_V)-e_H+\delta\\
&\ge -\frac{\theta}{16}-\frac{\theta}{64}+\frac{\theta}{8}
=\frac{3\theta}{64}>0.
\end{aligned}
\]
Hence $\overline H|_V$ has at most one negative eigenvalue. When
$\dim V\le1$, the same conclusion follows from the dimension of $V$.

To pass from this restricted bound to the ambient matrix
$\widetilde H$, use $\Pi^2=\Pi$ to write
\[
\widetilde H=\Pi\widehat H\Pi+\delta I
            =\Pi\overline H\Pi+\delta(I-\Pi).
\]
Consider its action on the two orthogonal subspaces.
\begin{itemize}
    \item For $u\in V$, we have $\Pi u=u$ and $(I-\Pi)u=0$. Hence
    \[
    \widetilde H u=\Pi\overline H u\in V.
    \]
    Thus the block on $V$ is the compression $\overline H|_V$.
    In particular, since $\Pi$ is symmetric,
    $u^\top\widetilde H u=u^\top\overline H u$.

    \item For $v\in V^\perp$, we have $\Pi v=0$ and $(I-\Pi)v=v$.
    Hence
    \[
    \widetilde H v=\delta v\in V^\perp.
    \]
    Thus the block on $V^\perp$ is $\delta I$.
\end{itemize}
Both subspaces are invariant under $\widetilde H$, so its
off-diagonal blocks are zero in an orthonormal basis adapted to
$V\oplus V^\perp$. The block on $V$ has at most one negative
eigenvalue, and $\delta>0$ makes every eigenvalue on $V^\perp$
positive. Therefore $\widetilde H$ has at most one negative
eigenvalue in the ambient space.

It remains to show that the model-step requirements agree.
Fix $s\in\mathcal C_x$. Since $s=(x+s)-x\in V$, we have $\Pi s=s$.
We check each requirement separately.
\begin{itemize}
    \item \emph{Feasibility and decrease.}
    Both models have feasible set $\mathcal C_x$. Moreover,
    \[
    \widetilde g^\top s=\widehat g^\top s,
    \qquad
    s^\top\widetilde Hs=s^\top\overline Hs.
    \]
    Since the cubic term is the same, both models have the same
    value at $s$ and hence give the same decrease test.

    \item \emph{First-order stationarity.}
    The gradient of the model with coefficients
    $(\widetilde g,\widetilde H)$ at $s$ is
    \[
    \widetilde g+\widetilde Hs+\rho\|s\|s
    =\Pi\bigl(\widehat g+\overline Hs+\rho\|s\|s\bigr)
    =\Pi\nabla\overline m_x(s).
    \]
    By Lemma~\ref{lem:reduction},
    $\pi_{\mathcal C_x}(z)=\pi_{\mathcal C_x}(\Pi z)$ for every $z$.
    Applying this identity to
    $z=s-\nabla\overline m_x(s)/L_1$ gives
    \[
    \pi_{\mathcal C_x}\!\left(s-\frac{\nabla\overline m_x(s)}{L_1}\right)
    =
    \pi_{\mathcal C_x}\!\left(s-\frac{\Pi\nabla\overline m_x(s)}{L_1}\right).
    \]
    Thus the two projected-gradient mappings at $s$ are identical.

    \item \emph{Second-order stationarity.}
    For every $y\in\ker A'_{\mathcal C_x}(s)$,
    Lemma~\ref{lem:reduction} gives $y\in V$. Therefore
    $y^\top\widetilde H y=y^\top\overline H y$. The cubic term
    contributes the same Hessian to both models, so their Hessian
    quadratic forms agree on every direction tested at $s$.
\end{itemize}
Thus, we have that a feasible step satisfies~\eqref{eq:model-requirements}
for either model if and only if it satisfies those requirements for
the other, at the same scale $L_1$ and with the same tolerances
$\eta,\tau$.
\end{proof}

\paragraph{Rounding the outer iterate.}
After computing a step $s$, we round the feasible point $y=x+s$
while retaining every constraint active at $y$. This ensures that
rounding introduces no new directions into the second-order test.
For an integer $p\ge0$, let $\bar{y}$ be obtained by rounding each
coordinate of $y$ to the nearest multiple of $2^{-p}$, breaking ties
toward the smaller multiple. Define
\begin{equation}\label{eq:rounding}
\mathcal R_p(y)
=\pi_{\{w\in\mathcal X:\,A_{\mathcal A(y)}w=b_{\mathcal A(y)}\}}(\bar{y}).
\end{equation}

\begin{lemmabox}
\begin{lemma}[Rounding]\label{lem:rounding}
Let $y\in\mathcal X$ be rational and $p\ge0$ be an integer.
Then $w=\mathcal R_p(y)$ is rational and feasible, and
\[
\|w-y\|\le d\,2^{-p},\qquad
\mathcal A(y)\subseteq\mathcal A(w),\qquad
\ker A'(w)\subseteq\ker A'(y).
\]
If $\|y\|_\infty\le R$, the encoding length of $w$ is bounded by
a polynomial in the dimension, the number of constraint rows, and
$\bits(A,b)+p+\log(2+R)$, independently of $\bits(y)$.
The point $w$ can be computed in time polynomial in these quantities
and $\bits(y)$.
\end{lemma}
\end{lemmabox}

\begin{proof}
    The proof can be found in Appendix \ref{app: rounding}.
\end{proof}

Using Lemma~\ref{lem:transfer}, we show that the rounded endpoint $w$
achieves a decrease of at least $\rho\|s\|^3/16$ when $\|s\|>r_*$
and is an $(\eps,\sqrt{\rho\eps})$-SOSP when $\|s\|\le r_*$. 
The following lemma is the main component for proving this argument.

\begin{lemmabox}
\begin{lemma}[Objective and stationarity bounds for a rounded step]
\label{lem:outer-values}
Consider a call of Algorithm~\ref{alg:outer} at which the spectral test passes. Let $x=x_k$, let $s\in\mathcal C_x$ be the step returned
by the inner solver, and set
\[
r=\|s\|,\qquad y=x+s,\qquad w=\mathcal R_p(y).
\]
If $r>r_*$, then
\begin{equation}\label{eq:rounded-decrease}
f(x)-f(w)\ge\frac{\rho}{16}r^3\ge\nu.
\end{equation}
If $r\le r_*$, then
\[
f(w)-f(x)\le\frac{5}{48}\rho r_*^3,\qquad
\|g_\pi^f(w)\|\le\frac{5\eps}{12},
\]
and
\[
s'^\top\nabla^2 f(w)s'
\ge-\frac{49\theta}{64}\|s'\|^2
\qquad\text{for every }s'\in\ker A'(w).
\]
\end{lemma}
\end{lemmabox}

\begin{proof}
Since the spectral test passes, Theorem~\ref{thm:inner} and
Lemma~\ref{lem:shifted-model-reduction} imply that $s$ satisfies
\eqref{eq:model-requirements} for $\overline m_x$ at scale $L_1$.
We apply the bounds in~\eqref{eq:transfer-any-step} from
Lemma~\ref{lem:transfer}, which hold for every feasible step $s$.

\textit{Sufficient decrease.}
The exact and shifted models have the same cubic term. Hence the
derivative error bounds give
\[
\begin{aligned}
m_x(s)-\overline m_x(s)
&=(\nabla f(x)-\widehat g)^\top s
  +\frac12s^\top
    \bigl(\nabla^2 f(x)-\widehat H-\delta I\bigr)s\\
&\le e_g r+\frac{e_H-\delta}{2}r^2.
\end{aligned}
\]
Since $\overline m_x(s)\le0$, Lemma~\ref{lem:transfer} yields
\begin{equation}
f(x)-f(y)
\ge\frac{\rho}{6}r^3-m_x(s)
\ge\frac{\rho}{6}r^3+\frac{\delta-e_H}{2}r^2-e_g r. \label{ineq: difference}
\end{equation}

To bound the effect of rounding, Lemma~\ref{lem:rounding} and the
choice of $p$ give $\|w-y\|\le\min\{1,\nu/M_k\}$. Every point $x'$
on the segment $[y,w]$ is feasible and satisfies $\|x'-x\|\le r+1$.
Therefore
\[
\begin{aligned}
\|\nabla f(x')\|
&\le \|\widehat g\|
  +\|\nabla f(x)-\widehat g\|
  +\|\nabla f(x')-\nabla f(x)\|\\
&\le \|\widehat g\|+e_g+L_1(r+1) \le M_k.
\end{aligned}
\]
Integrating along $[y,w]$ gives $|f(w)-f(y)|\le M_k\|w-y\|\le\nu$, where the last inequality is due to the algorithm's hyperparameter selection.

We separate the following cases:

\begin{itemize}
    \item If $r>r_*$, then $e_g r=\rho r_*^2r/24\le\rho r^3/24$.
    Since $\delta\ge e_H$ and $\nu=\rho r_*^3/16$, from \eqref{ineq: difference} it follows that
    \[
    \begin{aligned}
    f(x)-f(w)
    &= \bigl(f(x)-f(y)\bigr)-\bigl(f(w)-f(y)\bigr)\\
    &\ge \frac{\rho}{8}r^3-|f(w)-f(y)|\\
    &\ge \frac{\rho}{8}r^3-\nu\\
    &\ge \frac{\rho}{8}r^3-\frac{\rho}{16}r^3\\
    &= \frac{\rho}{16}r^3 \ge \frac{\rho}{16}r_*^3
     = \nu.
    \end{aligned}
    \]

    \item If $r\le r_*$, \eqref{ineq: difference} gives
    \[
    \begin{aligned}
    f(w)-f(x)
    &= \bigl(f(w)-f(y)\bigr)+\bigl(f(y)-f(x)\bigr)\\
    &\le \nu+e_g r-\frac{\rho}{6}r^3
                   -\frac{\delta-e_H}{2}r^2\\
    &\le e_g r+\nu
         \\
    &\le e_g r_*+\nu
         \\
    &= \left(\frac{\rho r_*^2}{24}\right)r_*
       +\frac{\rho r_*^3}{16}\\
    &= \frac{5}{48}\rho r_*^3.
    \end{aligned}
    \]
\end{itemize}

\textit{First-order stationarity for $r\le r_*$.}
By Lemma~\ref{lem:transfer},
\[
\|\nabla f(y)-\nabla m_x(s)\|\le\frac{3\rho}{2}r^2.
\]
We also have that
\[
\begin{aligned}
\|\nabla m_x(s)-\nabla\overline m_x(s)\|
&=\bigl\|(\nabla f(x)-\widehat g)
       +(\nabla^2 f(x)-\widehat H)s-\delta s\bigr\|\\
&\le \|\nabla f(x)-\widehat g\|
    +\|\nabla^2 f(x)-\widehat H\|\,\|s\|
    +\delta\|s\|\\
&\le e_g+e_Hr+\delta r.
\end{aligned}
\]
Combining the above bounds by the triangle inequality gives
\[
\|\nabla f(y)-\nabla\overline m_x(s)\|
\le \frac{3\rho}{2}r^2+e_g+(\delta+e_H)r.
\]
Translation of projection from $\mathcal C_x$ to $\mathcal X$
and nonexpansiveness at the common scale $L_1$ give
\[
\|g_\pi^f(y)-g_\pi^{\overline m_x}(s)\|
\le \|\nabla f(y)-\nabla\overline m_x(s)\|.
\]
Using $\|g_\pi^{\overline m_x}(s)\|\le\eta$, $r\le r_*$,
and $\theta^2\le\rho\eps$, we obtain
\[
\begin{aligned}
\|g_\pi^f(y)\|
&\le \eta+e_g+(\delta+e_H)r_*+\frac{3\rho}{2}r_*^2\\
&\le
\left(\frac18+\frac1{1536}+\frac9{512}+\frac3{128}\right)\eps
=\frac{\eps}{6}.
\end{aligned}
\]
The choice of $p$ also gives $\|w-y\|\le\eps/(12L_1)$.
Lemma~\ref{lem:pg-perturbation} therefore yields
\[
\|g_\pi^f(w)\|
\le\|g_\pi^f(y)\|+3L_1\|w-y\|
\le\frac{\eps}{6}+\frac{\eps}{4}
=\frac{5\eps}{12}.
\]

\textit{Second-order stationarity for $r\le r_*$.} By Lemma~\ref{lem:transfer}, the exact model satisfies
\[
\|\nabla^2 f(y)-\nabla^2 m_x(s)\|\le 3\rho r.
\]
To compare the two model Hessians, observe that $m_x$ and
$\overline m_x$ have the same cubic term, and their linear terms
have zero Hessian. Thus
\[
\nabla^2 m_x(s)-\nabla^2\overline m_x(s)
=\nabla^2 f(x)-\widehat H-\delta I.
\]
Using the derivative error bound and $\|\delta I\|=\delta$, we obtain
\[
\|\nabla^2 m_x(s)-\nabla^2\overline m_x(s)\|
\le \|\nabla^2 f(x)-\widehat H\|+\delta
\le e_H+\delta.
\]
Combining the two bounds gives
\[
\begin{aligned}
\|\nabla^2 f(y)-\nabla^2\overline m_x(s)\|
&\le \|\nabla^2 f(y)-\nabla^2 m_x(s)\|
   + \|\nabla^2 m_x(s)-\nabla^2\overline m_x(s)\|\\
&\le 3\rho r+e_H+\delta.
\end{aligned}
\]
Now fix $s'\in\ker A'(w)$. Rounding retains every row active at $y$, so
$s'\in\ker A'(y)$. The rows active at $y=x+s$ in $\mathcal X$ are
exactly those active at $s$ in $\mathcal C_x$. 
Consequently the
model curvature condition applies to $s'$, and
\[ \begin{aligned} s'^\top\nabla^2 f(y)s' &=s'^\top\nabla^2\overline m_x(s)s' +s'^\top\bigl(\nabla^2 f(y)-\nabla^2\overline m_x(s)\bigr)s'\\ &\ge -\tau\|s'\|^2 -\|\nabla^2 f(y)-\nabla^2\overline m_x(s)\|\,\|s'\|^2\\ &\ge -(\tau+\delta+e_H+3\rho r)\|s'\|^2\\ &\ge -(\tau+\delta+e_H+3\rho r_*)\|s'\|^2 \\ &= -\frac{41\theta}{64}\|s'\|^2, \end{aligned} \]
where the last step is since \(\tau=\delta=\theta/8\), \(e_H=\theta/64\), and \(\rho r_*=\theta/8\).
Finally, Hessian Lipschitz continuity and the rounding bound give
\[
\|\nabla^2 f(w)-\nabla^2 f(y)\|
\le \rho\|w-y\|\le \rho r_*=\frac{8\theta}{64}.
\]
Applying the same quadratic-form inequality to the same direction \(z\) gives
\[
\begin{aligned}
s'^\top\nabla^2 f(w)s'
&\ge s'^\top\nabla^2 f(y)s'
   -\|\nabla^2 f(w)-\nabla^2 f(y)\|\,\|s'\|^2\\
&\ge -\left(\frac{41\theta}{64}+\frac{8\theta}{64}\right)\|s'\|^2
= -\frac{49\theta}{64}\|s'\|^2.
\end{aligned}
\]
\end{proof}

Next, we provide the proof of the main result.

\begin{proof}[Proof of Theorem~\ref{thm:outer}]
If $V=\{0\}$, then $\mathcal X=\{x_0\}$, so $g_\pi^f(x_0)=0$.
Moreover, $\ker A'(x_0)\subseteq V$ by Lemma~\ref{lem:reduction}.
Thus $x_0$ satisfies both stationarity conditions. Assume henceforth
that $\dim V\ge1$.

\paragraph{The spectral test.}
Let $U\in\mathbb Q^{d\times\dim V}$ be the matrix whose columns form
the chosen basis of $V$. Algorithm~\ref{alg:outer} tests whether
$U^\top\overline H U$ has at most one negative eigenvalue. Since
$a\mapsto Ua$ is an isomorphism onto $V$ and
\[
a^\top(U^\top\overline H U)a=(Ua)^\top\overline H(Ua),
\]
Sylvester's law of inertia implies that $U^\top\overline H U$ and
$\overline H|_V$ have the same number of negative eigenvalues.

We examine the following separate cases:

\begin{itemize}
\item 
Suppose the spectral promise holds at the queried point $x$ and
$\dim V\ge2$. Since compression to $V$ preserves the shift
$\delta I$ and does not increase the operator norm of the
approximation error, Weyl's inequality gives
\[
\begin{aligned}
\lambda_2(\overline H|_V)
&=\lambda_2(\widehat H|_V)+\delta\\
&\ge\lambda_2(\nabla^2 f(x)|_V)-e_H+\delta\\
&\ge-\frac{\theta}{16}-\frac{\theta}{64}+\frac{\theta}{8}
=\frac{3\theta}{64}>0.
\end{aligned}
\]
Thus $U^\top\overline H U$ has at most one negative eigenvalue.
If $\dim V=1$, this holds automatically because
$U^\top\overline H U$ is a $1\times1$ matrix. Hence the spectral
test passes in either case. Whenever it passes,
Lemma~\ref{lem:shifted-model-reduction} ensures that the matrix
$\widetilde H$ supplied to the inner solver also has at most one
negative eigenvalue. Finally, when $\dim V\ge2$, the sufficient
condition $\lambda_2(\nabla^2 f(x)|_V)\ge-\sqrt{\rho\eps}/32$
implies the stated promise, since
$\theta\ge\sqrt{\rho\eps}/2$ gives
$-\sqrt{\rho\eps}/32\ge-\theta/16$.

\item
Suppose now that the test fails. Then $U^\top\overline H U$ has
at least two negative eigenvalues. Rational symmetric elimination
produces an invertible rational matrix $P$ such that
$P^\top(U^\top\overline H U)P$ is diagonal. By Sylvester's law
of inertia, at least two of its diagonal entries are negative.
Let $Z\in\mathbb Q^{\dim V\times2}$ consist of the two columns
of $P$ corresponding to any two such entries. Then
\[
Z^\top(U^\top\overline H U)Z\prec0.
\]

Set $W=UZ$. Since $U$ and $Z$ are rational and the columns of $U$
span $V$, the matrix $W$ is rational and its columns lie in $V$.
Fix any $a\in\mathbb R^2\setminus\{0\}$. Using $Wa=UZa$, we obtain
\[
\begin{aligned}
(Wa)^\top\overline H(Wa)
&=(UZa)^\top\overline H(UZa)\\
&=a^\top Z^\top(U^\top\overline H U)Za
<0.
\end{aligned}
\]
In particular, $Wa\ne0$ for every $a\ne0$, so $W$ has rank two.
Moreover, the displayed inequality holds for every $a\ne0$, proving
\begin{equation}\label{eq:promise-certificate}
W^\top\overline H W\prec0.
\end{equation}

Now fix any nonzero $v\in\operatorname{range}(W)$. Writing $v=Wa$
for some $a\ne0$ and applying~\eqref{eq:promise-certificate} gives
$v^\top\overline H v<0$. Since $\overline H=\widehat H+\delta I$
and $\|\nabla^2 f(x)-\widehat H\|\le e_H$, it follows that
\[
\begin{aligned}
v^\top\nabla^2 f(x)v
&=v^\top\overline H v-\delta\|v\|^2
  +v^\top\bigl(\nabla^2 f(x)-\widehat H\bigr)v\\
&\le v^\top\overline H v-(\delta-e_H)\|v\|^2\\
&<-(\delta-e_H)\|v\|^2
 =-\frac{7\theta}{64}\|v\|^2.
\end{aligned}
\]

Finally, $\operatorname{range}(W)$ is a two-dimensional subspace
of $V$. Its unit sphere is compact, so the continuous function
$v\mapsto v^\top\nabla^2 f(x)v$ attains its maximum there.
The preceding strict inequality applies to the maximizing unit
vector. Therefore, by the min--max characterization of the
second-smallest eigenvalue,
\[
\begin{aligned}
\lambda_2\bigl(\nabla^2 f(x)|_V\bigr)
&=\min_{\substack{S\subseteq V\\ S\text{ a subspace},\ \dim S=2}}
  \ \max_{\substack{v\in S\\ \|v\|=1}}
       v^\top\nabla^2 f(x)v\\
&\le \max_{\substack{v\in\operatorname{range}(W)\\ \|v\|=1}}
       v^\top\nabla^2 f(x)v
<-\frac{7\theta}{64}
<-\frac{\theta}{16}.
\end{aligned}
\]
Thus the pair $(x,W)$ returned by Algorithm~\ref{alg:outer}
certifies that the spectral promise fails at $x$.
\end{itemize}

\paragraph{Stationarity and number of calls.}
At every query where the spectral test passes,
Lemma~\ref{lem:outer-values} applies. If the returned step satisfies
$\|s\|\le r_*$, the algorithm returns the rational feasible point
$w=\mathcal R_p(x+s)$. The lemma gives
\[
\|g_\pi^f(w)\|\le\frac{5\eps}{12}\le\eps,\qquad
z^\top\nabla^2 f(w)z
\ge-\frac{49\theta}{64}\|z\|^2
\ge-\sqrt{\rho\eps}\,\|z\|^2
\quad(z\in\ker A'(w)).
\]
Hence $w$ is an $(\eps,\sqrt{\rho\eps})$-SOSP.

Suppose the first $N$ queries all produce steps with
$r_k=\|s_k\|>r_*$. At each such query, the rounded point becomes
$x_{k+1}$. Summing~\eqref{eq:rounded-decrease} gives
\begin{align}
N\nu
\le \frac{\rho}{16}\sum_{k=0}^{N-1}r_k^3
\le \sum_{k=0}^{N-1}\bigl(f(x_k)-f(x_{k+1})\bigr)
=f(x_0)-f(x_N)
\le\Delta. \label{eq: N-sum}
\end{align}
There are therefore at most $\lfloor\Delta/\nu\rfloor$ such
queries. The final query either returns a short step or detects a
failed spectral test before calling the inner solver. Under the spectral promise, every test passes, so the algorithm returns an $\epsilon$-approximate SOSP after
at most
\[
1+\frac{\Delta}{\nu}
=1+\frac{8192\Delta\rho^2}{\theta^3}
\le 1+\frac{65536\Delta\sqrt{\rho}}{\eps^{3/2}}
\]
model calls. The same bound on the number of outer queries holds
when a certificate is returned.

\paragraph{Bit complexity.}
Consider any prefix of $N$ nonterminal steps. Since $\|s_k\|=r_k>r_*$,
\eqref{eq: N-sum} gives
\[
\sum_{k=0}^{N-1}r_k
\le\frac{1}{r_*^2}\sum_{k=0}^{N-1}r_k^3
\le\frac{16\Delta}{\rho r_*^2}.
\]
Each rounding displacement is at most $r_*$, so
$\|x_{k+1}-x_k\|\le r_k+r_*\le2r_k$.

Consequently, every queried point satisfies
\begin{equation}\label{eq:travel}
\begin{aligned}
\|x_k-x_0\|
&\le L:=\frac{32\Delta}{\rho r_*^2}
 =\frac{32\Delta}{\rho\bigl(\theta/(8\rho)\bigr)^2}\\
&=\frac{2048\Delta\rho}{\theta^2}
 \le\frac{2048\Delta\rho}{\rho\eps/4}
 =\frac{8192\Delta}{\eps},
\end{aligned}
\end{equation}
where we used $r_*=\theta/(8\rho)$ and
$\theta^2\ge\rho\eps/4$.
The same path-length bound covers every unrounded nonterminal
endpoint, since reaching $x_k+s_k$ uses only the first $r_k$ units
of the last displacement bound $2r_k$. A terminal step and its
rounding add at most $2r_*$ in total. Thus every point to which
the rounding lemma is applied lies within $L+2r_*$ of $x_0$.

Let $S=B+\lceil\log_2(2+\Delta)\rceil+\bits(\eps)$.
At every queried point, smoothness and the supplied initial bounds
give
\[
\|\nabla f(x_k)\|\le g_0+L_1L,\qquad
\|\nabla^2 f(x_k)\|\le h_0+\rho L.
\]
Also, every nonterminal step has length at most
$16\Delta/(\rho r_*^2)$, and every terminal step has length at most
$r_*$. These bounds, the oracle error bounds, and
$\|v\|_1\le\sqrt d\,\|v\|$ show that $\log_2 M_k$ is polynomially
bounded in $S$. The parameters in~\eqref{eq:outer-params} have
encoding length polynomial in $S$. Hence the smallest $p$ satisfying
the rounding rule is also polynomially bounded in $S$.

Applying Lemma~\ref{lem:rounding} with the original constraints
$A,b$ and the uniform radius above shows that every rounded iterate
has encoding length bounded by a fixed polynomial in $S$,
independently of the encoding length of the unrounded endpoint.
Since $x_0$ is part of the input, this bounds the length of every
oracle query. Assumption~\ref{ass:oracle} then gives polynomial
cost and output length for the derivative evaluations. The projector
$\Pi$ has polynomial encoding length by Lemma~\ref{lem:reduction},
so the translated constraints, compressed model, and inertia test
also have polynomial bit cost. Theorem~\ref{thm:inner} gives the
same bound for computing each step, including its output length.
Thus the subsequent rounding computation, or the certificate
computation at a failed test, has polynomial bit cost as well.
Multiplying the per-query cost by the query bound above proves the
claimed total bit complexity.
\end{proof}

\section{Exact local minimization of quadratic programs}\label{sec:quadratic}

In this section, we prove the following main result for quadratic programming.

\begin{theorembox}
\begin{theorem}[Exact local minimization]\label{thm:exact-qp-local}
Let $\mathcal X=\{x\in\R^d:Ax\le b\}$ be a nonempty, possibly unbounded
rational polyhedron,
and let $f(x)=\tfrac12x^\top Hx+c^\top x+c_0$ have rational coefficients
and symmetric Hessian $H$. Suppose that $f$ is bounded below on $\mathcal X$
and that $H$ has at most one negative eigenvalue on
$V=\operatorname{span}(\mathcal X-\mathcal X)$. A deterministic algorithm
computes $x^\star\in\mathcal X\cap\Q^d$ and $r\in\Q$, $r>0$, such that
\[
    f(x^\star)\le f(x)
    \qquad\text{for every }x\in\mathcal X
    \text{ with }\|x-x^\star\|\le r.
\]
If a rational starting point $x_0\in\mathcal X$ is supplied, the algorithm
also guarantees $f(x^\star)\le f(x_0)$. Its running time in the bit model
and the encoding length of $(x^\star,r)$ are polynomial in the total
binary encoding length of the input.
\end{theorem}
\end{theorembox}

We use the scalar reformulation and three-point search of
Section~\ref{sec:inner}. For a quadratic objective, each scalar value can
be computed exactly by convex quadratic programming. To recover a local
minimizer, we group the KKT points by the tight constraints used in their
stationarity equations. Each group projects onto an interval of constant
value whose finite endpoints have polynomial encoding length.

\subsection{The scalar reformulation}\label{sec:qp-scalar}

Use the supplied $x_0$, or compute a rational feasible point by linear
programming. Write $\mathcal C=\mathcal X-x_0=\{s:As\le a\}$, where
$a=b-Ax_0$. With $\Pi$ the projector of Lemma~\ref{lem:reduction}, set
\[
    G=\Pi H\Pi,\qquad g=\Pi(Hx_0+c),\qquad
    q(s)=\tfrac12s^\top Gs+g^\top s .
\]
Every $s\in\mathcal C$ belongs to $V$, so
$q(s)=f(x_0+s)-f(x_0)$. 
It is easy to see that a local minimizer \(s^*\) of \(q\) over \(\mathcal C\) gives an exact local minimizer \(x^*=x_0+s^*\) of the original quadratic program over \(\mathcal X\) using the same radius.
Indeed, suppose \(s^*\) minimizes \(q\) within radius \(r\). For any feasible \(x\) with \(\|x-x^*\|\le r\), take \(s=x-x_0\). Then \(s\in\mathcal C\) and \(\|s-s^*\|=\|x-x^*\|\le r\), so
\[
f(x)=f(x_0)+q(s)\ \ge\ f(x_0)+q(s^*)=f(x^*).
\]

The rational matrix $G$ has the eigenvalues of $H|_V$ together with zeros. Its inertia can be computed in polynomial
bit time by rational symmetric elimination. If $G\succeq0$, exact convex
quadratic programming gives a global minimizer $s^\star$ in polynomial
bit time \citep{kozlov1980}. Returning $x_0+s^\star$ and $r=1$ proves
the theorem in this case.

Otherwise Lemma~\ref{lem:inertia} gives, in polynomial time,
$G=Q-\kappa vv^\top$ with rational $Q\succeq0$, $v$, and $\kappa>0$. This gives
\begin{align*}
q(s)&=\underbrace{\tfrac12s^\top Qs+g^\top s}_{\text{convex in }s}
-\frac{\kappa}{2}(v^\top s)^2 \\ 
&= \frac12s^\top Qs+g^\top s + \min_{t\in\mathbb R}\left\{\frac{\kappa}{2}t^2-\kappa tv^\top s\right\}.
\end{align*}
As in~\eqref{eq:scalar-reduction}, we introduce one real variable $t$ and set

\begin{align}
    F(s,t)=q(s)+\tfrac{\kappa}{2}(t-v^\top s)^2&=\frac12s^\top Qs+(g-\kappa tv)^\top s+\frac{\kappa}{2}t^2, \nonumber \\
    \Phi(t)&=\min_{s\in\mathcal C}F(s,t). \tag{QLifting} \label{eq:qp-lift}
\end{align}

Related parametric formulations for indefinite quadratic programs appear
in \citep{best1997global, luo2019}. 
For fixed $t$, $F(\cdot,t)$ has is convex quadratic with Hessian $Q$ and is bounded below by $\inf_{\mathcal C}q$ (which follows from the assumption that \(f\) is bounded below). 
We use the {Frank--Wolfe attainment theorem} \citep{frank1956algorithm},
which states that a quadratic function bounded below on a nonempty
polyhedron attains its minimum there. Applied to $\mathcal C\times I$, it gives
\begin{equation}\label{eq:qp-attainment}
    \min_{t\in I}\Phi(t)=\min_{(s,t)\in\mathcal C\times I}F(s,t)
\end{equation}
for every nonempty closed interval $I \subset \mathbb{R}$, including singletons and unbounded
intervals. In particular, $\Phi$ is finite everywhere. For rational $t$,
we can compute both $\Phi(t)$ and a rational inner minimizer exactly in
time polynomial in the data length and the bit length of $t$
\citep{kozlov1980}.

Therefore, \(F(s,t)\) is convex in each variable when the other is fixed, and each direction serves a different purpose:
\begin{itemize}
    \item Fix \(t\). The Hessian with respect to \(s\) is \(G+\kappa vv^\top=Q\succeq0\). Thus we can evaluate \(\Phi(t)=\min_{s\in\mathcal C}F(s,t)\) by solving a convex quadratic program.
    \item Fix \(s\). The function \(t\mapsto F(s,t)=q(s)+\tfrac{\kappa}{2}(t-v^\top s)^2\) is strictly convex. Its unique minimizer is \(t=v^\top s\), where the square vanishes. Thus \(\min_t F(s,t)=q(s)\) exactly.
\end{itemize}
The scalar function \(\Phi\) can still be nonconvex. The benefit is that we only need to search for a local minimum in one dimension. 
Only the nonconvex search becomes one-dimensional. The algorithm still computes all \(d\) coordinates of \(s\), but once it chooses a scalar \(t\), those coordinates come from solving the convex quadratic program
$\Phi(t)=\min_{s\in\mathcal C}F(s,t)$.
So the outer algorithm chooses trial values of \(t\) and compares their values \(\Phi(t)\). At each trial, the convex solver optimizes over the entire feasible set \(\mathcal C\).

\begin{lemmabox}
\begin{lemma}[Lifting a scalar local minimum]\label{lem:qp-lift}
Let $t^*$ be a local minimizer of $\Phi$, and let $s^*$ be any minimizer
of $F(\cdot,t^*)$ over $\mathcal C$. Then $v^\top s^*=t^*$ and
$q(s^*)=\Phi(t^*)$. Moreover, $s^*$ is a local minimizer of $q$ over
$\mathcal C$.
\end{lemma}
\end{lemmabox}

\begin{proof}
For every $t$ sufficiently close to $t^*$, we have
\[
    F(s^*,t)\ge \Phi(t)\ge \Phi(t^*)=F(s^*,t^*).
\]
Thus $t^*$ is a local minimizer of the strictly convex quadratic
\[
    t\longmapsto F(s^*,t)
    =q(s^*)+\frac{\kappa}{2}(t-v^\top s^*)^2.
\]
Its unique minimizer is $v^\top s^*$, so $t^*=v^\top s^*$ and
$q(s^*)=F(s^*,t^*)=\Phi(t^*)$.

For every $s\in\mathcal C$, the definition of $\Phi$ gives
\begin{equation}\label{eq:qp-domination}
    q(s)=F(s,v^\top s)\ge \Phi(v^\top s).
\end{equation}
Since $s\mapsto v^\top s$ is continuous and $v^\top s^*=t^*$,
every feasible $s$ sufficiently close to $s^*$ satisfies
$\Phi(v^\top s)\ge\Phi(t^*)$. Hence $q(s)\ge\Phi(t^*)=q(s^*)$,
which proves that $s^*$ is a local minimizer of $q$ over $\mathcal C$.
\end{proof}

\subsection{Scalar parameters of KKT points}\label{sec:qp-parameters}
Let \(a_i=b_i-A_i x_0\) be the slack of constraint \(i\) at the starting point.
For $J\subseteq\{1,\ldots,m\}$, let $S_J$ be the set of scalars $t$ for
which there exist $s\in\R^d$ and $\lambda\in\R^{|J|}$ satisfying
\begin{equation}\label{eq:qp-kkt-piece}
    A_Js=a_J,\qquad A_{J^c}s\le a_{J^c},\qquad
    Gs+g+A_J^\top\lambda=0,\qquad \lambda\ge0,\qquad t=v^\top s .
\end{equation}
Thus, \(S_J\) is the set of scalar values \(t=v^\top s\) obtained from KKT points \(s\) whose stationarity can be certified using the constraints in \(J\).
Additional rows may be tight at $s$. 
To recover a local minimizer of $\Phi$ exactly, we show that every such minimizer lies in an interval $S_J$ on which $\Phi$ is constant and whose finite endpoints are rational numbers of polynomial encoding length.

\begin{lemmabox}
\begin{lemma}[Intervals of KKT parameters]\label{lem:qp-parameters}
Each nonempty $S_J$ is a closed interval and $\Phi$ is constant on $S_J$. Every local minimizer of
$\Phi$ belongs to some $S_J$. In polynomial bit time one can compute a
single integer $D\ge1$ such that every finite endpoint of every $S_J$,
in lowest terms $p/k$ with $k>0$, satisfies $|p|\le D$ and $k\le D$.
\end{lemma}
\end{lemmabox}

\begin{proof}
\emph{$S_J$ is a closed interval.}
The set $S_J$ is the projection onto the $t$-axis of the rational polyhedron defined by \eqref{eq:qp-kkt-piece}. 
$S_J$ can therefore be described by finitely many weak linear inequalities in $t$. If $S_J$ is nonempty, these inequalities give a closed interval, which may be a single point if its endpoints coincide, a ray if only one side is bounded, or all of $\R$ if neither side is bounded.

If $(s,\lambda)$ witnesses $t\in S_J$, then $t=v^\top s$ gives
$\nabla_s F(s,t)=Gs+g=-A_J^\top\lambda$. For any $s'\in\mathcal C$,
$\nabla_s F(s,t)^\top(s'-s)=\lambda^\top(a_J-A_Js')\ge0$.
Convexity of $F(\cdot,t)$ now gives $\Phi(t)=F(s,t)=q(s)$.

\emph{Constancy of $\Phi$ within an interval $S_J$.}
We next show that $\Phi$ takes the same value at every point of $S_J$.
Fix $t_1,t_2\in S_J$ and choose corresponding witnesses
$(s_1,\lambda_1)$ and $(s_2,\lambda_2)$ in \eqref{eq:qp-kkt-piece}.
Set $d=s_2-s_1$. Since
$A_Js_1=A_Js_2=a_J$, we have $A_Jd=0$. The stationarity equations
therefore give, for $i=1,2$,
\[
    \nabla q(s_i)^\top d=-\lambda_i^\top A_Jd=0.
\]
Since $q$ is quadratic, its gradient is affine. 
Define the following function
\[
h(\theta)=q(s_1+\theta d),\qquad 0\le\theta\le1.
\]
Because \(h\) is quadratic, its derivative has the form \(h'(\theta)=a\theta+b\). At the two endpoints,
\[
h'(0)=\nabla q(s_1)^\top d=0 \implies b=0,\qquad
h'(1)=\nabla q(s_2)^\top d=0 \implies a+b=0.
\]
Thus \(a=b=0\), so \(h'(\theta)=0\) everywhere. In particular,
\[
q(s_2)-q(s_1)=h(1)-h(0)=\int_0^1 h'(\theta)\,d\theta=0.
\]
Thus, the value of $q$ stays constant along the segment joining two KKT points certified by the same \(J\).
As shown above, $\Phi(t_i)=q(s_i)$ for each witness. Hence
$\Phi(t_1)=\Phi(t_2)$, proving that $\Phi$ is constant on $S_J$.

\emph{Local minimizer of $\Phi$ belongs to $S_J$.} 
It remains to show that every local minimizer $t^*$ of $\Phi$ belongs
to some $S_J$. Choose a minimizer $s^*$ of $F(\cdot,t^*)$ over
$\mathcal C$. By Lemma~\ref{lem:qp-lift}, $v^\top s^*=t^*$ and $s^*$
locally minimizes $q$ over $\mathcal C$. For every $s'\in\mathcal C$,
the segment from $s^*$ to $s'$ is feasible. Local optimality at $s^*$
therefore gives
\[
    \nabla q(s^*)^\top(s'-s^*)\ge0
    \qquad\text{for every }s'\in\mathcal C.
\]
Thus $-\nabla q(s^*)\in N_{\mathcal C}(s^*)$. Let
$J=\{i:A_i s^*=a_i\}$ be the set of tight rows. By the normal-cone
formula for a polyhedron, there exists $\lambda\ge0$ such that
$-\nabla q(s^*)=A_J^\top\lambda$. Since $\nabla q(s^*)=Gs^*+g$,
the triple $(s^*,\lambda,t^*)$ satisfies \eqref{eq:qp-kkt-piece}.
Hence $t^*\in S_J$. 

\emph{Bounding the endpoints.} 
The main idea is that every finite endpoint of \(S_J\) is the optimal value of a linear program. To find the left endpoint, you minimize \(t=v^\top s\) over the KKT system for \(J\). To find the right endpoint, you maximize it.

To bound the finite endpoints uniformly, fix $J$ with $S_J\ne\varnothing$.
Write \eqref{eq:qp-kkt-piece} in standard form by adding one nonnegative
slack variable for each inequality in $A_{J^c}s\le a_{J^c}$ and writing
$s=s^+-s^-$ and $t=t^+-t^-$ with nonnegative variables. The resulting
system has $N=m+d+1$ equations: one for each of the $m$ feasibility
constraints, $d$ for stationarity, and one for $t=v^\top s$.

Let $L$ be the least common multiple of the denominators of the entries
of $A,a,G,g,v$, and let $M$ be the largest absolute value among $L$ and
the entries of $LA,La,LG,Lg,Lv$. Multiplying all equations by $L$ gives
a system $By=e$, $y\ge0$, with integer coefficients. Every entry of $B$
and $e$ has absolute value at most $M$, including the coefficients
$\pm L$ introduced by the standard-form conversion. The same $N$ and
$M$ work for every choice of $J$.

Let $\tau$ be a finite endpoint of $S_J$. Since $S_J$ is the projection
of this feasible set onto $t=t^+-t^-$, a left endpoint is the minimum
of $t^+-t^-$ and a right endpoint is its maximum. The corresponding
linear program therefore has finite optimum $\tau$. Since the system
is feasible, we may discard dependent equations without changing its
feasible set. Let $r\le N$ be the number of remaining equations.
By the fundamental theorem of linear programming, there is an optimal
basic feasible solution. Its nonbasic variables are zero, and its basic
variables solve $B_0y_0=e_0$ for a nonsingular $r\times r$ basis matrix
$B_0$ and the retained right-hand side $e_0$.

By Cramer's rule, all coordinates of this solution can be written with
the common positive denominator $\Delta=|\det B_0|$. Each numerator is
either zero or, up to sign, the determinant of $B_0$ with one column
replaced by $e_0$. Every entry in these determinants has absolute value
at most $M$, so the determinant expansion bounds $\Delta$ and every
absolute numerator by $r!M^r\le N!M^N$. Consequently,
$\tau=t^+-t^-$ has denominator at most $N!M^N$ and absolute numerator
at most $2N!M^N$. Reducing the fraction preserves both bounds. Thus
$D=2N!M^N$ works simultaneously for every finite endpoint of every $S_J$.

Finally, the bit length of $L$ is polynomial in the input length because
$L$ is at most the product of the input denominators. The same holds for
$M$, and $\log D=\mathcal O(N(\log(N+1)+\log(M+1)))$. We can therefore compute
$D$ in polynomial bit time directly from the data, without enumerating
the sets $J$.

\end{proof}

\subsection{Exact localization and recovery}\label{sec:qp-recovery}

We adapt the three-point search of Algorithm~\ref{alg:scalar} to locate
a local minimizer of $\Phi$. For quadratic objectives, we can evaluate
$\Phi$ exactly and use the same interval-halving rule with exact
comparisons. Lemma~\ref{lem:qp-parameters} supplies the two remaining
ingredients: its bound on the finite endpoints of the intervals $S_J$
allows us to construct an initial bracket and then recover an exact
rational minimizer from a sufficiently short bracket.

\begin{proof}[Proof of Theorem~\ref{thm:exact-qp-local}]
It remains to treat the case in which $G$ has one negative eigenvalue.
We first find a bracket whose center has value at most $\Phi(0)$ and at
most the values at both endpoints. Let $T=D+1$. We claim that
\[
    \Phi(T)\le\Phi(2T),\qquad \Phi(-T)\le\Phi(-2T).
\]
Indeed, if $\Phi(2T)<\Phi(T)$, then by~\eqref{eq:qp-attainment} 
there exists some \(u\in[T,\infty)\) minimizing \(\Phi\) on that half-line. Since \(T>0\), the point \(2T\) also belongs to the half-line. Therefore
\[
\Phi(u)=\min_{t\ge T}\Phi(t)\le \Phi(2T)<\Phi(T).
\]
This rules out \(u=T\), so \(u>T\).
This $u$ is a local minimizer, so it belongs to an interval $S_J$ of
Lemma~\ref{lem:qp-parameters}. Every finite endpoint lies in $[-D,D]$.
An interval $S_J$ containing $u>T$ must therefore contain $T$ as well.
Constancy would give $\Phi(T)=\Phi(u)\le\Phi(2T)$, a contradiction.
The same argument on $(-\infty,-T]$ proves the second inequality.

Set $h=T$ and choose a center $z$ of least value among $-T,0,T$,
always taking the leftmost minimizer in a tie.
The two inequalities above give the invariant
\begin{equation}\label{eq:qp-bracket}
    \Phi(z)\le\min\{\Phi(z-h),\,\Phi(z+h),\,\Phi(0)\}.
\end{equation}
Use the update of Algorithm~\ref{alg:scalar} with exact values. Choose
a point of least value among $z-h/2,z,z+h/2$ as the new center and halve
$h$. If the center stays at $z$, the two other candidates are the new
endpoints. If it moves, the new endpoints are the old center and one old
endpoint.
In either case~\eqref{eq:qp-bracket} persists.

Stop when $h<1/(2D^2)$ and write $U=(z-h,z+h)$. The minimum over the
closed bracket is attained by~\eqref{eq:qp-attainment}. 
Let $u$ be such a minimum.
The point now is to show that some minimizer of \(\Phi\) over the closed bracket lies \textit{strictly} inside it.
If $z$ attains this minimum, take $u=z$. Otherwise, by~\eqref{eq:qp-bracket} both endpoints have value strictly
above the minimum, so any minimizer $u$ lies
in $U$. In either case $u$ locally minimizes $\Phi$.

More specifically, there is at most one reduced fraction in $U$ of denominator at most $D$, since two distinct such fractions differ by at least $1/D^2$. 
Indeed, if \(p/k\) and \(p'/k'\) are distinct reduced fractions with \(k,k'\le D\), then
\[
\left|\frac pk-\frac{p'}{k'}\right|
=\frac{|pk'-p'k|}{kk'}\ge\frac1{D^2},
\]
If this fraction exists, take it as $t^*$. 
Otherwise take $t^*=z$.
The algorithm of
\citet[Corollary~6.3a]{schrijver1986} finds the unique reduced fraction
of denominator at most $D$ within distance strictly less than $1/(2D^2)$
of $z$, if one exists, in polynomial bit time. Since $h<1/(2D^2)$,
it suffices to check whether the returned fraction lies in $U$.

To see why this recovers the minimum, choose an interval $S_J$ containing
$u$. If $S_J$ has a finite endpoint in $U$, that endpoint is the unique
fraction just described and belongs to $S_J$ by closedness. If it has
no endpoint in $U$, then $U\subseteq S_J$ because $u\in U\cap S_J$.
Thus $t^*\in U\cap S_J$ in both cases. Constancy (Lemma \ref{lem:qp-parameters}) additionally gives
\[
t^*\in(z-h,z+h)
\quad\text{and}\quad
\Phi(t^*)=\Phi(u)=\min_{t\in[z-h,z+h]}\Phi(t).
\]
Now solve the convex quadratic program at $t^*$ for a rational
minimizer $s^*$, and return
\[
    x^\star=x_0+s^*,\qquad
    r=\frac{h-|t^*-z|}{1+\|v\|_1}.
\]
The numerator is positive because $t^*\in U$. By
Lemma~\ref{lem:qp-lift}, $v^\top s^*=t^*$ and
$q(s^*)=\Phi(t^*)$. For every feasible $x=x_0+s$ with $\|x-x^\star\|\le r$, we have $|v^\top s-t^*|\le\|v\|_1r<h-|t^*-z|\le h$. 
Hence $v^\top s\in U$, and~\eqref{eq:qp-domination} yields $q(s)\ge\Phi(t^*)=q(s^*)$.
This proves the claimed radius. 
The desired guarantee follows from
\[
    f(x^\star)-f(x_0)=\Phi(t^*)
    \le\Phi(z)\le\Phi(0)\le F(0,0)=0 .
\]

There are $\mathcal O(1+\log D)$ halvings. After $j$ halvings every query so far
is a multiple of $T/2^j$ in $[-2T,2T]$, hence has polynomial bit length.
Each iteration uses at most two new exact convex quadratic solves.
The final solve, the rational reconstruction, and the computation of $r$
also take polynomial bit time. This completes the proof.
\end{proof}

\section{CLS-hardness of approximate stationarity with two negative eigenvalues}\label{sec:hardness}

In this section, we prove the \CLS-hardness for finding approximate KKT points of quadratic objectives and the cubic model when there exist two negative eigenvalues. 
Regarding the hardness result for cubic models, in fact, hardness holds even when the Hessian of the cubic model has exactly two negative eigenvalues at every feasible point, since the positive semidefinite contribution of the cubic regularizer has spectral norm at most $2\sqrt{d}$ on the unit box.

\begin{theorembox}
\begin{theorem}[Hardness with two negative eigenvalues]
\label{thm:hardness}
The following statements hold:
\begin{enumerate}[label=(\roman*),leftmargin=*]

\item \textbf{Quadratic objectives.}
Consider a rational quadratic
\[
  p(x)=p_0+c^\top x+\frac12 x^\top Fx,
  \qquad x\in[0,1]^d,
\]
where $F$ is symmetric and has exactly two negative eigenvalues
and $d-2$ positive eigenvalues.
Given a rational tolerance $0<\epsilon\le1$, finding a rational
coordinatewise $\epsilon$-KKT point, as defined
in~\eqref{eq:coordinate-kkt}, is \CLS-complete, even when $\epsilon=1/16$.


\item \textbf{Cubic models.}
Given rational $g\in\mathbb{Q}^d$, symmetric
$H\in\mathbb{Q}^{d\times d}$, and rational $L>0$, consider
\[
  m(s)=g^\top s+\frac12 s^\top Hs+\frac13\|s\|^3,
  \qquad s\in[0,1]^d.
\]
Finding a rational $s\in[0,1]^d$ satisfying
$\|g_\pi^m(s)\|\le\frac1{16}$, with the gradient mapping evaluated at scale $L$, is \CLS-hard.
This holds even under the promises
\[
  \lambda_2(H)\le-4d,
  \qquad
  \lambda_j(H)>0 \quad (3\le j\le d),
\]
where eigenvalues are ordered increasingly, and with $L$ a valid
gradient-Lipschitz bound for $m$ on the box.
Consequently, computing a step satisfying the full cubic model conditions~\eqref{eq:model-requirements} is \CLS-hard even for
$\rho=1$ and $\eta=\tau=1/16$ under these promises. 

\end{enumerate}
\end{theorem}
\end{theorembox}


We use the circuit reduction of \citet{fearnley2025}. We first control
the inertia of the constructed quadratic. We then choose an explicit
accuracy at which every approximate box KKT solution can be decoded in
polynomial time. Finally, we reduce this approximate quadratic problem
to the projected-gradient problem for a cubic model.

\label{app:hardness}
\paragraph{Approximate KKT on the box.}
Throughout this section, a coordinatewise $\eps$-KKT point of a
differentiable function $p$ on $[0,1]^d$ is a feasible $x$ satisfying,
for every $i$,
\begin{equation}\label{eq:coordinate-kkt}
  x_i>0\ \Longrightarrow\ \partial_i p(x)\le\eps,
  \qquad
  x_i<1\ \Longrightarrow\ \partial_i p(x)\ge-\eps.
  \tag{KKT}
\end{equation}
At an interior coordinate this means $|\partial_i p(x)|\le\eps$. At
$x_i=0$ only the lower bound on the derivative is required, and at
$x_i=1$ only the upper bound is required. 

\subsection{The FGHS source problem and construction}
A truncated linear gate has the form
$y_i=\pi_{[0,1]}(\sum_{j<i}a_{ij}y_j+c_i)$.
For a circuit $\mathcal C$ with two inputs (so $y_1 = x_1$ and $y_2 = x_2$), let $f^\pi$ be its output
function after adding perturbation $\pi_i$ inside the truncation at each gate.
For a rational perturbation bound $\delta_*>0$, define
\[
\mathcal G_{\delta_*}(\mathcal C,x)=
\operatorname{conv}\{\nabla f^\pi(x):\norm\pi_\infty\le\delta_*,
\ f^\pi\text{ is differentiable at }x\}.
\]
The source problem in \cite[Sections~2--4]{fearnley2025} is to find
$x\in[0,1]^2$ for which some $u$ in this set satisfies the coordinatewise
KKT inequalities up to a supplied tolerance $\varepsilon_*>0$.
They prove this problem \CLS-hard. Their construction below decodes an
exact quadratic KKT point by reading its first two coordinates. We will
apply that decoder to a point recovered from the approximate output.

Number the circuit variables in topological order, with inputs $y_1,y_2$
and output $y_n$. Set
\[
K=\max\left\{1,\max_{3\le i\le n}
\left(\sum_{j<i}|a_{ij}|+|c_i|\right)\right\},
\qquad
\vartheta=\min\left\{\frac{\delta_*}{8K^2},\frac1{32K^2}\right\}.
\]
where \(K\) bounds the gate coefficients, while \(\vartheta\) controls how quickly the weights of successive gates decrease.
For every gate introduce $z_i^+,z_i^-$ and define
\begin{equation}\label{eq:fghs-gates}
\begin{aligned}
q_i(y,z)
&=\left(y_i+Kz_i^+-Kz_i^--\sum_{j<i}a_{ij}y_j-c_i\right)^2\\
&\quad+2K^2z_i^+z_i^-+2Kz_i^+(1-y_i)+2Kz_i^-y_i,\\
p(y,z)&=\vartheta^{n+1}y_n+\sum_{i=3}^n\vartheta^i q_i(y,z).
\end{aligned}
\end{equation}
Notice that function $p$ is quadratic and all $d=3n-4$ variables lie in $[0,1]$.
The backpropagation lemma of \cite[Lemma~3.2 and Proposition~3.1]{fearnley2025}
shows that every exact KKT point of $p$ yields a solution of the source
problem by retaining its first two coordinates. 
More precisely, at such a point,
\[
u=\vartheta^{-(n+1)}\bigl(\partial_{y_1}p,\partial_{y_2}p\bigr)
\in\mathcal G_{8K^2\vartheta}(\mathcal C,(y_1,y_2))
\subseteq\mathcal G_{\delta_*}(\mathcal C,(y_1,y_2)).
\]
The positive scaling preserves the KKT signs, so $u$ satisfies the source
conditions even with zero error, and hence at tolerance $\varepsilon_*$.
All coefficients in~\eqref{eq:fghs-gates} have polynomial encoding
length, since the exponents of $\vartheta$ are at most $n+1$ and the
expansion uses only polynomially many rational sums and products of
these powers and the gate coefficients.

\subsection{The inertia lemma and decoding}
The following lemma controls the negative eigenvalues of the Hessian at a KKT point.

\begin{lemmabox}
\begin{lemma}[Inertia of the quadratic construction]\label{lem:hard-inertia}
For rational gate data and $K\ge1$ as above, let
$0<\vartheta\le1/(16K^2)$ and form~\eqref{eq:fghs-gates}.
The Hessian of function $p$ is positive definite on
$\{(y,z):y_1=y_2=0\}$ and has at most two negative eigenvalues.
If the first two gates are unused copies
$y_3=\pi_{[0,1]}(y_1)$ and $y_4=\pi_{[0,1]}(y_2)$,
then its Hessian has exactly two negative eigenvalues and $d-2$ positive
eigenvalues.
\end{lemma}
\end{lemmabox}

\begin{proof}
Let \(H=\nabla^2p\). Write \(v=(h,r^+,r^-)\) for a direction, where
\(h_i\) is the displacement in \(y_i\) and \(r_i^\pm\) are the
displacements in \(z_i^\pm\). Set \(a_i(h)=\sum_{j<i}a_{ij}h_j\).
Differentiating~\eqref{eq:fghs-gates} twice along \(v\) and completing
the squares gives
\begin{equation}\label{eq:gate-squares}
\frac12 v^\top H v
=
\sum_{i=3}^n \vartheta^i
\left[
  \bigl(Kr_i^+-a_i(h)\bigr)^2
  +\bigl(Kr_i^-+a_i(h)\bigr)^2
  +h_i^2-2h_i a_i(h)-a_i(h)^2
\right].
\end{equation}

We examine the following cases.

\begin{itemize}

\item 
First suppose \(h_1=h_2=0\). Since \(\sum_{j<i}|a_{ij}|\le K\),
Cauchy--Schwarz gives
\[
  a_i(h)^2
  =\left(\sum_{j=3}^{i-1}a_{ij}h_j\right)^2
  \le K^2\sum_{j=3}^{i-1}h_j^2.
\]
Multiplying by \(\vartheta^i\), summing over \(i\), and exchanging
the order of summation yields
\[
  \sum_{i=3}^n\vartheta^i a_i(h)^2
  \le K^2\sum_{j=3}^n h_j^2\sum_{i=j+1}^n\vartheta^i
  \le \frac{K^2\vartheta}{1-\vartheta}
       \sum_{j=3}^n\vartheta^j h_j^2
  \le \frac1{15}\sum_{j=3}^n\vartheta^j h_j^2,
\]
where the last inequality uses \(K\ge1\) and
\(\vartheta\le 1/(16K^2)\).

Now drop the two nonnegative squares in~\eqref{eq:gate-squares}
and use \(2h_i a_i(h)\le \tfrac12 h_i^2+2a_i(h)^2\). We obtain
\begin{equation}\label{eq:aux-positive}
  \frac12 v^\top H v
  \ge \sum_{i=3}^n\vartheta^i
       \left(\tfrac12 h_i^2-3a_i(h)^2\right)
  \ge \frac3{10}\sum_{i=3}^n\vartheta^i h_i^2.
\end{equation}
This is strictly positive whenever \(h\ne0\). If \(h=0\), then
\eqref{eq:gate-squares} reduces to
\[
  \frac12 v^\top H v
  =K^2\sum_{i=3}^n\vartheta^i
       \bigl((r_i^+)^2+(r_i^-)^2\bigr),
\]
which is strictly positive for every nonzero \(v\) with \(h=0\).
Thus \(H\) is positive definite on the \((d-2)\)-dimensional
subspace \(h_1=h_2=0\). It follows that \(H\) has at least \(d-2\)
positive eigenvalues and hence at most two negative eigenvalues.

\item 
Now suppose gates \(3\) and \(4\) are the stated copies of the two
inputs. Let \(h_1,h_2\) vary freely, set \(h_i=0\) for \(i\ge3\),
and choose \(r_i^+=a_i(h)/K\) and \(r_i^-=-a_i(h)/K\).
These directions form a two-dimensional subspace. By construction,
both squares in~\eqref{eq:gate-squares} vanish. Moreover, the copy
gates give \(a_3(h)=h_1\) and \(a_4(h)=h_2\). Hence
\[
  \frac12 v^\top H v
  =-\sum_{i=3}^n\vartheta^i a_i(h)^2
  \le -\vartheta^3 h_1^2-\vartheta^4 h_2^2.
\]
This is strictly negative for every nonzero direction in the subspace.
Therefore \(H\) has at least two negative eigenvalues. 
Putting everything together, under the stated assumption of the two unused copy gates $H$ has exactly two negative and \(d-2\) positive eigenvalues.

\end{itemize}

\end{proof}

At $\eps=0$, \eqref{eq:coordinate-kkt} gives the exact box KKT
conditions. The following explicit form of the recovery argument of
\citet[Appendix~A]{fearnley2025} determines how much error the decoder
can tolerate. Its threshold is computed from the quadratic data before
the approximate solver is called.

\begin{lemmabox}
\begin{lemma}[Lemma A.1 in \cite{fearnley2025}]\label{lem:kkt-recovery}
Let $p(x)=p(0)+c^\top x+x^\top Fx/2$ have rational data, with $F$ symmetric.
In polynomial time one can compute a positive rational $\varepsilon_0$
of polynomial encoding length such that any rational
coordinatewise $\varepsilon_0$-KKT point on $[0,1]^d$ can be converted to an exact
rational KKT point in polynomial time.
\end{lemma}
\end{lemmabox}

The following lemma connects the proximal mapping criterion to the KKT condition.

\begin{lemmabox}
\begin{lemma}[From a box projected gradient to boundary signs]
\label{lem:box-snap}
Let $h$ be differentiable on $[0,1]^d$ and let $s\in[0,1]^d$ satisfy
$\norm{g_\pi^h(s)}\le\eta$ at scale $L>2\eta>0$.
Define
\[
\widehat s_i=
\begin{cases}
0,&s_i\le\eta/L,\\
1,&s_i\ge1-\eta/L,\\
s_i,&\text{otherwise}.
\end{cases}
\]
Then $\norm{\widehat s-s}_\infty\le\eta/L$, and
\[
\partial_i h(s)\ge-\eta\quad\text{if }\widehat s_i<1,
\qquad
\partial_i h(s)\le\eta\quad\text{if }\widehat s_i>0.
\]
\end{lemma}
\end{lemmabox}

\begin{proof}
The two intervals are disjoint because $L>2\eta$, and each
changed coordinate moves by at most $\eta/L$. Fix $i$ and write
$b_i=s_i-\partial_i h(s)/L$ and $t_i=\pi_{[0,1]}(b_i)$. Projection
onto the box acts coordinatewise, hence $|t_i-s_i|\le\eta/L$.
If $\widehat s_i>0$, then $s_i>\eta/L$, so $t_i>0$. In this case
$b_i\ge t_i$, even if the upper bound clips the step. Therefore
$\partial_i h(s)=L(s_i-b_i)\le L(s_i-t_i)\le\eta$.
If $\widehat s_i<1$, then $s_i<1-\eta/L$, so $t_i<1$ and
$b_i\le t_i$. This gives $\partial_i h(s)\ge L(s_i-t_i)\ge-\eta$.
\end{proof}

\subsection{Approximate quadratic KKT with two negative eigenvalues}
\begin{proof}[Proof of Theorem~\ref{thm:hardness} (i)]
We modify the original FGHS circuit so that the resulting quadratic has exactly two negative eigenvalues, while preserving all solutions of the original circuit problem.
We insert the unused copy gates
$y_3=\pi_{[0,1]}(y_1)$ and $y_4=\pi_{[0,1]}(y_2)$ before all original
gates and relabel the latter in topological order. No original gate reads
either copy. For any perturbation of the enlarged circuit, the
two copy-gate perturbations gives exactly the same output function for
all inputs. Consequently the sets
$\mathcal G_{\delta_*}$ agree at every input. 
Hence, although the two additional gates have no effect on the circuit output, they do affect the quadratic constructed by \cite{fearnley2025}, because \cite{fearnley2025} introduce a quadratic term \(q_i\).

Apply~\eqref{eq:fghs-gates} to the enlarged circuit, where
$n$ now denotes the number of circuit variables after inserting
the two copy gates. Collect all optimization variables into the
vector
\[
x=(y,z^+,z^-)\in[0,1]^d,\qquad d=3n-4.
\]
Since $p$ is quadratic, we can write
\[
p(x)=p(0)+c^\top x+\frac12 x^\top Fx,
\]
where $c=\nabla p(0)\in\mathbb Q^d$ and
$F=\nabla^2p\in\mathbb Q^{d\times d}$ is symmetric.
By Lemma~\ref{lem:hard-inertia}, $F$ has exactly two negative eigenvalues and $d-2$ positive eigenvalues.

By Lemma~\ref{lem:kkt-recovery}, we can compute in polynomial time
a rational $\varepsilon_0>0$ such that any coordinatewise
$\varepsilon_0$-KKT point of $p$ can be converted into an exact
KKT point in polynomial time. Set $\eps=\min\{1,\varepsilon_0\}$.
Given any $\eps$-KKT point of $p$, apply Lemma~\ref{lem:kkt-recovery} and
return the first two coordinates of the resulting exact KKT point.
By the backpropagation lemma of \citet{fearnley2025}, these
coordinates solve the original circuit instance. This establishes
\CLS-hardness.

The hardness persists even for the fixed absolute tolerance $1/16$.
Indeed, consider the scaled quadratic $\widetilde p=p/(16\eps)$.
Since
\[
\nabla\widetilde p(x)=\frac{1}{16\eps}\nabla p(x),
\]
every $1/16$-KKT point of $\widetilde p$ is an $\eps$-KKT point
of $p$. Moreover, positive scaling preserves the inertia of the
Hessian and increases the encoding length by at most a polynomial
factor.

Finally, membership in \CLS\ follows immediately from
\citet[Theorem~2.1]{fearnley2025}, since every exact KKT point
of a box-constrained quadratic is also an $\eps$-KKT point.

\end{proof}

\subsection{The cubic reduction}

Finally, we extend \CLS-hardness for finding an approximate first-order stationary point of the cubic model step.


\begin{proof}[Proof of Theorem~\ref{thm:hardness} (ii)]
Take an instance of the coordinatewise approximate problem from
Theorem~\ref{thm:hardness}(i), with quadratic
$p(x)=p(0)+c^\top x+x^\top Fx/2$ and requested tolerance $0<\eps\le1$.
We construct a cubic instance for which every admissible first-order
output decodes to an $\eps$-KKT point of this particular $p$.
The inertia promise implies that $F$ is nonsingular. Let $D$ be the
product of $F$'s entry denominators and let
$R\ge\max\{1,\norm{DF}\}$ be a polynomial-length integer, for example
$R=d\max\{1,\max_{i,j}|DF_{ij}|\}$.
Since $DF$ is an integer matrix with nonzero determinant,
\[
1\le|\det(DF)|
\le\min_j|\lambda_j(DF)|\,R^{d-1}.
\]
Thus every eigenvalue of $F$ has magnitude at least
$\gamma=1/(DR^{d-1})$.

Take $M=\lceil\max\{1,\norm F_\infty\}\rceil$, where this matrix
norm is the maximum absolute row sum, and set
\begin{equation}\label{eq:hard-scaling}
a=\left\lceil\max\left\{1,\frac{4d}{\gamma},
\frac{d+1}{\eps}\right\}\right\rceil,
\qquad L=a(M+1)+2d.
\end{equation}
Define
\[
m(s)=a\bigl(p(s)-p(0)\bigr)+\tfrac13\norm s^3,
\qquad g=ac,\quad H=aF,
\qquad\eta_0=\tau_0=1/16.
\]
By choosing \(a\) sufficiently large, we can make the contribution of the cubic term arbitrarily small relative to the quadratic.
The binary lengths of $D$ and $R$ are polynomial in the quadratic
input length. Since $\log_2(1/\gamma)=\log_2 D+(d-1)\log_2 R$,
the same holds for $a,L$ and the scaled coefficients, including the
binary length of $\eps$ in the input. All are computable by rational
arithmetic in polynomial time. Scaling preserves inertia, and the two
negative eigenvalues of
$H$ are at most $-4d$; indeed since \(\lambda_2(F)\le-\gamma\), we have
\[
\lambda_2(H)=a\lambda_2(F)
\le-a\gamma
\le-\frac{4d}{\gamma}\gamma
=-4d.
\]
On the box,
\[
\norm{\nabla^2m(s)}\le a\norm F+2\norm s
\le aM+2\sqrt d<L.
\]
Here $\|F\|\le\|F\|_\infty$ by symmetry, and the cubic Hessian bound
is Lemma~\ref{lem:cubic-calculus} with $\rho=1$. Hence the supplied
$L$ is a valid gradient-Lipschitz bound.

Suppose a rational feasible $s$ satisfies
$\norm{g_\pi^m(s)}\le\eta_0$.
Since $L>2\eta_0$, compute the rational point $\widehat s$ in
Lemma~\ref{lem:box-snap}.
Since $\nabla m(s)=a\nabla p(s)+\norm s\,s$,
\[
\begin{aligned}
\left\|\nabla p(\widehat s)-a^{-1}\nabla m(s)\right\|_\infty
&\le \norm F_\infty\norm{\widehat s-s}_\infty
+a^{-1}\norm{\norm s\,s}_\infty\\
&\le M\eta_0/L+d/a\le(\eta_0+d)/a.
\end{aligned}
\]
Indeed, $\|\|s\|s\|_\infty\le\sqrt d\le d$ on the box and
$L\ge aM$. 
Now, whenever \(\widehat s_i>0\),
\[
\begin{aligned}
\partial_i p(\widehat s)
&\le\frac1a\partial_i m(s)+\frac{\eta_0+d}{a}\\
&\le\frac{2\eta_0+d}{a}\\
&\le\frac{d+1}{a}\\
&\le\epsilon.
\end{aligned}
\]
Similarly, whenever \(\widehat s_i<1\),
\[
\partial_i p(\widehat s)\ge-\epsilon.
\]
Thus, every approximate first-order solution of the constructed cubic instance yields a solution of the original CLS-complete quadratic instance. 
This proves \CLS-hardness for the first-order output alone. Every solution of the
full cubic goal~\eqref{eq:model-requirements} satisfies that same
first-order test, so the decoder also applies with $\tau=\tau_0$.


Finally, we verify that the constructed instances admit rational solutions (i.e. points satisfying \eqref{eq:model-requirements}) of polynomial encoding length. If
$\|g_\pi^m(0)\|\le\eta_0$, then $s=0$ satisfies all three model
conditions of \eqref{eq:model-requirements}, since the active-row kernel at the origin is trivial.
Otherwise, the standard projected-gradient descent inequality gives
\[
\min_{s\in[0,1]^d}m(s)
\le -\frac{\|g_\pi^m(0)\|^2}{2L}
<-\frac{\eta_0^2}{2L}.
\]
Let $s^*$ be a global minimizer and round each coordinate to the
nearest dyadic rational of a common precision such that
$\|\widehat s-s^*\|\le\delta$, where
\[
\delta=\min\left\{\frac{\eta_0}{3L},\frac{\tau_0}{4}\right\}.
\]
This requires polynomially many bits and preserves every active
constraint of $s^*$. Hence
$\nabla m(s^*)^\top(\widehat s-s^*)=0$.
Indeed, consider each coordinate \(i\).
If \(s_i^*=0\) or \(s_i^*=1\), rounding preserves that coordinate, so\[
  \widehat s_i-s_i^*=0.
  \]
If \(0<s_i^*<1\), the exact KKT conditions at the global minimizer imply\[
  \partial_i m(s^*)=0.
  \]
Thus, in either case,
\[
\partial_i m(s^*)(\widehat s_i-s_i^*)=0.
\]
Also, $L$-smoothness gives
\[
m(\widehat s)\le m(s^*)+\frac L2\delta^2<0.
\]
Moreover, the gradient mapping changes by at most $3L\delta$ and by Lemma \ref{lem:cubic-calculus} the Hessian by at most $4\delta$. Since the active-row kernel can only shrink, using all the above, we have that $\widehat s$ satisfies all three model conditions of \eqref{eq:model-requirements}.

\end{proof}



\section{Conclusions and further discussion}\label{sec:discussion}

In this paper, we established a sharp computational boundary for constrained cubic regularization in terms of the number of negative Hessian eigenvalues. We showed that, whenever the Hessian has at most one negative eigenvalue on the feasible affine hull, a decreasing approximate SOSP of the cubic model can be computed in polynomial time.
This yields the classical $\mathcal{O}(\epsilon^{-3/2})$ iteration bound for computing approximate SOSPs under linear constraints, with polynomial bit complexity per iteration. 
In contrast, allowing exactly two negative eigenvalues makes even approximate first-order stationarity of the cubic model \CLS-hard. Our results also establish a corresponding dichotomy for quadratic programming, where exact local minimization is in \FP\ with at most one negative eigenvalue, whereas approximate KKT computation becomes \CLS-complete with exactly two.

The following interesting question remains open. Can the $\mathcal{O}(\epsilon^{-3/2})$ iteration bound be achieved for general linearly constrained objectives with polynomial-time updates under weaker requirements on the cubic step? Our hardness result rules out an efficient implementation of the model stationarity conditions studied here, but leaves open the possibility of alternative update rules.

\label{page:main-end}

\paragraph{Acknowledgements.}
Andreas Kontogiannis acknowledges the financial support of the Archimedes Research Unit (Athena RC) during his PhD.
Ioannis Panageas was supported by NSF grant CCF-2454115.

\paragraph{AI Disclosure.}
The proofs of Section \ref{sec:cubic}, Section \ref{sec:outer}, and Appendix \ref{app:other-algorithms} were developed after extensive discussions with GPT 6 Astra. 
The authors then substantially simplified and refined the analysis.
The authors determined the organization of the paper and extensively rewrote all the AI-generated materials. 
The authors take full responsibility for correctness, originality, and final content of the paper.

\paragraph{Concurrent work and manuscript status.}
We decided to make this manuscript publicly available earlier than originally planned upon becoming aware of a concurrent preprint by \cite{goel2026}, which claims, among other results, a strongly polynomial-time algorithm for local quadratic minimization with one negative eigenvalue. Our results were obtained independently, and a complete draft of our manuscript, including all proofs, predated the first publicly reported version of that preprint.

\phantomsection\label{page:references-start}
\bibliographystyle{plainnat}
\bibliography{main}
\label{page:references-end}
\clearpage
\appendix

\section{Further related work}\label{sec:related}
\paragraph{Cubic regularization and the cost of its subproblems.}
The analysis of \citet{nesterov2006} connects small cubic steps with small
gradients and nearly positive semidefinite Hessians. Adaptive regularization
\citep{cartis2011a,cartis2011b} retains these ideas while adapting the
regularization parameter and permitting appropriate inexact model solutions.
Trust-region methods provide a closely related way to control a local
quadratic approximation: the classical subproblem algorithm of
\citet{more1983} exploits a scalar shift of the Hessian, and
\citet{curtis2017} establish an $O(\epsilon^{-3/2})$ first-order
iteration bound for a trust-region algorithm. Line-search methods can also
combine Newton-type and negative-curvature directions with complexity
guarantees \citep{royer2018}. These results show that the cubic rate is part
of a broader second-order methodology, rather than a property unique to exact
global minimization of a particular model.

Several works account explicitly for the effort spent inside an unconstrained
cubic iteration. \citet{carmon2019cubic} analyze gradient descent for the
nonconvex cubic-regularized quadratic subproblem. \citet{agarwal2017} develop
fast algorithms for approximate local minimization using second-order
information without treating dense matrix factorizations as unit-cost
operations. \citet{tripuraneni2018} study stochastic cubic regularization and
count stochastic gradients and Hessian-vector products. Our cost model is
different: the linear constraints and model coefficients are rational inputs,
and the requested accuracy is binary encoded. The central issue is whether a
constrained model step can be computed in time polynomial in these encoding
lengths. 

\paragraph{Constrained second-order stationarity.}
Convex constraints change both the model subproblem and the appropriate
optimality test. \citet{cartis2012} analyze adaptive cubic regularization under
convex constraints, while \citet{cartis2018} develop characterizations and
evaluation-complexity results for higher-order constrained optimality.
\citet{mokhtari2018} give saddle-escaping guarantees when the constrained
quadratic search can be approximated efficiently. 
SNAP and SNAP+ \citep{lu2020} and the \PLS-membership algorithm used in \citep{kontogiannis2026} use the null space of the currently active constraints to compute curvature directions \citep{bertsekas1999, kontogiannis2024}. Strict complementarity relates that condition to the SOSP2 notion \citep{lu2020, nouiehed2018, nouiehed2020, kontogiannis2026} (which is co\NP-hard to check) at appropriate KKT points. Our results require no strict-complementarity assumption. 

Interior-point methods give another approach, using the geometry induced by
barriers and scaled stationarity conditions. \citet{haeser2017} study linearly
constrained problems whose objectives need not be differentiable at the
boundary, and \citet{su2026} develop first-order interior-point trust-region
algorithms. These settings allow behavior outside our smooth-neighborhood
assumption and use different measures of stationarity. We instead return a
feasible rational point satisfying the Euclidean projected-gradient and
active-null-space tests. Almost-sure convergence of multiplicative weights on
products of simplices \citep{panageas2019} provides a further constrained
saddle-avoidance result, but addresses asymptotic dynamics rather than our
binary-accuracy model-step problem.

\paragraph{Quadratic programs and complexity.}
Convex quadratic programming is polynomial-time solvable in the rational
bit model \citep{kozlov1980}, but global minimization is already \NP-hard
when the Hessian has a single negative eigenvalue \citep{pardalos1991}.
For a fixed number of negative eigenvalues, \citet{vavasis1992} gives an
approximation scheme for the global optimum, while \citet{peng2016} and
\citet{luo2019} develop global algorithms based on low-dimensional
reformulations and convex relaxations. More recently, \citet{quadratic_concurrent} prove that deciding whether the global minimum over
a simplex is below a given threshold is \NP-hard even when the Hessian
has exactly one negative eigenvalue on the tangent space of the simplex. 
We show that their result can be trivially extended to exact local minimization for two negative eigenvalues (see Corollary \ref{cor:np-hardness}).
\citet{quadratic_concurrent} also give a polynomial-time algorithm for the global threshold problem with at most one negative eigenvalue when the objective is
homogeneous and the feasible set is the $\ell_1$ unit ball.

For local minimization, \citet{ahmadi2023} show that finding a local
minimizer of a general quadratic function over a polytope is \NP-hard,
resolving a question of \citet{pardalos1992open}. 
They ask which classes
of quadratic programs admit more efficient algorithms for local than
for global minimization.
A methodological
precedent for our approach is the work of \citet{best1997global}, who use
parametric convex quadratic programs to recover local and global
minimizers of certain indefinite quadratics. Theorem~\ref{thm:exact-qp-local}
gives a deterministic polynomial-bit-time algorithm for finding an
exact rational local minimizer whenever the objective is bounded below
on a nonempty rational polyhedron and its Hessian has at most one
negative eigenvalue on the feasible affine hull. The algorithm also
returns a positive rational radius of local optimality. In particular,
on the simplex hard instances of \citet{quadratic_concurrent}, an exact local minimizer can be found in polynomial time.

A separate line of work studies first-order stationarity.
\citet{ye1998} gives an approximation scheme for KKT points with
running time polynomial in the inverse accuracy.
\citet{fearnley2025} prove that computing a coordinatewise approximate
KKT point of a quadratic on the unit box is \CLS-complete when the
tolerance is given in binary. Theorem~\ref{thm:hardness}(i) shows that
this completeness result already holds with exactly two negative
Hessian eigenvalues, even at the fixed absolute tolerance $1/16$
for binary-encoded coefficients.

\section{Missing parts and proofs}

\subsection{Corollary \ref{cor:np-hardness}}

\begin{theorembox}
\begin{corollary}[\NP-hardness of exact local minimization with two negative eigenvalues]
\label{cor:qp-local-hardness}
Computing an exact local minimizer of a quadratic function over
$[0,1]^d$ is \NP-hard, even when its Hessian has exactly two
negative eigenvalues.
\label{cor:np-hardness}
\end{corollary}
\end{theorembox}





\begin{proof}
The reduction from \textsc{Subset Sum} in Theorem~1 of
\citet{quadratic_concurrent} constructs, in polynomial time,
a rational symmetric matrix $Q\in\mathbb Q^{d\times d}$ with
exactly one negative eigenvalue and a rational threshold $\tau>0$
such that
\begin{itemize}
    \item \textbf{YES:} There exists $p\in\Delta_d$ such that
    $p^\top Qp<\tau$.
    \item \textbf{NO:} For every $p\in\Delta_d$, we have
    $p^\top Qp>\tau$.
\end{itemize}

Following the proof of Corollary~3 of \citet{quadratic_concurrent},
set $B=Q-\tau\mathbf{1}\mathbf{1}^\top$. By their Lemma~3,
$B$ has exactly two negative eigenvalues. Moreover, since
$\mathbf{1}^\top p=1$ for every $p\in\Delta_d$, we have
\[
    p^\top Bp=p^\top Qp-\tau.
\]
Consider the quadratic program
\[
    \min_{x\in[0,1]^d} f(x)=x^\top Bx.
\]
Since $\nabla^2 f(x)=2B$, the Hessian of $f$ has exactly
two negative eigenvalues.

In the \textbf{YES} case, the origin is not a local minimizer.
Indeed, let $p\in\Delta_d$ satisfy $p^\top Qp<\tau$.
For every $t\in(0,1]$, we have $tp\in[0,1]^d$ and
\[
    f(tp)=t^2p^\top Bp<0=f(0).
\]

In the \textbf{NO} case, the origin is the unique local minimizer.
Indeed, for every nonzero $x\in[0,1]^d$, setting
$p=x/(\mathbf{1}^\top x)\in\Delta_d$ gives
\[
    f(x)=(\mathbf{1}^\top x)^2p^\top Bp>0.
\]
Thus the origin is the unique global minimizer. Moreover, for
every such $x$ and every $t\in(0,1)$, we have
\[
    f(tx)=t^2f(x)<f(x).
\]
Taking $t\to 1$ shows that no nonzero feasible point can be
a local minimizer.

Therefore, any exact rational local minimizer $x^\star$
satisfies $x^\star\neq 0$ in the \textbf{YES} case and
$x^\star=0$ in the \textbf{NO} case. Thus, by checking whether
$x^\star=0$, we can distinguish the two cases in polynomial
time, establishing the claimed \NP-hardness.\end{proof}

\subsection{Proof of Lemma \ref{lem:convex-cubic}}\label{app:convex-cubic}

\begin{proof}[Proof of Lemma~\ref{lem:convex-cubic}]
The key observation is that, if we knew the norm of the optimal
solution in advance, we could recover it by solving a single convex
quadratic program. We exploit this observation through bisection.

For every $\lambda\geq0$, define
\[
    Q_\lambda(s)=p^\top s+\frac12s^\top(W+\lambda I)s,
    \qquad
    s(\lambda)=\arg\min_{s\in\mathcal C}Q_\lambda(s).
\]
Since $W\succeq\alpha I$, the minimizer exists and is unique.
For rational $\lambda$, it is rational and can be computed exactly
in polynomial bit time~\citep{kozlov1980}.

Let $s^*$ denote the unique minimizer of $q$ and set
$\lambda^*=\rho\|s^*\|$. Since
\[
    \nabla q(s^*)=p+(W+\lambda^*I)s^*
    =\nabla Q_{\lambda^*}(s^*),
\]
the first-order optimality conditions imply that
$s^*=s(\lambda^*)$.

We first bound the search interval. Since $0\in\mathcal C$,
the optimality condition at $s(\lambda)$ gives
\[
    \alpha\|s(\lambda)\|^2
    \leq -p^\top s(\lambda)
    \leq \|p\|_1\|s(\lambda)\|.
\]
Thus $\|s(\lambda)\|\leq R:=1+\|p\|_1/\alpha$ for every
$\lambda\geq0$, and hence $\lambda^*\in[0,\rho R]$.

Moreover, $\|s(\lambda)\|$ is nonincreasing in $\lambda$.
Indeed, for $\lambda<\mu$, adding the optimality inequalities
$Q_\lambda(s(\lambda))\leq Q_\lambda(s(\mu))$ and
$Q_\mu(s(\mu))\leq Q_\mu(s(\lambda))$ yields
\[
    (\mu-\lambda)
    \bigl(\|s(\mu)\|^2-\|s(\lambda)\|^2\bigr)\leq0.
\]
Consequently, $\lambda-\rho\|s(\lambda)\|$ is strictly increasing
and vanishes at $\lambda^*$. We can therefore locate $\lambda^*$
by bisection on $[0,\rho R]$, using only rational comparisons of
$\lambda^2$ and $\rho^2\|s(\lambda)\|^2$.

Let $[\ell,u]$ be the resulting interval containing $\lambda^*$,
and set $\widehat s=s(\ell)$. To establish the accuracy guarantee,
observe that, for every $\lambda\geq0$ and $s\in\mathcal C$,
\[
    q(s)-Q_\lambda(s)+\frac{\lambda^3}{6\rho^2}
    =\frac{(\rho\|s\|-\lambda)^2
    (2\rho\|s\|+\lambda)}{6\rho^2}\geq0.
\]
Equality holds at $(s^*,\lambda^*)$. Hence, defining the rational
value approximation
$\widehat q=Q_\ell(\widehat s)-\ell^3/(6\rho^2)$, we obtain
\[
\begin{aligned}
    \frac{\alpha}{2}\|\widehat s-s^*\|^2
    &\leq Q_\ell(s^*)-Q_\ell(\widehat s)\\
    &\leq q(s^*)-\widehat q\\
    &\leq Q_{\lambda^*}(\widehat s)-Q_\ell(\widehat s)
        +\frac{\ell^3-(\lambda^*)^3}{6\rho^2}\\
    &\leq \frac{\lambda^*-\ell}{2}\|\widehat s\|^2
    \leq \frac{R^2}{2}(u-\ell),
\end{aligned}
\]
where the first inequality follows from strong convexity and the
third from optimality of $s^*$ for $Q_{\lambda^*}$.
It therefore suffices to terminate the bisection once
\[
    u-\ell\leq
    \frac{1}{R^2}\min\{\alpha\xi^2,2\omega\}.
\]
The returned rational point $\widehat s$ and value $\widehat q$
then satisfy $\|\widehat s-s^*\|\leq\xi$ and
$|q(s^*)-\widehat q|\leq\omega$.

Finally, both the initial interval length and the stopping threshold
have polynomial encoding length. Since each iteration halves the
interval, polynomially many iterations suffice. Every queried
parameter is a dyadic multiple of $\rho R$ of polynomial encoding
length, and each iteration requires only one rational convex
quadratic program and exact rational arithmetic. This establishes
the claimed polynomial bit complexity.
\end{proof}





\subsection{Corollary \ref{cor:quadratic-bit}}

\begin{theorembox}
\begin{corollary}[Polynomial-time SOSP-computation for quadratic objectives]
\label{cor:quadratic-bit}
Let
\[
f(x)=\tfrac12x^\top Hx+c^\top x+c_0,\qquad
\mathcal X=\{x\in\R^d:Ax\le b\},
\]
have rational data, with $H$ symmetric and $\mathcal X$ nonempty. Suppose
$H|_V$ has at most one strictly negative eigenvalue, where
$V=\operatorname{span}(\mathcal X-\mathcal X)$. A rational feasible point
$x_0$ and a rational number $\overline\Delta\ge0$ are given such that
\[
f(x)\ge f(x_0)-\overline\Delta\qquad(x\in\mathcal X).
\]
For every rational $0<\eps\le1$, constrained cubic regularization (Algorithm \ref{alg:outer}) returns a
rational $(\eps,\sqrt\eps)$-SOSP in time polynomial in
$B_{\rm quad}+\bits(\eps)$, where $B_{\rm quad}$ is the total encoding
length of these data. It uses $\mathcal{O}(1)$ model calls and in fact
attains curvature tolerance $\eps^2/(1+\overline\Delta)$.
If $\mathcal X$ is bounded, a suitable $\overline\Delta$ can be computed using polynomially many bit operations from the remaining data. Thus no objective-gap
bound need be supplied for a rational polytope.
\end{corollary}
\label{app:quadratic}
\end{theorembox}

\begin{proof}[Proof of Corollary~\ref{cor:quadratic-bit}]
Set $f_{\inf}=f(x_0)-\overline\Delta$ and choose
\begin{equation}\label{eq:quadratic-rho}
\rho=\frac{\eps^3}{(1+\overline\Delta)^2}.
\end{equation}
The Hessian is constant, so this is a valid positive Hessian-Lipschitz
bound. The spectral condition of Theorem~\ref{thm:outer} holds everywhere:
the second restricted eigenvalue is nonnegative whenever $\dim V\ge2$.
The case $\dim V\le1$ is automatic.

The derivatives $Hx+c$ and $H$ can be evaluated rationally and rounded to
binary rational data with the errors required in Assumption~\ref{ass:oracle}.
Coordinatewise rounding with $\mathcal O(\log(d+1))$ guard bits controls the
Euclidean and spectral errors. Its bit cost is polynomial in the input,
iterate, and precision lengths. Initial derivative bounds can be obtained
from $\norm{Hx_0+c}_1$ and the largest absolute row sum of $H$.
Theorem~\ref{thm:outer} therefore applies with
$\Delta=\overline\Delta$ and gives at most
\[
1+65536\overline\Delta\sqrt\rho\,\eps^{-3/2}
=1+\frac{65536\overline\Delta}{1+\overline\Delta}
\le65537
\]
model calls. Its output satisfies
\[
\norm{g_\pi(x)}\le\eps,\qquad
y^\top Hy\ge-\frac{\eps^2}{1+\overline\Delta}\norm y^2
\quad\text{for all }y\in\ker A'(x).
\]
Since $\eps^2/(1+\overline\Delta)\le\sqrt\eps$, this is the stated SOSP.
The encoding length of~\eqref{eq:quadratic-rho} is
$O(\bits(\eps)+\bits(\overline\Delta)+1)$, and
$\log(2+\overline\Delta)=O(B_{\rm quad}+1)$.
The per-call bound in Theorem~\ref{thm:outer}, including the small value of
$\rho$, is therefore polynomial in $B_{\rm quad}+\bits(\eps)$.
A constant number of calls proves the total bit bound.

Now suppose $\mathcal X$ is bounded. Solve the $2d$ rational linear
programs that minimize and maximize each coordinate on $\mathcal X$.
They give a rational $R\ge1$ of polynomial encoding length with
$\norm x_\infty\le R$ throughout $\mathcal X$. Let $h_0$ be the largest
absolute row sum of $H$, so $h_0\ge\norm H$. Then
\[
f(x)\ge c_0-R\norm c_1-\tfrac12d h_0R^2=:\underline f
\qquad(x\in\mathcal X).
\]
Thus $\overline\Delta=f(x_0)-\underline f$ is nonnegative and has
polynomial encoding length. Computing it uses only rational linear
programming and arithmetic. A suitable $L_1$ is
$\max\{1,h_0\}$ if no projection scale is supplied.
\end{proof}

\subsection{Proof of Lemma \ref{lem:rounding}}\label{app: rounding}

\begin{proof}[Proof of Lemma \ref{lem:rounding}]
Let $F$ denote the face in~\eqref{eq:rounding}. It is a nonempty
closed convex set because it contains $y$. Thus $w=\pi_F(z)$ is
well defined and belongs to $\mathcal X$. Since $\pi_F(y)=y$,
nonexpansiveness of projection gives
\[
\|w-y\|
\le \|z-y\|
\le \sqrt d\,2^{-(p+1)}
\le d\,2^{-p},
\]
where the second inequality uses the coordinatewise rounding error.
By the definition of $F$, every row active at $y$ is tight at $w$.
Hence $\mathcal A(y)\subseteq\mathcal A(w)$ and
$\ker A'(w)\subseteq\ker A'(y)$.

For the encoding bound, clear denominators in each row of $(A,b)$
by positive scaling, and continue to denote the resulting integer
data by $(A,b)$. Let $M$ be the maximum of $1$ and the absolute
values of their entries. This scaling preserves the feasible set and
all active sets, and $\log(2M)$ is polynomial in $\bits(A,b)$ for
the original rational data.

We first show that $z-w$ lies in the span of the rows active at $w$.
The projection condition gives $z-w\in N_F(w)$. The face $F$ is
described by the original inequalities together with the reverse
inequalities $-A_iw\le-b_i$ for $i\in\mathcal A(y)$. By the
polyhedral normal-cone formula in Lemma~\ref{lem:projection},
$z-w$ is a nonnegative combination of normals active in this
description. Since $\mathcal A(y)\subseteq\mathcal A(w)$, each such
normal is an original row normal active at $w$ or its negative.
This proves the asserted span inclusion.

Choose $J\subseteq\mathcal A(w)$ so that the rows of $A_J$ form a
basis of that span. If $J$ is empty, then $w=z$, whose denominator
divides $2^p$. Otherwise, write $z-w=A_J^\top\lambda$. Since
$A_Jw=b_J$, multiplying by $A_J$ gives
\[
A_JA_J^\top\lambda=A_Jz-b_J.
\]
The rows of $A_J$ are linearly independent, so $A_JA_J^\top$ is
invertible and
\[
w=z-A_J^\top(A_JA_J^\top)^{-1}(A_Jz-b_J).
\]
The Gram matrix $A_JA_J^\top$ is integral and positive definite.
Hadamard's inequality gives
\[
1\le\det(A_JA_J^\top)
\le\prod_{i\in J}\|A_i\|^2
\le(dM^2)^{|J|}.
\]
Since $2^pz$ is integral, the adjugate formula for the inverse shows
that $D=2^p\det(A_JA_J^\top)$ satisfies $Dw\in\mathbb Z^d$.
In particular, $w$ is rational. Moreover, $|J|\le d$ gives
$\log_2 D\le p+d\log_2(dM^2)$, and the displacement bound gives
\[
\|Dw\|_\infty\le D\bigl(R+d\,2^{-p}\bigr).
\]
These estimates bound both the denominator and the numerators using
only the original constraint data, the precision $p$, and the
magnitude bound $R$.

Finally, $\mathcal A(y)$ can be identified by exact rational
comparisons. Once $z$ and $\mathcal A(y)$ are known, computing $w$
requires one rational convex quadratic program, namely the projection
in~\eqref{eq:rounding}. This gives the stated running time.
\end{proof}

\subsection{Elementary lemmas and geometric properties}

\begin{lemmabox}
\begin{lemma}[Projection and local optimality]\label{lem:projection}
For $s\in {\mathcal C}$, $N_{\mathcal C}(s)=\cone\{A_i^\top:i\in\mathcal A_{\mathcal C}(s)\}$. For differentiable $h,h_1,h_2$, using a common projection scale,
\[
\norm{g_\pi^h(s)}\le\dist(-\nabla h(s),N_{\mathcal C}(s)),\qquad
\norm{g_\pi^{h_1}(s)-g_\pi^{h_2}(s)}\le\norm{\nabla h_1(s)-\nabla h_2(s)}.
\]
If $s^*$ is a local minimum of a $C^2$ function $h$ over ${\mathcal C}$, then
\[
-\nabla h(s^*)\in N_{\mathcal C}(s^*),\qquad
y^\top\nabla^2h(s^*)y\ge0\quad\text{for }y\in\ker A'_{\mathcal C}(s^*).
\]
\end{lemma}
\end{lemmabox}

\begin{proof}
The tangent cone is $\{y:A'_{\mathcal C}(s)y\le0\}$, since each fixed such direction is feasible for a sufficiently short positive step. Its polar gives the normal-cone formula by Farkas' lemma. For $z\in N_{\mathcal C}(s)$, $\pi_{\mathcal C}(s+z/L)=s$. Nonexpansiveness gives the first residual bound and, applied to the two gradient arguments, the second. First-order necessity gives the normal inclusion at a local minimum. If $y\in\ker A'_{\mathcal C}(s^*)$, both $s^*+ty$ and $s^*-ty$ are feasible for sufficiently small $t>0$, so one-dimensional second-order necessity proves the last claim. No constraint qualification is needed.
\end{proof}

\begin{lemmabox}
\begin{lemma}[Cubic calculus]\label{lem:cubic-calculus}
The function $\psi(s)=\rho\norm s^3/3$ is $C^2$, with
\[
\nabla\psi(s)=\rho\norm s\,s,\qquad
\nabla^2\psi(s)=\rho\left(\norm s I+\frac{ss^\top}{\norm s}\right)\quad(s\ne0),
\qquad\nabla^2\psi(0)=0.
\]
Moreover,
\[
0\preceq\nabla^2\psi(s)\preceq2\rho\norm s I,\qquad
\norm{\nabla^2\psi(s)-\nabla^2\psi(u)}\le4\rho\norm{s-u}.
\]
\end{lemma}
\end{lemmabox}

\begin{proof}
Differentiate away from zero and extend continuously at zero. The Hessian eigenvalues are $\rho\norm s$ on $s^\perp$ and $2\rho\norm s$ in direction $s$. For $K(s)=\norm s I+ss^\top/\norm s$,
\[
DK(s)[h]=\frac{s^\top h}{\norm s}I+
\frac{hs^\top+sh^\top}{\norm s}-\frac{ss^\top(s^\top h)}{\norm s^3},
\]
whose norm is at most $4\norm h$. Integrate along a segment, splitting at zero if necessary.
\end{proof}

\begin{lemmabox}
\begin{lemma}[Sublevel radius]\label{lem:radius}
Choose rational $g_0\ge\norm g$ and $h_0\ge\norm H$, and set $R_0=1+3(h_0+g_0)/\rho$. For every $\alpha\ge0$,
\[
m(s)+\tfrac\alpha2\norm s^2\le0\quad\Longrightarrow\quad\norm s\le R_0.
\]
\end{lemma}
\end{lemmabox}
\begin{proof}
With $r=\norm s$, the left side is at least $-g_0r-h_0r^2/2+\rho r^3/3$. For $r>R_0$, use $r>1$ and $\rho r/3>h_0+g_0$ to see that this is positive.
\end{proof}

\begin{lemmabox}
\begin{lemma}[Perturbing the projected gradient]\label{lem:pg-perturbation}
At projection scale $L_1$, for every $u,v\in\mathcal X$,
\[
\|g_\pi^f(u)-g_\pi^f(v)\|\le3L_1\|u-v\|.
\]
At a fixed $u\in\mathcal X$, replacing $\nabla f(u)$ by
$\nabla f(u)+e$ changes the gradient mapping by at most $\|e\|$.
\end{lemma}
\end{lemmabox}

\begin{proof}
For $x\in\mathcal X$, write $a_x=x-\nabla f(x)/L_1$, so that
$g_\pi^f(x)=L_1(\pi_{\mathcal X}(a_x)-x)$. For any $u,v\in\mathcal X$,
the triangle inequality and the $L_1$-Lipschitz continuity of $\nabla f$
give
\[
\|a_u-a_v\|
=\left\|(u-v)-\frac{\nabla f(u)-\nabla f(v)}{L_1}\right\|
\le \|u-v\|+\frac{\|\nabla f(u)-\nabla f(v)\|}{L_1}
\le 2\|u-v\|.
\]
Since $\mathcal X$ is nonempty, closed, and convex, its Euclidean
projection is nonexpansive. Hence
\[
\begin{aligned}
\|g_\pi^f(u)-g_\pi^f(v)\|
&=L_1\|\pi_{\mathcal X}(a_u)-\pi_{\mathcal X}(a_v)-(u-v)\|\\
&\le L_1\bigl(\|\pi_{\mathcal X}(a_u)-\pi_{\mathcal X}(a_v)\|
              +\|u-v\|\bigr)\\
&\le L_1\bigl(\|a_u-a_v\|+\|u-v\|\bigr)
\le 3L_1\|u-v\|.
\end{aligned}
\]

For the second assertion, fix $u\in\mathcal X$ and let $e\in\mathbb R^d$.
Replacing $\nabla f(u)$ by $\nabla f(u)+e$ changes the projection
argument from $a_u$ to $a_u-e/L_1$. Since the base point $u$ is the
same in both mappings, their difference satisfies
\[
\begin{aligned}
\bigl\|L_1\bigl(\pi_{\mathcal X}(a_u-e/L_1)-u\bigr)-g_\pi^f(u)\bigr\|
&=L_1\|\pi_{\mathcal X}(a_u-e/L_1)-\pi_{\mathcal X}(a_u)\|\\
&\le L_1\|e/L_1\|=\|e\|,
\end{aligned}
\]
again by nonexpansiveness.
\end{proof}

\subsection{Implications for established optimization algorithms}
\label{app:other-algorithms}

We show that the hardness result of Theorem~\ref{thm:hardness}
extends to the model steps required by several existing algorithms.
The main observation is that rescaling the feasible box allows us
to translate their relative stopping criteria into the absolute
accuracy requirement of Theorem~\ref{thm:hardness}(ii).

\begin{propositionbox}
\begin{proposition}\label{prop:other-algorithms}
Computing a feasible cubic step satisfying the first-order model
criticality condition of any of the following algorithms is
\CLS-hard, even when the quadratic part of the model has exactly
two negative eigenvalues:
\begin{itemize}
    \item COCARC-S under its relative stopping condition
    \citep[Assumption~AS7]{cartis2012},
    \item AR$p$CC with $p=2$
    \citep[Algorithm~2.1]{cartis2019scaled},
    \item universal AR$p$ with $(p,r)=(2,3)$
    \citep[Algorithm~2.1]{cartis2019universal}.
\end{itemize}
\end{proposition}
\end{propositionbox}

\begin{proof}
Let $m$ be a hard cubic instance from the proof of
Theorem~\ref{thm:hardness}(ii), defined on $B=[0,1]^d$,
with gradient-Lipschitz bound $L\geq 1$ and $g=\nabla m(0)$.
Set
\[
    a=\frac{1}{256dL(1+\|g\|_1)},\qquad
    \mathcal C=aB,\qquad
    \widetilde m(s)=\frac{a^2}{L}m(s/a).
\]
Observe that
\[
    \widetilde m(s)
    =\frac{a}{L}g^\top s
    +\frac{1}{2L}s^\top Hs
    +\frac{1}{3aL}\|s\|^3.
\]
Thus $\widetilde m$ is a valid cubic model at the origin whose
quadratic part has the same number of negative eigenvalues as $H$.
Moreover, all the constructed data have polynomial encoding length.

For $s=ax\in\mathcal C$, define the unit-scale projected-gradient
residual
\[
    R(s)=\|\pi_{\mathcal C}(s-\nabla\widetilde m(s))-s\|.
\]
Since $\pi_{aB}(az)=a\pi_B(z)$ and
$\nabla\widetilde m(s)=a\nabla m(x)/L$, we obtain
\begin{equation}\label{eq:relative-scaling}
    R(s)=\frac{a}{L}\|g_\pi^m(x)\|.
\end{equation}
It therefore suffices to show that each stopping criterion implies
$R(s)\leq a/(16L)$.

\emph{AR$p$CC and universal AR$p$.}
For the stated choices of $p$ and $r$, both algorithms require
\[
    R(s)\leq\theta\|s\|^2,
\]
where $\theta>0$ is an algorithmic constant.
Fix $\theta=1$. Since $s\in[0,a]^d$, we have
\[
    R(s)\leq\|s\|^2\leq da^2
    \leq\frac{a}{16L}.
\]
Hence~\eqref{eq:relative-scaling} gives
$\|g_\pi^m(x)\|\leq 1/16$.

\emph{COCARC-S.}
Since $\operatorname{diam}(\mathcal C)=a\sqrt d\leq1$,
the criticality measure used by COCARC-S reduces to
\[
    \chi(s)=\max_{u\in\mathcal C}
    \nabla\widetilde m(s)^\top(s-u).
\]
Its relative stopping condition requires
\[
    \chi(s)\leq
    \min\{\kappa_{\rm stop},\|s\|\}\chi(0)
    \leq\|s\|\chi(0).
\]
By the projection inequality, taking
$u=\pi_{\mathcal C}(s-\nabla\widetilde m(s))$ gives
$R(s)^2\leq\chi(s)$. Moreover,
\[
    \chi(0)\leq a\|\nabla\widetilde m(0)\|_1
    =\frac{a^2}{L}\|g\|_1.
\]
Combining these inequalities yields
\[
    R(s)^2
    \leq\chi(s)
    \leq\frac{a^3\sqrt d}{L}\|g\|_1
    \leq\frac{a^2}{256L^2},
\]
where the last inequality follows from our choice of $a$.
Again,~\eqref{eq:relative-scaling} implies
$\|g_\pi^m(x)\|\leq1/16$.

In all three cases, any admissible step yields a solution
$x=s/a$ to the original \CLS-hard instance in polynomial time.
This proves the claim.
\end{proof}

\paragraph{Implications for trust-region methods.}
Theorem~\ref{thm:hardness}(i) also applies directly to the
trust-region subproblem of LC-TRACE~\citep{nouiehed2020}.
Indeed, at the origin, consider the subproblem
\[
    \min_s\left\{c^\top s+\frac12s^\top Fs:
    s\in[0,1]^d,\ \|s\|\leq d+1\right\}.
\]
Since every point of the box satisfies $\|s\|\leq\sqrt d<d+1$,
the trust-region constraint is strictly inactive throughout the
feasible region. Consequently, even computing a coordinatewise
approximate KKT point of this subproblem is \CLS-hard when $F$
has exactly two negative eigenvalues.

These results concern the computational complexity of the model
steps required by the respective algorithms. They leave open
whether their iteration guarantees can be attained using weaker,
polynomial-time computable step conditions.

\end{document}